\documentclass[11pt,letterpaper]{article}
\usepackage[margin=1in,headheight=14pt]{geometry}
\usepackage[T1]{fontenc}
\usepackage{amsmath,amssymb,amsthm,mathtools}
\usepackage{newtxtext,newtxmath}
\usepackage{microtype,graphicx,booktabs,array,placeins}
\usepackage[numbers,sort&compress]{natbib}
\usepackage{caption}
\usepackage[hidelinks,pdfencoding=auto]{hyperref}
\usepackage{fancyhdr}
\newtheorem{theorem}{Theorem}[section]
\newtheorem{proposition}[theorem]{Proposition}
\newtheorem{lemma}[theorem]{Lemma}
\newtheorem{corollary}[theorem]{Corollary}

\theoremstyle{definition}
\newtheorem{definition}[theorem]{Definition}
\theoremstyle{remark}
\newtheorem{remark}[theorem]{Remark}
\numberwithin{equation}{section}
\DeclareMathOperator{\arsinh}{arsinh}
\DeclareMathOperator{\arcosh}{arcosh}
\DeclareMathOperator{\sech}{sech}
\DeclareMathOperator{\diag}{diag}
\DeclareMathOperator{\tr}{tr}
\newcommand{\R}{\mathbb R}

\newcommand{\Z}{\mathbb Z}
\newcommand{\eps}{\epsilon}
\newcommand{\qhat}{\widehat q}
\newcommand{\dd}{\,\mathrm d}
\newcommand{\mthick}{\mathfrak m}
\newcommand{\tf}{t^{\circ}}
\allowdisplaybreaks[2]
\hypersetup{pdftitle={An Infinite-Order Ablowitz–Ladik Soliton},pdfauthor={Jimmie Adriazola and Panayotis G. Kevrekidis}}
\title{\bfseries An Infinite-Order Ablowitz–Ladik Soliton}
\author{Jimmie Adriazola$^{1,2}$\thanks{Corresponding author: \texttt{jimmie.adriazola@asu.edu}.}\qquad Panayotis G. Kevrekidis$^3$\\[6pt]
\small $^1$School of Mathematical and Statistical Sciences, Arizona State University,\\[-2pt]
\small Tempe, AZ 85287, USA\\[3pt]
\small $^2$Simon A. Levin Mathematical, Computational and Modeling Sciences Center,\\[-2pt]
\small Arizona State University, Tempe, AZ 85287, USA\\[3pt]
\small $^3$Department of Mathematics and Statistics, University of Massachusetts,\\[-2pt]
\small Amherst, MA 01003-4515, USA}
\date{}
\begin{document}
\maketitle

\begin{abstract}
Talanov showed that semicircular initial data for the dispersionless focusing nonlinear Schr\"odinger equations collapse in finite time. In the semiclassical setting, the Bohr--Sommerfeld approximation of the Zakharov--Shabat eigenvalues for these data yields a ladder with equally spaced nonlinear frequencies.
We transplant this ladder to the Ablowitz--Ladik scattering problem and construct an exact reflectionless soliton ensemble. The ensemble comes completely into phase at Talanov's collapse time and generates an extreme focusing event resembling what is known from the continuum picture.
We prove that this synchronized soliton collision produces the largest possible peak amplitude among reflectionless fields with {simple} real discrete spectrum and fixed logarithmic mass, the Ablowitz--Ladik counterpart of the mass of the nonlinear Schr\"odinger equation.
For the nonlinear Schr\"odinger equation, Buckingham, Jenkins and Miller showed that the focus of these ensembles converges to the rogue wave of infinite order as the number of solitons grows. To find the lattice counterpart of this infinite-order limit, we first examine the genus-zero Ablowitz--Ladik modulation equations, which reduce to the dispersionless nonlinear Schr\"odinger equations for small fields. For the lattice profile whose semiclassical spectrum is the synchronized ladder, these equations do not admit a collapse of fixed shape once the field is of order one, and at infinite order the continuum focal scale also shrinks below the fixed lattice spacing. We therefore take the infinite-order limit in the scattering data, where the discrete eigenvalues condense onto the continuous spectrum and the focal fields converge to a nonzero lattice field of finite logarithmic mass. The resulting focal field satisfies an exact Painlev\'e-III B\"acklund chain, with the shift from one lattice site to the next given by a B\"acklund transformation. In the continuum limit, the B\"acklund chain converges to the Painlev\'e-III equation whose distinguished solution gives the focal profile of the infinite-order nonlinear Schr\"odinger rogue wave.
\end{abstract}



\section{Introduction}\label{sec:intro}

In the 1960s, Talanov~\cite{Talanov1965} found a self-similar finite-time collapse of a compactly supported parabolic density in the dispersionless focusing nonlinear Schr\"odinger (NLS) system, and Gurevich and Shvartsburg~\cite{GS1970} later constructed further exact solutions of these equations of nonlinear geometric optics. More than fifty years later, Suleimanov~\cite{Suleimanov2017} restored the dispersive term and found a special isomonodromic solution of the NLS equation that formally regularizes the Talanov collapse at small dispersion. This solution is now called the rogue wave of infinite order, and its profile at the focus satisfies a Painlev\'e-III equation. Buckingham, Jenkins and Miller~\cite{BJM2025} recently returned to Talanov's initial data itself, approximating it by reflectionless ensembles and proving that an infinite-order rogue wave resolves the dispersionless singularity at the focus. That route from Talanov's collapse to its dispersive focal structure passed through several developments. Kamvissis, McLaughlin and Miller~\cite{KMM2003} developed the semiclassical soliton-ensemble theory for focusing NLS, while Bertola and Tovbis~\cite{BT2013} described generic focusing NLS gradient catastrophe through the tritronqu\'ee solution of Painlev\'e I.
Bilman, Ling and Miller~\cite{BLM2020} obtained the infinite-order rogue wave as the limit of fundamental rogue waves of increasing order, which Gaillard had
constructed explicitly up to order eleven~\cite{Gaillard2015},
and characterized the limiting profile through a Riemann--Hilbert problem. Bilman and Miller~\cite{BM2025} later derived identities, asymptotic formulas and Painlev\'e representations for rogue waves of infinite order.

Together, this literature gives a detailed continuum theory of Talanov focusing for NLS. We explore herein its discrete analog for the Ablowitz--Ladik (AL) system~\cite{AL1975,AL1976},
\begin{equation}\label{eq:AL}
 i\dot q_n+(1+|q_n|^2)(q_{n+1}+q_{n-1})-2q_n=0,
 \qquad n\in\mathbb Z.
\end{equation}
The AL model is the prototypical integrable spatial discretization of
the NLS model~\cite{APT2004}, while it is often used as a starting point
for the analysis of the physically relevant yet nonintegrable
discrete NLS (DNLS) discretization of the NLS continuum model~\cite{Kevrekidis2009}.

Most work on extreme events in this setting has concerned nonzero or periodic backgrounds. Ankiewicz, Akhmediev and Soto-Crespo~\cite{AAS2010} obtained analytical expressions for the rogue waves of the AL on a nonzero background,
by analogy to the ones known in the continuum limit.
Akhmediev and Ankiewicz~\cite{AA2011} analyzed their recurrence and instability, and Ohta and Yang~\cite{OY2014} derived arbitrary-order rational solutions. Chen, Feng and Ling~\cite{CFL2021} developed inverse scattering for nonvanishing backgrounds, while Chen and Pelinovsky~\cite{CP2024} studied rogue waves on periodic standing waves. The finite ensembles considered here instead lie on the zero background {and decay exponentially in space. Their discrete eigenvalues are real, and the soliton of each eigenvalue, taken alone, is a stationary bright soliton.}
Liu, Shen and Geng~\cite{LSG2024} studied higher-order poles in this setting, while Chen, Fan, Wang, Yang and Zhang~\cite{ChenGas2026} considered dense soliton gases whose poles fill fixed spectral intervals. In our {infinite-order limit, in which the number $N$ of solitons tends to infinity,} the spectral geometry is different since every positive discrete eigenvalue approaches the band edge $\lambda=1$. Bilman and Buckingham~\cite{BB2019} studied the large-order limit of NLS solitons whose spectral data consist of a single pair of conjugate poles of order $2N$, so that one eigenvalue of growing multiplicity generates the solution. Our ensembles instead have $N$ distinct simple eigenvalues that approach the band edge while their total rapidity converges to a finite limit, and the limiting field does not have isolated discrete eigenvalues.
{Each positive discrete eigenvalue has the form $\lambda=e^\alpha$ with $\alpha>0$, and we call $\alpha$ the rapidity of the corresponding soliton. The name comes from special relativity, where the hyperbolic tangent of a sum of rapidities gives the composition of two velocities. In our setting a single soliton of rapidity $\alpha$ has peak amplitude $\sinh(2\alpha)$, and we show that the synchronized ensemble has peak amplitude $\sinh\bigl(2\sum_j\alpha_j\bigr)$, so that the rapidities of the constituents add inside a hyperbolic function. We call the sum $\sum_j\alpha_j$ the total rapidity of the ensemble.}
Just as important, we choose the scaling so that the total rapidity converges to a finite, nonzero limit.

To pursue this discrete analog, we briefly recall the spectral structure of Talanov data in the continuum. For the semiclassical focusing NLS equation
\[
 i\hbar\psi_t+\hbar^2\psi_{xx}+2|\psi|^2\psi=0
\]
with semicircular initial data $\psi(x,0)=A(x)=a\sqrt{1-x^2/w^2}$ on $|x|\le w$, the {eigenvalues of the Zakharov--Shabat spectral problem~\cite{ZakharovShabat1972} lie on the imaginary axis at points $is$ with $0<s<a$. Their exact values are not known in closed form, and the semiclassical soliton ensembles of Kamvissis, McLaughlin and Miller~\cite{KMM2003} and of Buckingham, Jenkins and Miller~\cite{BJM2025} replace them by their WKB approximation. This approximation uses the} Zakharov--Shabat phase integral{
\[
 \Phi(s)=\int_{A(x)>s}\sqrt{A(x)^2-s^2}\,\dd x,
\]
taken over the interval between the two turning points where $A(x)=s$. For the semicircle, $\Phi(s)$}
is half the area of an ellipse,
\begin{equation}\label{eq:intro-ZS-action}
 \Phi(s)=\frac{\pi w}{2a}(a^2-s^2).
\end{equation}
Hence the Bohr--Sommerfeld quantization rule places the $N=aw/(2\hbar)$ eigenvalues on the ladder
\begin{equation}\label{eq:intro-ZS-ladder}
 s_j^2=a^2\left(1-\frac{j+1/2}{N}\right),
 \qquad j=0,\ldots,N-1.
\end{equation}
A soliton associated with $s_j$ has frequency $4s_j^2/\hbar$, so neighboring solitons have frequency difference $4(s_j^2-s_{j+1}^2)/\hbar=4a^2/(N\hbar)$. Meanwhile, Talanov's semiclassical norming data alternate in sign, so matching the continuum scattering data on the lattice forces adjacent soliton phases to start $\pi$ apart. The solitons' relative phases then vanish simultaneously, and the entire ensemble comes into focus at $
 \tf_\mathrm{NLS}=\pi N\hbar/4a^2=\pi w/8a,$
which is the Talanov collapse time~\cite{Talanov1965}.

\begin{figure}[htbp]
\centering
\includegraphics[width=0.9\linewidth]{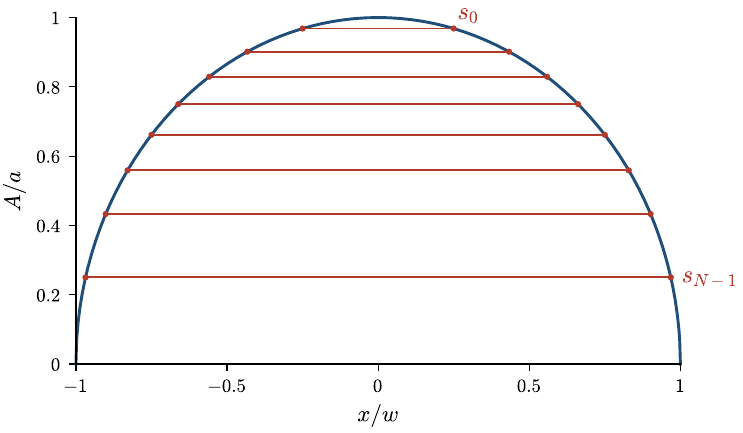}
\caption{Talanov's semicircular amplitude and its Bohr--Sommerfeld levels for $N=8$. The affine dependence of $\Phi$ on $s^2$ spaces the nonlinear frequencies equally.}
\label{fig:semicircle}
\end{figure}

Quite fortunately, the AL scattering problem has exactly the same dependence on $s^2$ that made the continuum construction work. It is well known that a stationary bright AL soliton with real eigenvalue $\lambda=e^\alpha>1$ has scattering frequency~\cite{APT2004}
\[
 \Omega(\lambda)=\lambda^2+\lambda^{-2}-2=4\sinh^2\alpha.
\]
Setting $s=\sinh\alpha$ therefore gives $\Omega(s)=4s^2$. Since the Talanov ladder~\eqref{eq:intro-ZS-ladder} is equally spaced in $s_j^2$, it remains equally spaced in the scattering frequency $\Omega(s)$. We therefore set $s_j=\sinh\alpha_j$ and use the alternating norming signs required by the continuum scattering data. The phases then align at
\begin{equation}
\tf=\frac{\pi N}{4a^2},
\end{equation}
which agrees with the Talanov focus time $\tf_\mathrm{NLS}$ at $\hbar=1$.

To realize these synchronized scattering data as an exact AL field, we seed a Darboux transformation with the vacuum potential $q_n=0$. At $\lambda_j=e^{\alpha_j}$, the norming constant $\gamma_j$ fixes the position and phase of the corresponding stationary soliton. The centering condition $|\gamma_j|=\lambda_j$ places every constituent at $n=0$, and the alternating signs already inherited from the continuum therefore give $\gamma_j=(-1)^j\lambda_j$. {Geng constructed the Darboux transformation of the AL spectral problem~\cite{Geng1989Darboux}, Ablowitz, Prinari and Trubatch treat it within their inverse scattering theory of the AL system~\cite{APT2004}, and Chen, Feng and Ling use it on nonzero backgrounds~\cite{CFL2021}. Following these works, together with the iterated Darboux constructions of Ling and collaborators for NLS-type systems~\cite{GLL2012,LZG2015,LZ2021}, we produce} an exact reflectionless AL $N$-soliton, matching the desired Talanov spectral data, through the $N$-fold dressing of the vacuum.

We then show that this construction achieves an optimal focusing in the following sense. At $t=\tf$, the ratios of the two Lax components at all $N$ spectral points have a common phase. At $n=0$, the Darboux recursion then adds the rapidities {$\alpha_j$ of the eigenvalues $\lambda_j=e^{\alpha_j}$} in the coordinate $\arsinh|q_0|$, giving
\begin{equation}\label{eq:intro-peak}
 |q_0(\tf)|=\sinh\left(2\sum_{j=0}^{N-1}\alpha_j\right).
\end{equation}
For arbitrary $n$ and $t$, a {single} Darboux transformation at $\lambda=e^\alpha$  {takes a solution $q$ of \eqref{eq:AL} to a new solution $\widehat q$, and Lemma~\ref{lem:one-step-bound} bounds the new field at every site by}
\[
 \arsinh|\widehat q_n|\le \arsinh|q_n|+2\alpha.
\]
Applying this inequality through the $N$-fold dressing of the vacuum gives
\[
 |q_n(t)|\le
 \sinh\left(2\sum_{j=0}^{N-1}\alpha_j\right)
\]
for every $n$ and $t$. The synchronized field reaches equality at $(n,t)=(0,\tf)$. The sum $\sum_n\log(1+|q_n|^2)$ is the first of the conserved quantities that Ablowitz and Ladik found for \eqref{eq:AL}~\cite{AL1976}. For a small field it is close to $\sum_n|q_n|^2$, and in the continuum limit it becomes the mass $\int|\psi|^2\dd x$ of NLS, so we refer to it as the logarithmic mass herein.
On the reflectionless real-spectrum class, the first trace identity is
\[
 \sum_{n\in\mathbb Z}\log(1+|q_n|^2)
 =4\sum_{j=0}^{N-1}\alpha_j.
\]
Fixing the logarithmic mass therefore fixes the sum of the rapidities, and the synchronized collision produces the largest possible peak in the class of reflectionless AL fields with {simple} real discrete spectrum and fixed logarithmic mass. For focusing NLS, Girotti, Grava, Jenkins, Mazzuca, McLaughlin and Yattselev~\cite{GGJMMY2025} identified the soliton parameters that maximize the peak of a reflectionless field at the interaction time, and Gkogkou, Mazzuca and McLaughlin~\cite{GMM2026} showed that these maximal-amplitude solutions, with randomly drawn eigenvalues and after a rescaling that removes their diverging amplitude, converge locally to a Painlev\'e-III profile when the eigenvalues have the form $v_j+i\mu_j$ with random $v_j$ and $\mu_j$, and to a Painlev\'e-V profile when the eigenvalues also have a term linear in $j$. Our limit differs from theirs in three respects. The lattice spacing stays fixed, the total rapidity stays finite so that the peak converges without rescaling, and the limiting profile satisfies an exact Painlev\'e-III B\"acklund chain at every finite total rapidity.

\begin{figure}[htbp]
\centering
\includegraphics[width=1\linewidth]{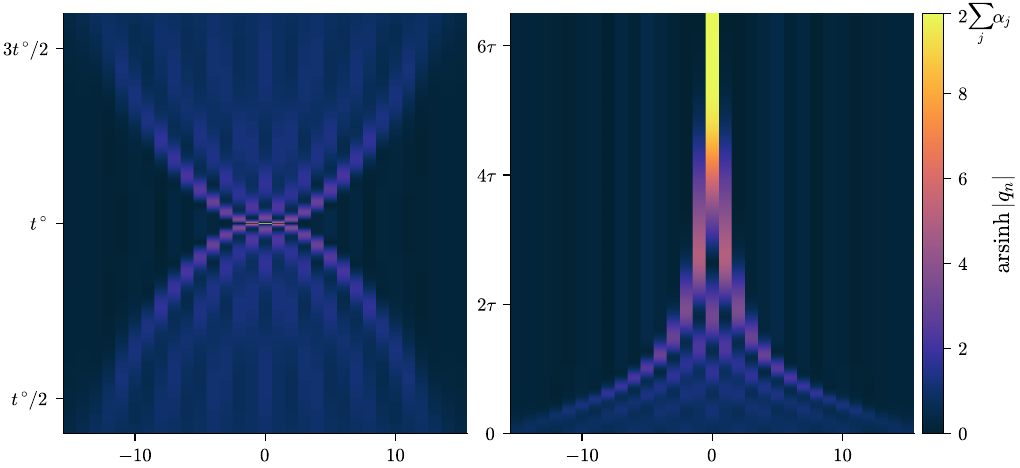}
\caption{The synchronized ensemble with $N=8$ and $a=1$ in linear time (left) and in logarithmic time approaching $\tf$, with $k\tau$ marking $\tf-t=10^{-k}\tf$ (right), which helps make the peak \eqref{eq:intro-peak} at $n=0$ visible.}
\label{fig:opener}
\end{figure}

The finite-order construction gives a family indexed by $N$, and we then turn to its infinite-order limit. In the NLS problem, the focal core contracts as $N$ grows, while the lattice spacing remains fixed. One can try to recover Talanov focusing from the Ablowitz--Ladik modulation equations. Miller, Ercolani, Krichever and Levermore constructed the finite-genus solutions of the AL equations~\cite{MillerErcolaniKricheverLevermore1995}, Miller, Ercolani and Levermore developed the modulation theory of these multiphase waves~\cite{MEL1996}, and Vereshchagin derived the single-phase averaged system~\cite{Vereshchagin2010}.
Section~\ref{sec:limits} shows that this route gives the Talanov focusing time at weak amplitude and does not reach the lattice field at the focus. As a dispersionless theory it loses validity once the focal core contracts to a few lattice sites, and at finite amplitude the profile that generates the synchronized ladder cannot collapse with a fixed shape (Proposition~\ref{prop:no-homothety}).

To overcome this obstacle, we instead take the infinite-order limit directly in the scattering data, while Equation~\eqref{eq:intro-peak} determines the relevant scaling. Indeed, if $a$ remains fixed, the total rapidity grows with $N$ and the focal amplitude diverges. We therefore set $a=c/N$ to keep the focal height finite and nonzero. Since $0<s_j\le c/N$,
\[
0<\alpha_j=\arsinh s_j\le \arsinh(c/N),
\]
so every rapidity tends to zero as $N\to\infty$. Meanwhile, a midpoint sum gives
\[
 \lim_{N\to\infty}\sum_{j=0}^{N-1}\alpha_j
 =\frac{2c}{3}=:\sigma.
\]
Thus the discrete eigenvalues $\lambda_j=e^{\alpha_j}$ condense at the band edge $\lambda=1$, while their total rapidity approaches the finite nonzero value $\sigma$.

We then allow the rapidities to vary with $N$. Let $\alpha_j^{(N)}$, $j=0,\ldots,N-1$, satisfy
\[
\lim_{N\to\infty}\max_{0\le j<N}\alpha_j^{(N)}=0,
\qquad
\lim_{N\to\infty}\sum_{j=0}^{N-1}\alpha_j^{(N)}
=\sigma\in(0,\infty).
\]
Let $Q^{(N)}$ denote the focal profile of the corresponding synchronized reflectionless $N$-soliton ensemble, and set
\[
v_n^{(N)}:=(-1)^NQ_n^{(N)}
\]
to remove its alternating overall sign. {With the norming constants of Section~\ref{sec:focal-limit}, each profile $v^{(N)}$ is real-valued, and so is every limit below.} Our main results are as follows.

\medskip
\noindent\textbf{Result 1 (Discrete focal limit).}
The profiles $v^{(N)}$ converge in $\ell^2(\mathbb Z)$ to an even field $v(\sigma)$. The corresponding Ablowitz--Ladik evolutions converge {uniformly on every finite set of sites $|n|\le L$ and every bounded time interval $|t|\le T$ around the focus}
to the global solution $V(t;\sigma)$ with $V(0;\sigma)=v(\sigma)$.

\medskip
\noindent\textbf{Result 2 (Painlev\'e-III B\"acklund chain).}
The limiting profiles form a family $v(\xi)$ indexed by the total rapidity $\xi>0$, and they solve a flow in $\xi$ that starts from the vacuum at $\xi=0$ and ends at $\xi=\sigma$. With the angles $\theta_0(\xi)=\arctan(e^{-2\xi})$ and $\theta_{n+1}(\xi)=\theta_n(\xi)+\arctan v_n(\xi)$, this rapidity flow satisfies
\begin{equation}\label{eq:intro-law}
 n v_n(\sigma)=2\sigma\sum_{k=1}^n\sin(2\theta_k(\sigma)).
\end{equation}
{We show that for each fixed $n$ the function $\mathsf u_n(\xi)=e^{2i\theta_n(\xi)}$ solves the third Painlev\'e equation $P_{\mathrm{III}}(D_6)$ in the variable $\xi$ with parameters $(\alpha,\beta,\gamma,\delta)=(2n-1,1-2n,1,-1)$. We also show that the shift $n\mapsto n+1$ is a B\"acklund transformation of this equation, which takes the solution $\mathsf u_n$ with parameters $(2n-1,1-2n,1,-1)$ to the solution $\mathsf u_{n+1}$ with parameters $(2n+1,-1-2n,1,-1)$.}

\medskip
\noindent\textbf{Result 3 (Scattering data, sum rules and tail).}
The limiting solution has no discrete eigenvalues, and its Jost coefficient~\cite{APT2004}{, the scattering coefficient $\mathcal A(z;q)$ whose zeros outside the unit circle are the discrete eigenvalues and whose reciprocal is the transmission coefficient (Section~\ref{sec:jost-coefficient}),} is
\begin{equation}\label{eq:intro-Einf}
 \mathcal A(z;V(t;\sigma))
 =
 \exp\left(-2\sigma\frac{z^2+1}{z^2-1}\right).
\end{equation}
The focal profile satisfies
\begin{equation}\label{eq:intro-sums}
 \sum_{n\in\mathbb Z}\log(1+v_n(\sigma)^2)
 =\sum_{n\in\mathbb Z}v_n(\sigma)v_{n+1}(\sigma)=4\sigma,
\end{equation}
and
\begin{equation}\label{eq:intro-tail}
 \limsup_{n\to\infty}n^{3/4}|v_n(\sigma)|
 =
 \left(\frac{2\log2}{\pi}\right)^{1/2}\sigma^{1/4}.
\end{equation}

\medskip
\noindent\textbf{Result 4 (Continuum confluence).}
Let {$\Psi(X,T)$}
denote the {solution of the} focusing NLS {equation $i\Psi_T+\frac12\Psi_{XX}+|\Psi|^2\Psi=0$}  whose initial data are the Painlev\'e-III focal profile {of the infinite-order rogue wave, normalized as in Bilman and Miller~\cite{BM2025} so that $\Psi(0,0)=4$}. For sufficiently small $\sigma$,
\begin{equation}\label{eq:intro-main-limit}
 \sup_{n\ge0}(1+n\sigma)^{5/4}
 \left|
 \frac{v_n(\sigma)}{\sigma}
 -\frac12\Psi\left(\frac{n\sigma}{2},0\right)
 \right|
 \le C\sigma^2.
\end{equation}
With $\eps=\sigma/2$, for every $T_0>0$,
\begin{equation}\label{eq:intro-spacetime}
 \sup_{n\in\mathbb Z,\ |T|\le T_0}
 \left|
 \eps^{-1}V_n\left(\frac{T}{2\eps^2};\sigma\right)-\Psi(n\eps,T)
 \right|
 \le C_{T_0}\sigma^2.
\end{equation}

{The discrete field in Result~4 is the focal profile $v_n(\sigma)$ of Result~1, and its time evolution is $V_n(t;\sigma)$. The field itself tends to zero as $\sigma\to0$, since its peak is $v_0(\sigma)=\sinh(2\sigma)$. The rescaled field $v_n(\sigma)/\sigma$ has a nonzero limit, which \eqref{eq:intro-main-limit} identifies on the continuum coordinate $X=n\sigma/2$. Each unit of $X$ then contains $2/\sigma$ lattice sites, and at the center both sides tend to $2$, since $v_0(\sigma)/\sigma\to2$ and $\frac12\Psi(0,0)=2$. In \eqref{eq:intro-spacetime} we apply the same rescaling, with $\eps=\sigma/2$, to the evolution, and lattice time $t$ becomes NLS time $T=2\eps^2t$. Figure~\ref{fig:spacetime} plots the rescaled fields $\eps^{-1}|V_n|$, whose height stays near $\Psi(0,0)=4$ as $\sigma$ decreases.}

Taken together, these results give a discrete counterpart of the continuum infinite-order rogue wave. The finite reflectionless ensembles lose their isolated eigenvalues as the poles condense at the band edge, yet the limit still retains a nontrivial scattering signature through the essential singularities of \eqref{eq:intro-Einf}. At fixed $\sigma$, the resulting field is already an exact solution of the Ablowitz--Ladik lattice, and its spatial structure is governed by a Painlev\'e-III B\"acklund chain. The sum rules and tail asymptotics characterize this discrete focal profile directly, while Result~4 shows that the B\"acklund chain converges, under the small-$\sigma$ scaling, to the Painlev\'e-III profile of the infinite-order NLS rogue wave. Thus, the band-edge condensation produces a discrete focal field whose small-$\sigma$ limit is the focal profile of the continuum infinite-order NLS rogue wave.

The paper proceeds from the finite synchronized ensembles to their infinite-order limit. Sections~\ref{sec:guess} and~\ref{sec:darboux} construct the reflectionless $N$-soliton ensembles and establish the sharp focal bound. Section~\ref{sec:limits} first examines the Ablowitz--Ladik modulation equations and identifies the finite-amplitude obstruction to a direct Talanov-type collapse, then takes the infinite-order limit in spectral space by condensing the discrete eigenvalues at the band edge while keeping the total rapidity finite. Sections~\ref{sec:painleve} and~\ref{sec:infinite-order} derive the Painlev\'e-III B\"acklund chain and determine the scattering data and asymptotic structure of the limiting field. Finally, in Section~\ref{sec:confluence}, we take the small-$\sigma$ limit and recover the infinite-order NLS rogue wave. {Appendix~\ref{app:modulation} derives the genus-zero AL modulation system, constructs the slowly varying lattice profile whose semiclassical spectrum is the synchronized ladder, and proves that this profile cannot collapse with a fixed shape (Proposition~\ref{prop:no-homothety}).}

\section{A synchronized AL soliton ensemble}\label{sec:guess}

We first briefly review the semiclassical scattering problem for the focusing NLS equation and its application to Talanov's semicircular initial data. For real, even, bell-shaped initial data $A(x)$, the Zakharov--Shabat eigenvalues~\cite{ZakharovShabat1972} lie on the imaginary axis, $\lambda=is$, with $0<s<a:=\max A$. The semiclassical soliton ensemble of~\cite{KMM2003} replaces the exact scattering data by their WKB approximation. The eigenvalues satisfy
\begin{equation}\label{eq:BS-ZS}
 \Phi(s_j)=\pi\hbar\left(j+\frac12\right),
 \qquad
 \Phi(s)=\int_{A(x)>s}\sqrt{A(x)^2-s^2}\,\dd x,
 \qquad
 j=0,\ldots,N-1.
\end{equation}
The reflection coefficient is set to zero and the norming constants alternate in sign. The number of solitons is $N=\Phi(0)/(\pi\hbar)$. Buckingham, Jenkins and Miller~\cite{BJM2025} work along the sequence of semiclassical parameters for which this quantity is an integer. For Talanov's semicircle, \eqref{eq:BS-ZS} gives the ladder~\eqref{eq:intro-ZS-ladder} introduced above. Together with the alternating norming signs, these data produce the synchronized continuum ensemble with focus at $\tf_{\mathrm{NLS}}$. Appendix~\ref{app:modulation} uses the lattice form of \eqref{eq:BS-ZS} to identify the slowly varying lattice profile whose semiclassical action generates this ladder.

Now, recall that the AL system~\eqref{eq:AL} is the compatibility condition of the Lax pair~\cite{AL1975,AL1976}
\begin{equation}\label{eq:lax}
 y_{n+1}=T_n(z)y_n,
 \qquad
 \dot y_n=\mathcal V_n(z)y_n,
\end{equation}
with
\begin{equation}\label{eq:T}
 T_n(z)=
 \begin{pmatrix}
 z&q_n\\
 -\overline q_n&z^{-1}
 \end{pmatrix}
\end{equation}
and
\begin{equation}\label{eq:V}
 \mathcal V_n(z)=i
 \begin{pmatrix}
 z^2-1+q_n\overline q_{n-1}
 &
 zq_n-z^{-1}q_{n-1}
 \\
 z^{-1}\overline q_n-z\overline q_{n-1}
 &
 1-z^{-2}-q_{n-1}\overline q_n
 \end{pmatrix}.
\end{equation}
Equation~\eqref{eq:AL} is equivalent to $\dot T_n=\mathcal V_{n+1}T_n-T_n\mathcal V_n$. Since $\det T_n=1+|q_n|^2$, we normalize the spatial problem by
\begin{equation}\label{eq:U}
 U_n(z)=\frac{T_n(z)}{\sqrt{1+|q_n|^2}}.
\end{equation}
Then $\det U_n=1$, and $U_n$ is unitary on the unit circle $|z|=1${. For fields that decay as $|n|\to\infty$, the continuous spectrum is the whole unit circle~\cite{APT2004}.}
We use the decaying-data scattering conventions and soliton parametrization of Ablowitz, Prinari and Trubatch~\cite{APT2004}.

When $q_n\to0$ as $|n|\to\infty$, $U_n(z)$ approaches the vacuum transfer matrix $\diag(z,z^{-1})$, and the discrete eigenvalues are the points off the unit circle where the spatial problem has a solution decaying at both ends. Since $T_n(-z)=-\sigma_3T_n(z)\sigma_3$ with $\sigma_3=\diag(1,-1)$, and $\overline{T_n(1/\overline z)}$ is similar to $T_n(z)$, each discrete eigenvalue $z$ occurs together with $-z$, $1/\overline z$ and $-1/\overline z$. A stationary bright soliton corresponds to a real quartet, and we write its positive member outside the unit circle as $\lambda=e^\alpha>1$.
As in the introduction, we call $\alpha$ the rapidity of the soliton, and Theorem~\ref{thm:fusion} shows that the rapidities of the constituents add at the focus.

We now transplant the synchronized continuum spectrum to the lattice. On the vacuum $q\equiv0$, the Lax pair at $\lambda=e^\alpha>1$ has the solution
\begin{equation}\label{eq:vacuum-mode}
 y_n(\lambda,\gamma,t)=
 \begin{pmatrix}
 \lambda^n e^{i(\lambda^2-1)t}\\
 \gamma\lambda^{-n}e^{i(1-\lambda^{-2})t}
 \end{pmatrix},
 \qquad \gamma\ne0.
\end{equation}
Its component ratio is
\begin{equation}\label{eq:vacuum-ratio}
 \frac{f_n}{g_n}
 =\frac{\lambda^{2n}}{\gamma}e^{i\Omega t},
 \qquad
 \Omega=\lambda^2+\lambda^{-2}-2
 =4\sinh^2\alpha.
\end{equation}
Writing $s=\sinh\alpha$ turns this into the frequency law $\Omega=4s^2$, and we use this relation between the continuum variable $s$ and the rapidity $\alpha$ throughout.
The parameter $\gamma$ fixes the position and phase of the corresponding soliton. Section~\ref{sec:darboux} shows that $|\gamma|=\lambda$ centers a stationary constituent at $n=0$. The alternating signs inherited from the continuum scattering data therefore give
\begin{equation}\label{eq:gamma-signs}
 \gamma_j=(-1)^j\lambda_j.
\end{equation}
Every constituent is centered at the origin, and neighboring discrete modes begin $\pi$ out of phase.
Order the positive representatives so that $s_0>\cdots>s_{N-1}>0$. Since $\Omega_j=4s_j^2$, simultaneous phase alignment at time $\tf$ holds when every adjacent pair advances by the same relative phase $\pi$,
\begin{equation}\label{eq:equal-gaps}
 (\Omega_j-\Omega_{j+1})\tf=\pi,
 \qquad
 0\le j<N-1.
\end{equation}
Equivalently,
\begin{equation}\label{eq:squared-gaps}
 s_j^2-s_{j+1}^2=\frac{\pi}{4\tf}.
\end{equation}
Alignment holds more generally whenever each relative phase advance $(\Omega_j-\Omega_{j+1})\tf$ is an odd multiple of $\pi$. The choice \eqref{eq:equal-gaps} of the advance $\pi$ for every adjacent pair gives an arithmetic progression in $s_j^2$, and we use the midpoint progression~\eqref{eq:intro-ZS-ladder} that Talanov's semiclassical data produce to define the lattice ensemble.
\begin{definition}[The synchronized AL soliton ensemble]\label{def:ladder}
For $N\ge1$ and $a>0$, let $s_j$ be given by~\eqref{eq:intro-ZS-ladder} and define
\begin{equation}
 \alpha_j=\arsinh s_j,
 \qquad
 \lambda_j=e^{\alpha_j},
 \qquad
 \gamma_j=(-1)^j\lambda_j,
 \qquad
 j=0,\ldots,N-1.
\end{equation}
The synchronized ensemble is the solution $q^{\rm E}_n(t)$ of \eqref{eq:AL} obtained by applying the corresponding $N$ Darboux transformations to the vacuum.
\end{definition}
For this ensemble,
\begin{equation}\label{eq:tstar}
 \Omega_j-\Omega_{j+1}=\frac{4a^2}{N},
 \qquad
 \tf=\frac{\pi N}{4a^2}.
\end{equation}
At $t=\tf$, equation~\eqref{eq:vacuum-ratio} gives
\begin{equation}\label{eq:aligned-ratios}
 \frac{f_n^{(j)}}{g_n^{(j)}}(\tf)
 =e^{i\theta_*}\lambda_j^{2n-1},
 \qquad
 \theta_*=\pi\left(N-\frac12\right),
\end{equation}
independently of $j$. Hence all $N$ discrete modes have a common phase at the AL focus.

\section{Sharp focusing of the synchronized ensemble}\label{sec:darboux}

Darboux transformations are a standard tool in integrable systems theory~\cite{MS1991,RS2002,GHZ2005} because they insert an eigenvalue into a known solution while keeping the reflection coefficient zero. Ablowitz, Prinari and Trubatch describe the method within the AL system~\cite{APT2004};
see also~\cite{Geng1989Darboux}. Ling and collaborators use iterated Darboux transformations to construct high-order solutions of NLS-type equations~\cite{GLL2012,LZG2015}; Bilman, Ling and Miller obtain the rogue wave of infinite order by passing such iterations to infinite order~\cite{BLM2020}. Chen, Feng and Ling, and Chen and Pelinovsky, use related transformations on nonzero backgrounds~\cite{CFL2021,CP2024}. Proceeding along these lines, we apply $N$ Darboux transformations, using the vacuum as the seed, to construct the reflectionless ensemble given in Definition~\ref{def:ladder}.  To this end, we use the normalization of the Lax matrices $T_n$ and $V_n$ in \eqref{eq:T}--\eqref{eq:V}.

\subsection{Building the ensemble by Darboux transformations}

Let $y_n=(f_n,g_n)^T$ solve both Lax equations at a real point $\lambda>1$, and define
\begin{equation}\label{eq:AB}
 A_n=\lambda^{-1}|f_n|^2+\lambda|g_n|^2,\qquad B_n=\lambda|f_n|^2+\lambda^{-1}|g_n|^2,
\end{equation}
together with
\begin{equation}\label{eq:D-coeffs}
 d_n=-\frac{B_n}{A_n},\qquad b_n=-(\lambda^2-\lambda^{-2})\frac{f_n\overline g_n}{A_n},\qquad c_n=-\overline b_n.
\end{equation}
Both quadratic forms in \eqref{eq:AB} are positive for a nonzero vector, so every expression in Equation~\eqref{eq:D-coeffs} is well-defined.

\begin{proposition}[Darboux covariance]\label{prop:darboux}
The matrix
\begin{equation}\label{eq:D}
 D_n(z)=\begin{pmatrix}z+d_nz^{-1}&b_n\\ c_n&z^{-1}+d_nz\end{pmatrix}
\end{equation}
and the field
\begin{equation}\label{eq:dressing}
 \qhat_n=\frac{q_n-b_n}{d_n}=-\frac{q_n A_n+(\lambda^2-\lambda^{-2})f_n\overline g_n}{B_n}
\end{equation}
satisfy
\begin{equation}\label{eq:D-cov}
 D_{n+1}(z)T_n(z;q)=T_n(z;\qhat)D_n(z),\qquad \dot D_n+D_n\mathcal V_n(q)=\mathcal V_n(\qhat)D_n.
\end{equation}
Consequently, $\qhat$ solves \eqref{eq:AL} whenever $q$ does.
\end{proposition}
{Geng~\cite{Geng1989Darboux} and Ablowitz, Prinari and Trubatch~\cite{APT2004} give this transformation for the AL spectral problem. We use it in the normalization \eqref{eq:T}--\eqref{eq:V} with the coefficients \eqref{eq:D-coeffs}, and Appendix~\ref{app:darboux} proves Proposition~\ref{prop:darboux} in that normalization.}

As a consistency check, note that one dressing of the vacuum seed \eqref{eq:vacuum-mode} gives the AL one-soliton. After this single step, at $t=0$, equation~\eqref{eq:dressing} becomes
\begin{equation}\label{eq:one-soliton}
 \qhat_n=-\sinh(2\alpha)\frac{\overline\gamma}{|\gamma|}\sech\bigl(2\alpha(n-n_c)\bigr),\qquad n_c=\frac{\log|\gamma|}{2\alpha}-\frac12,
\end{equation}
which follows from $f_n\overline g_n=\overline\gamma$ and
\[
 B_n=\lambda^{2n+1}+|\gamma|^2\lambda^{-2n-1}=2|\gamma|\cosh(2\alpha n+\alpha-\log|\gamma|).
\]
For $t\ne0$, the time evolution multiplies \eqref{eq:one-soliton} by the phase factor $e^{i\Omega(\lambda)t}$. Recall that we choose $|\gamma|=\lambda$ in \eqref{eq:gamma-signs} because this choice puts $n_c=0$.

To insert several eigenvalues, we multiply each remaining vacuum eigenvector by the Darboux matrices of the previous steps,
\begin{equation}\label{eq:spectators}
 y_n^{(m)}(\lambda_l)=D_n^{(m-1)}(\lambda_l)\cdots D_n^{(0)}(\lambda_l)y_n^{(0)}(\lambda_l),\qquad l\ge m,
\end{equation}
and the two relations in \eqref{eq:D-cov}, applied once for each Darboux matrix in the product, show that $y_n^{(m)}(\lambda_l)$ solves both Lax equations at $\lambda_l$ with the field obtained after $m$ dressings. Since
\begin{equation}\label{eq:det-D}
 \det D_n(z)=d_nz^{-2}(z^2-\lambda^2)(z^2-\lambda^{-2}),
\end{equation}
the propagated vectors stay nonzero at the other distinct spectral points. Iterating inserts all $\lambda_j$. At each step $b_n\to0$ and $d_n\to-\lambda^{\pm2}$ as $n\to\pm\infty$, so $D_n(z)$ is asymptotically diagonal and maps a solution without a reflected wave on $|z|=1$ to another such solution. The field $q^{\rm E}$ of Definition~\ref{def:ladder} is therefore reflectionless.

\subsection{Antiperiodicity}

The first consequence of the ladder is that the whole ensemble is antiperiodic in time.

\begin{theorem}\label{thm:period}
The ensemble of Definition~\ref{def:ladder} satisfies
\begin{equation}\label{eq:antiperiod}
 q_n(t+2\tf)=-q_n(t),\qquad |q_n(t+2\tf)|=|q_n(t)|.
\end{equation}
At $t=\tf$, all vacuum ratios have the common phase in \eqref{eq:aligned-ratios}.
\end{theorem}
\begin{proof}
For $G_\phi=\diag(e^{i\phi/2},e^{-i\phi/2})$, the replacements $q\mapsto e^{i\phi}q$ and $y\mapsto G_\phi y$ give
\[
 T(z;e^{i\phi}q)=G_\phi T(z;q)G_\phi^{-1},\qquad D\mapsto G_\phi D G_\phi^{-1},\qquad \qhat\mapsto e^{i\phi}\qhat,
\]
so multiplying every seed ratio $f_n^{(j)}/g_n^{(j)}$ by $e^{i\phi}$ multiplies the dressed field by $e^{i\phi}$. By \eqref{eq:vacuum-ratio}, advancing time by $2\tf$ multiplies the $j$th seed ratio by $e^{2i\Omega_j\tf}$, and for the ladder
\[
 2\tf\Omega_j=\bigl[2(N-j)-1\bigr]\pi,\qquad e^{2i\Omega_j\tf}=-1,\qquad j=0,\ldots,N-1.
\]
Taking $\phi=\pi$ gives $q_n(t+2\tf)=-q_n(t)$. At $t=\tf$, \eqref{eq:vacuum-ratio} with $\gamma_j^{-1}=(-1)^j\lambda_j^{-1}$ and $\Omega_j\tf=\pi(N-j-\tfrac12)$ gives
\[
 \frac{f_n^{(j)}}{g_n^{(j)}}(\tf)=(-1)^je^{i\pi(N-j-\frac12)}\lambda_j^{2n-1}=e^{i\pi(N-\frac12)}\lambda_j^{2n-1}.
\]
 {The phase factor $e^{i\pi(N-\frac12)}$ on the right does not depend on $j$, and it is the common phase $e^{i\theta_*}$ in \eqref{eq:aligned-ratios}.}
\end{proof}

\subsection{The amplitude at the focus}

At $t=\tf$, every vacuum ratio in \eqref{eq:aligned-ratios} has the factor $e^{i\theta_*}$. By the phase covariance in the proof of Theorem~\ref{thm:period}, dividing every seed ratio by $e^{i\theta_*}$ divides the dressed field by $e^{i\theta_*}$, so we work with the real ratios $\rho_l^{(0)}(n)=\lambda_l^{2n-1}$ and the field $e^{-i\theta_*}q^{\rm E}_n(\tf)$. For any ordering of the distinct eigenvalues, set
\begin{equation}\label{eq:running-product}
 \Lambda_m=\prod_{j<m}\lambda_j,\qquad \sigma_m=\log\Lambda_m=\sum_{j<m}\alpha_j .
\end{equation}
The next lemma evaluates each Darboux step at the focal site by adding its rapidity to the running sum.

\begin{lemma}\label{lem:fusion-induction}
Let $q^{(m)}$ be the field obtained from the vacuum by $m$ dressings with the seed ratios $\rho_l^{(0)}(n)=\lambda_l^{2n-1}$, and for $l\ge m$ let $\rho_l^{(m)}(n)$ be the component ratio of $y_n^{(m)}(\lambda_l)$. At $n=0$,
\begin{equation}\label{eq:fusion-invariant}
 q_0^{(m)}=(-1)^m\sinh(2\sigma_m),\qquad \rho_l^{(m)}(0)=\frac{(-1)^m}{\Lambda_m^2\lambda_l},\quad l\ge m.
\end{equation}
\end{lemma}
\begin{proof}
We argue by induction on $m$. At $m=0$, $\Lambda_0=1$ and $\sigma_0=0$, so \eqref{eq:fusion-invariant} states $q_0^{(0)}=0$ and $\rho_l^{(0)}(0)=\lambda_l^{-1}$, which are the vacuum values. Suppose \eqref{eq:fusion-invariant} holds at step $m$, and write $\chi=(-1)^m$, $\beta=\Lambda_m^{-2}$ and $\lambda=\lambda_m$. Scale the next seed at $n=0$ to $(\chi\beta/\lambda,1)^T$. Then
\[
 A_0=\beta^2\lambda^{-3}+\lambda,\qquad B_0=\lambda^{-1}(1+\beta^2),\qquad f_0\overline g_0=\chi\beta\lambda^{-1},
\]
and equation~\eqref{eq:dressing} gives
\begin{equation}\label{eq:fusion-step}
 q_0^{(m+1)}=-\frac\chi2(\beta^{-1}\lambda^2-\beta\lambda^{-2})=(-1)^{m+1}\sinh\bigl(2\log(\Lambda_m\lambda)\bigr).
\end{equation}
For $l>m$, multiplying $y_0^{(m)}(\lambda_l)$ by $D_0(\lambda_l)$ gives
\begin{equation}\label{eq:ratio-update}
 \rho_l^{(m+1)}=\frac{(\lambda_l+d_0\lambda_l^{-1})\rho_l^{(m)}+b_0}{c_0\rho_l^{(m)}+\lambda_l^{-1}+d_0\lambda_l}.
\end{equation}
With $M=\beta^2+\lambda^4$,
\[
 d_0=-\frac{\lambda^2(1+\beta^2)}M,\qquad b_0=-\frac{\chi\beta(\lambda^4-1)}M,\qquad c_0=-b_0 .
\]
Substituting $\rho_l^{(m)}=\chi\beta/\lambda_l$ into the numerator and denominator of \eqref{eq:ratio-update} gives, respectively,
\[
 \frac{\chi\beta(1+\beta^2)(\lambda_l^2-\lambda^2)}{M\lambda_l^2},\qquad \frac{\lambda^2(1+\beta^2)(\lambda^2-\lambda_l^2)}{M\lambda_l},
\]
whose quotient is $-\chi\beta/(\lambda^2\lambda_l)$. Together with \eqref{eq:fusion-step}, this is \eqref{eq:fusion-invariant} at $m+1$.
\end{proof}

\begin{theorem}[The value at the focus]\label{thm:fusion}
For $N\ge1$ and $a>0$, let $q^{\rm E}$ be the synchronized ensemble of Definition~\ref{def:ladder}, with rapidities $\alpha_0,\ldots,\alpha_{N-1}$, and let $\tf=\pi N/(4a^2)$. Then
\begin{equation}\label{eq:fusion}
 q^{\rm E}_0(\tf)=-i\sinh\Bigl(2\sum_{j=0}^{N-1}\alpha_j\Bigr).
\end{equation}
\end{theorem}
\begin{proof}
Fix an ordering of the eigenvalues. Lemma~\ref{lem:fusion-induction} with $m=N$ gives $q_0^{(N)}=(-1)^N\sinh(2\sigma_N)$ for the field built from the real seed ratios $\lambda_l^{2n-1}$. The seed ratios of $q^{\rm E}$ at $\tf$ are $e^{i\theta_*}\lambda_l^{2n-1}$ with $\theta_*=\pi(N-\tfrac12)$, so the phase covariance in the proof of Theorem~\ref{thm:period} gives
\[
 q^{\rm E}_0(\tf)=e^{i\theta_*}q_0^{(N)}=(-1)^Ne^{i\pi(N-\frac12)}\sinh(2\sigma_N)=-i\sinh(2\sigma_N),
\]
and $\sigma_N=\sum_{j=0}^{N-1}\alpha_j$.
\end{proof}

{Both the focusing time $\tf$ and the focal value \eqref{eq:fusion} can be checked against the exact ensemble. Figure~\ref{fig:opener} shows the synchronized ensemble with $N=8$ and $a=1$, computed from the Darboux recursion, and its modulus reaches $\sinh(2\sum_j\alpha_j)$ at $(n,t)=(0,\tf)$.} In the amplitude coordinate $\varphi=\arsinh|q|$, a single soliton of rapidity $\alpha$ has height $2\alpha$ by \eqref{eq:one-soliton}, and Theorem~\ref{thm:fusion} says that the height of the ensemble at the focus is $2\sum_j\alpha_j$, the sum of the single-soliton heights. In the next subsection we show that $\sinh(2\sum_j\alpha_j)$ bounds $|q_n(t)|$ for every dressing of the vacuum, and in Section~\ref{sec:limits} we use this bound to choose how the eigenvalues scale with $N$ so that the peak stays finite.

\subsection{A global amplitude bound}

Noticing that, in the proof of Lemma~\ref{lem:fusion-induction}, each Darboux step raises $\arsinh|q_0|$ at the focus by exactly $2\alpha$, we now show that a Darboux step raises $\arsinh|q_n|$ by at most $2\alpha$ at every site and time. {At the focus of the synchronized ensemble every step attains this bound, and Corollary~\ref{cor:peak} below shows that phase synchronization gives the largest superposition of amplitudes that any choice of norming constants allows.}

\begin{lemma}[One-step bound]\label{lem:one-step-bound}
For a Darboux step at $\lambda=e^\alpha>1$,
\begin{equation}\label{eq:one-step-bound}
 |\qhat_n|\le\sinh\bigl(\arsinh|q_n|+2\alpha\bigr).
\end{equation}
\end{lemma}
\begin{proof}
Put $Q=|q_n|$, $F=\sqrt\lambda\,|f_n|$ and $G=|g_n|/\sqrt\lambda$. The triangle inequality in \eqref{eq:dressing} bounds $|\qhat_n|$ by a Rayleigh quotient,
\begin{gather*}
 |\qhat_n|\le\frac{Qe^{-2\alpha}F^2+2\sinh(2\alpha)FG+Qe^{2\alpha}G^2}{F^2+G^2}=\frac{v^TMv}{v^Tv},\\
 v=\begin{pmatrix}F\\G\end{pmatrix},
 \qquad
 M=\begin{pmatrix}Qe^{-2\alpha}&\sinh(2\alpha)\\\sinh(2\alpha)&Qe^{2\alpha}\end{pmatrix}.
\end{gather*}
The Rayleigh quotient $v^TMv/v^Tv$ is at most the larger eigenvalue of the symmetric matrix $M$, so
\[
 |\qhat_n|\le Q\cosh(2\alpha)+\sqrt{1+Q^2}\sinh(2\alpha)=\sinh\bigl(\arsinh Q+2\alpha\bigr).
\]
\end{proof}

\begin{corollary}[Global peak]\label{cor:peak}
Let $\lambda_j=e^{\alpha_j}>1$, $j=0,\ldots,N-1$, be distinct, and let $q$ be the field obtained by applying the $N$ Darboux transformations at these points to the vacuum, with any nonzero constants $\gamma_j$ in \eqref{eq:vacuum-mode}. Then
\begin{equation}\label{eq:global-bound}
 |q_n(t)|\le\sinh\Bigl(2\sum_{j=0}^{N-1}\alpha_j\Bigr),\qquad n\in\Z,\quad t\in\R.
\end{equation}
For the synchronized ensemble $q^{\rm E}$ of Definition~\ref{def:ladder}, equality holds at $(n,t)=(0,\tf)$, so that
\begin{equation}\label{eq:global-peak}
 \sup_{n\in\Z,\,t\in\R}|q^{\rm E}_n(t)|=|q^{\rm E}_0(\tf)|=\sinh\Bigl(2\sum_{j=0}^{N-1}\alpha_j\Bigr).
\end{equation}
\end{corollary}
\begin{proof}
Let $q^{(m)}$ be the field after the first $m$ Darboux transformations, so that $q^{(0)}=0$ and $q^{(N)}=q$. Lemma~\ref{lem:one-step-bound} holds at every site and time, and the function $x\mapsto\arsinh x$ is increasing on $\R$, so
\[
 \arsinh|q_n^{(m+1)}(t)|\le\arsinh|q_n^{(m)}(t)|+2\alpha_m,\qquad m=0,\ldots,N-1.
\]
Summing over $m$ gives $\arsinh|q_n(t)|\le2\sum_{j=0}^{N-1}\alpha_j$, and since $x\mapsto\sinh x$ is also increasing on $\R$, this gives \eqref{eq:global-bound}. Theorem~\ref{thm:fusion} gives $|q^{\rm E}_0(\tf)|=\sinh\bigl(2\sum_{j=0}^{N-1}\alpha_j\bigr)$, which is \eqref{eq:global-peak}.
\end{proof}

Corollary~\ref{cor:peak} is the AL counterpart of the bound $|\psi_N(x,t)|\le\sum_k\mu_k$ on reflectionless focusing NLS fields with soliton amplitudes $\mu_k$, which Girotti et al.\ recently showed is attained by a synchronous collision~\cite{GGJMMY2025}. Since the AL soliton at $e^{\alpha}$ has amplitude $\sinh(2\alpha)$, the two bounds agree to leading order for weak solitons. Indeed, with $s_j=\sinh\alpha_j$ the continuum amplitudes are $\mu_j=2s_j$, and
\[
 \sinh\Bigl(2\sum_j\alpha_j\Bigr)=2\sum_j\alpha_j+O\Bigl(\bigl(\textstyle\sum_j\alpha_j\bigr)^3\Bigr),\qquad \sum_j\mu_j=2\sum_j\alpha_j+O\Bigl(\textstyle\sum_j\alpha_j^3\Bigr).
\]

\subsection{The largest peak at fixed mass}\label{sec:trace}

Corollary~\ref{cor:peak} bounds the peak in terms of the eigenvalues $\lambda_j=e^{\alpha_j}$ of the Lax pair. In Section~\ref{sec:limits} we follow a family of synchronized ensembles whose eigenvalues all tend to the band edge $z=1$ while $\sum_j\alpha_j$ stays finite, and the limiting field does not have isolated eigenvalues, so we need a quantity of the field itself that keeps track of $\sum_j\alpha_j$.

The natural candidate is the logarithmic mass
\begin{equation}\label{eq:I1}
 I_1(q)=\sum_{n\in\Z}\log\bigl(1+|q_n|^2\bigr),
\end{equation}
which is conserved by \eqref{eq:AL}, and the next proposition shows that it equals $4\sum_j\alpha_j$ on every dressing of the vacuum. Identities, such as this, that express a conserved quantity through the spectral data are called trace identities in the literature. The name goes back to the regularized trace formula of Gelfand and Levitan for Sturm--Liouville operators~\cite{GL1953}, and Zakharov and Faddeev used such identities to express the conserved quantities of the KdV equation through its scattering data~\cite{ZF1971}. The AL system has an infinite family of conserved quantities~\cite{AL1976}, each tied to the scattering data by a trace identity that comes from expanding the transmission coefficient~\cite{APT2004}, and $I_1$ is the first of them. For reflectionless fields the first trace identity reduces to the one in the next proposition, which we prove directly from the Darboux construction. In Section~\ref{sec:limits} the identity gives the mass $4\sigma_N$ of the synchronized ensemble at each finite $N$, and in Section~\ref{sec:infinite-order} we show that these masses converge to the mass $4\sigma$ of the limiting field, so that pointwise convergence of the synchronized ensembles improves to convergence in $\ell^2(\Z)$.

\begin{proposition}[First trace identity]\label{prop:trace}
Let $\lambda_j=e^{\alpha_j}>1$, $j=0,\ldots,N-1$, be distinct, and let $q$ be the field obtained by applying the $N$ Darboux transformations at these points to the vacuum, with any nonzero constants $\gamma_j$ in \eqref{eq:vacuum-mode}. Then
\begin{equation}\label{eq:mass-peak}
 I_1(q)=4\sum_{j=0}^{N-1}\alpha_j,\qquad |q_n(t)|\le\sinh\bigl(I_1(q)/2\bigr),\qquad n\in\Z,\quad t\in\R.
\end{equation}
\end{proposition}
\begin{proof}
Consider one Darboux transformation at $\lambda=e^\alpha$, taking $q$ to $\qhat$. Taking determinants in the first relation of \eqref{eq:D-cov} gives
\[
 \det D_{n+1}(z)\,\det T_n(z;q)=\det T_n(z;\qhat)\,\det D_n(z).
\]
By \eqref{eq:T}, $\det T_n(z;q)=1+|q_n|^2$, and by \eqref{eq:det-D}, $\det D_n(z)=d_nz^{-2}(z^2-\lambda^2)(z^2-\lambda^{-2})$. For any $z$ with $z^2\ne\lambda^{\pm2}$ the factor $z^{-2}(z^2-\lambda^2)(z^2-\lambda^{-2})$ cancels, and since $d_n<0$,
\[
 d_{n+1}\bigl(1+|q_n|^2\bigr)=d_n\bigl(1+|\qhat_n|^2\bigr),
 \qquad
 \log\bigl(1+|\qhat_n|^2\bigr)-\log\bigl(1+|q_n|^2\bigr)=\log\frac{d_{n+1}}{d_n}.
\]
Summing over $-K\le n\le K$, the right side telescopes,
\[
 \sum_{n=-K}^{K}\Bigl[\log\bigl(1+|\qhat_n|^2\bigr)-\log\bigl(1+|q_n|^2\bigr)\Bigr]=\log\frac{d_{K+1}}{d_{-K}}.
\]
As $n\to\pm\infty$, $d_n\to-\lambda^{\pm2}$, so letting $K\to\infty$ gives
\[
 I_1(\qhat)-I_1(q)=\log\frac{-\lambda^{2}}{-\lambda^{-2}}=4\log\lambda=4\alpha .
\]
Now let $q^{(m)}$ be the field after the first $m$ Darboux transformations, so that $q^{(0)}=0$ and $q^{(N)}=q$. Since $I_1(0)=0$,
\[
 I_1(q)=\sum_{m=0}^{N-1}\Bigl[I_1\bigl(q^{(m+1)}\bigr)-I_1\bigl(q^{(m)}\bigr)\Bigr]=4\sum_{j=0}^{N-1}\alpha_j ,
\]
which is the first identity in \eqref{eq:mass-peak}. Corollary~\ref{cor:peak} then gives $|q_n(t)|\le\sinh\bigl(2\sum_j\alpha_j\bigr)=\sinh\bigl(I_1(q)/2\bigr)$.
\end{proof}

Since the synchronized ensemble attains the bound in Proposition~\ref{prop:trace} at the focus by Theorem~\ref{thm:fusion}, it has the largest peak among reflectionless fields with {distinct} real eigenvalues and a given logarithmic mass. The proof bounds one Darboux step at a time and never needs the shape of the focal profile. It does need the field to be a dressing of the vacuum, so it does not cover fields whose reflection coefficient is nonzero.

\section{Construction of the infinite-order soliton}\label{sec:limits}

In the continuum, modulation theory accounts for the Talanov collapse.
Indeed, the genus-zero modulation equations for the Ablowitz--Ladik system follow from the work of Hays, Levermore and
Miller~\cite[Eq.~(15) and erratum]{HLM1994}, while Miller,
Ercolani, Krichever and
Levermore~\cite{MillerErcolaniKricheverLevermore1995}
developed the finite-genus modulation theory.
In terms of the logarithmic density $w=\log(1+|q|^2)$
and the local wavenumber $\kappa$, the genus-zero equations
take the Hamiltonian form
\begin{equation}\label{eq:main-modulation}
 w_T+\partial_X\mathcal U_\kappa=0,
 \qquad
 \kappa_T+\partial_X\mathcal U_w=0,
 \qquad
 \mathcal U(w,\kappa)=-2(e^w-1)\cos\kappa.
\end{equation}
Appendix~\ref{app:modulation} shows that when $|q|=O(\delta)$
and $\kappa=O(\delta)$, so that $w=O(\delta^2)$,
these equations reduce at leading order to the dispersionless
focusing NLS equations as $\delta\to0$.
In this regime, Talanov's parabolic density collapses at
the focusing time obtained from the synchronized spectral ladder.

At finite amplitude, we ask whether the logarithmic density
can undergo a collapse of Talanov type, retaining the shape
of its initial profile $H(X)=w(X,0)$ while contracting in width:
\begin{equation}\label{eq:main-homothety}
 w(X,T)=\ell(T)^{-1}H(X/\ell(T)),
 \qquad
 \ell(0)=1,
 \qquad
 \kappa(X,0)=0.
\end{equation}
The factor $\ell(T)^{-1}$ preserves the mass
$\int w\,\dd X$ as the width $\ell(T)$ decreases.
For the compactly supported amplitude $A$ whose leading-order
semiclassical spectrum gives the synchronized ladder
(Appendix~\ref{app:modulation}), the initial logarithmic density
is $H=\log(1+A^2)$.
Proposition~\ref{prop:no-homothety} proves that for this
initial profile no smooth solution of
\eqref{eq:main-modulation} can satisfy
\eqref{eq:main-homothety}.
Thus, although the modulation equations recover the focusing
time $\tf$ at small amplitude, the Talanov collapse ansatz
cannot describe the evolution of the corresponding
finite-amplitude lattice profile.

We instead take the infinite-order limit directly in spectral space. The discrete eigenvalues approach the band edge while their total rapidity remains finite. Write
\begin{equation}\label{eq:Sk}
 S_N(a)=2\sum_{j=0}^{N-1}
 \arsinh\left(
 a\sqrt{1-\frac{j+1/2}{N}}
 \right),
\end{equation}
so that Corollary~\ref{cor:peak} gives the global peak as $\sinh S_N(a)$. Keeping this peak finite and nonzero as $N\to\infty$ requires the scaling $a=c/N$. Ling and Zhang use an analogous scaling for the coupled NLS equation, where an imaginary spectral component of order $1/N$ makes the product of $N$ elementary Darboux matrices converge to an infinite-order soliton~\cite{LZ2021}. For the Ablowitz--Ladik ladder, $s_j\le c/N$ for every $j$, so $\arsinh s=s+O(s^3)$ holds uniformly across the spectrum. A midpoint sum then gives
\begin{equation}\label{eq:peak-limit}
 \lim_{N\to\infty}\sum_{j=0}^{N-1}\alpha_j
 =\frac{2c}{3},
 \qquad
 \lim_{N\to\infty}\sinh S_N(c/N)
 =\sinh\frac{4c}{3}.
\end{equation}
Thus every eigenvalue $\lambda_j=e^{\alpha_j}$ approaches the band edge $\lambda=1$, while the total rapidity approaches the finite value $2c/3$. The scaling also keeps the focus from collapsing in time. With $H_N=\sinh S_N(c/N)$, Corollary~\ref{cor:peak} gives $|q_n(t)|\le H_N$ for every $n$ and $t$, and \eqref{eq:AL} then gives $|\dot q_0(t)|\le(4+2H_N^2)H_N$. Since $|q_0(\tf)|=H_N$, the modulus $|q_0(t)|$ stays above $H_N/2$ for $|t-\tf|\le1/(8+4H_N^2)$, and by \eqref{eq:peak-limit} the length of this interval stays bounded away from zero as $N\to\infty$. At fixed $a$ the peak $\sinh S_N(a)$ instead grows without bound, and already at $N=8$ and $a=1$ Figure~\ref{fig:opener} needs a logarithmic time axis to show it. In the figures we take $c=1$, so that $\sigma=2/3$. Figure~\ref{fig:condensation} in Section~\ref{sec:infinite-order} shows this condensation in the spectral plane. The convergence in \eqref{eq:peak-limit} has rate $S_N(c/N)=4c/3+O(N^{-3/2})$.

\begin{remark}[The rate of convergence]\label{rem:navot}
With $x_j=(j+\tfrac12)/N$, the sum $(2c/N)\sum_j\sqrt{1-x_j}$ is the midpoint rule for $2c\int_0^1\sqrt{1-x}\,\dd x=4c/3$. Since $\sqrt{1-x}$ has an infinite derivative at $x=1$, where the smallest $s_j$ sit, the midpoint rule converges at the rate $N^{-3/2}$ instead of $N^{-2}$. Navot's extension of the Euler--Maclaurin formula to endpoint singularities~\cite{Navot1961}, together with $\arsinh s=s-s^3/6+O(s^5)$, gives
\begin{equation}\label{eq:navot}
 S_N(c/N)=\frac{4c}{3}+2\zeta\bigl(-\tfrac12,\tfrac12\bigr)\,c\,N^{-3/2}-\Bigl(\frac{c}{24}+\frac{2c^3}{15}\Bigr)N^{-2}+O\bigl(N^{-5/2}\bigr),
\end{equation}
where $\zeta(s,\tfrac12)=(2^s-1)\zeta(s)$ is the Hurwitz zeta function. The term of order $N^{-3/2}$ comes from the panel next to $x=1$, the term $-c/(24N^2)$ comes from the smooth endpoint $x=0$, and the term $-2c^3/(15N^2)$ comes from the cubic term of $\arsinh$.
\end{remark}

\subsection{A discrete focal limit}\label{sec:focal-limit}

Under this scaling the synchronized ensembles also converge on each fixed set of lattice sites, and we prove this for spectral arrays more general than \eqref{eq:intro-ZS-ladder}. For each $N$ let $\alpha_{N,0},\ldots,\alpha_{N,N-1}>0$ be distinct. We dress the vacuum at the points $e^{\alpha_{N,j}}$ with $\gamma_{N,j}=e^{\alpha_{N,j}}$, write $Q^{(N)}$ for the resulting real synchronized field, and set $v_n^{(N)}=(-1)^NQ_n^{(N)}$ to remove its alternating overall sign. We assume throughout that
\begin{equation}\label{eq:small-steps}
 \bar h_N:=\max_j\alpha_{N,j}\xrightarrow{N\to\infty}0,\qquad \sigma_N:=\sum_{j=0}^{N-1}\alpha_{N,j}\xrightarrow{N\to\infty}\sigma>0.
\end{equation}

We will show that the limit of $v^{(N)}$ is the solution, at $\xi=\sigma$, of an initial-value problem in a variable $\xi$ that plays the role of accumulated rapidity, and Step~2 of the proof shows how the Darboux steps produce it. For $n\ge0$ consider
\begin{equation}\label{eq:focal-ode}
 \frac{dv_n}{d\xi}=2\bigl(v_n\cos(2\theta_n)+\sin(2\theta_n)\bigr),\qquad \theta_n(\xi)=\arctan(e^{-2\xi})+\sum_{m=0}^{n-1}\arctan v_m(\xi),\qquad v_n(0)=0.
\end{equation}
Since $\theta_n$ is a function of $v_0,\ldots,v_{n-1}$, the system is triangular, and for every $L$ the prefix $(v_0,\ldots,v_L)$ solves a closed system with smooth right side. Because $|\cos(2\theta_n)|\le1$ and $|\sin(2\theta_n)|\le1$, each equation gives $|v_n'|\le2(|v_n|+1)$, so Gronwall's inequality gives $|v_n(\xi)|\le e^{2\xi}-1$ and the solution exists for every $\xi\ge0$. We write $v_n(\sigma)$ for its value at $\xi=\sigma$ and extend it evenly by $v_{-n}(\sigma)=v_n(\sigma)$.

\begin{theorem}[Discrete focal limit]\label{thm:focal-limit}
Assume \eqref{eq:small-steps} and fix $L\ge0$.
\begin{enumerate}
\item[(i)] Each $v^{(N)}$ is even, and {for every $S\ge\sup_N\sigma_N$ there is a constant $C_{L,S}$, depending on $L$ and $S$, such that for every $N$}
\begin{equation}\label{eq:focal-error}
 \max_{|n|\le L}\bigl|v_n^{(N)}-v_n(\sigma)\bigr|\le C_{L,S}\Bigl(\sum_j\alpha_{N,j}^2+|\sigma_N-\sigma|\Bigr)\xrightarrow{N\to\infty}0 .
\end{equation}
\item[(ii)] The first two limiting values are
\begin{equation}\label{eq:first-limit-sites}
 v_0(\sigma)=\sinh(2\sigma),\qquad v_1(\sigma)=\frac{2\sigma}{\cosh(2\sigma)}.
\end{equation}
\item[(iii)] The limiting sequence belongs to $\ell^2(\Z)$ and satisfies
\begin{equation}\label{eq:limit-mass}
 |v_n(\sigma)|\le\sinh(2\sigma),\qquad \sum_{n\in\Z}\log\bigl(1+v_n(\sigma)^2\bigr)\le4\sigma.
\end{equation}
\end{enumerate}
\end{theorem}

\begin{proof}
Throughout, $C$ denotes a constant that depends only on $L$ and on $\sup_N\sigma_N$, which is finite because $\sigma_N\to\sigma$.

\emph{Step 1.} Fix $N$ and write $h_m=\alpha_{N,m}$, $\sigma_m=\sum_{j<m}\alpha_{N,j}$ and $\chi_m=(-1)^m$. Let $v^{(m)}$ be the field after the first $m$ dressings with its sign removed, so that the dressed field is $\chi_mv^{(m)}$. Corollary~\ref{cor:peak} applies to every such field and gives
\[
 |v_n^{(m)}|\le\sinh(2\sigma_m)\le M:=e^{2\sup_N\sigma_N}-1.
\]
The solution of \eqref{eq:focal-ode} obeys $|v_n(\xi)|\le e^{2\xi}-1\le M$ for $0\le\xi\le\sup_N\sigma_N$. Write $f_n(\xi,v)=2\bigl(v_n\cos(2\theta_n)+\sin(2\theta_n)\bigr)$ for the right side of \eqref{eq:focal-ode}. Since $|\arctan x-\arctan y|\le|x-y|$, $|\cos x-\cos y|\le|x-y|$ and $|\sin x-\sin y|\le|x-y|$ for real $x$ and $y$, on the cube $|v_l|\le M$
\[
 \bigl|f_n(\xi,v)-f_n(\xi,w)\bigr|\le2|v_n-w_n|+4(M+1)\sum_{l<n}|v_l-w_l|\le\ell\max_{l\le n}|v_l-w_l|,\qquad \ell=2+4(M+1)L,
\]
for $0\le n\le L$, and differentiating \eqref{eq:focal-ode} once more gives $|v_n''|\le C$.

\emph{Step 2.}
The dressing at $\lambda=e^{h_m}$ uses the vector $y_n^{(m)}(\lambda)$ of \eqref{eq:spectators}. By Lemma~\ref{lem:fusion-induction} its component ratio at $n=0$ is $\chi_m\lambda^{-1}e^{-2\sigma_m}$, so after we multiply its first component by $\chi_m$ it becomes a real vector $(F_n,G_n)$ with
\begin{equation}\label{eq:lim-seed}
 \frac{F_0}{G_0}=\lambda^{-1}e^{-2\sigma_m},\qquad
 \begin{pmatrix}F_{n+1}\\G_{n+1}\end{pmatrix}=\begin{pmatrix}\lambda&v_n^{(m)}\\-v_n^{(m)}&\lambda^{-1}\end{pmatrix}\begin{pmatrix}F_n\\G_n\end{pmatrix}.
\end{equation}
Write $(F_n,G_n)=r_n(\sin\theta_n,\cos\theta_n)$. Then \eqref{eq:AB} gives $A_n=r_n^2\bigl(\cosh h_m+\cos(2\theta_n)\sinh h_m\bigr)$ and $B_n=r_n^2\bigl(\cosh h_m-\cos(2\theta_n)\sinh h_m\bigr)$, and \eqref{eq:dressing} becomes
\begin{equation}\label{eq:lim-update}
 v_n^{(m+1)}=\frac{v_n^{(m)}\bigl(\cosh h_m+\cos(2\theta_n)\sinh h_m\bigr)+\sinh(2h_m)\sin(2\theta_n)}{\cosh h_m-\cos(2\theta_n)\sinh h_m}.
\end{equation}
At $h_m=0$ the matrix in \eqref{eq:lim-seed} is $\sqrt{1+(v_n^{(m)})^2}$ times the rotation that takes $(\sin\theta,\cos\theta)$ to $(\sin(\theta+\phi),\cos(\theta+\phi))$ with $\phi=\arctan v_n^{(m)}$, so the angles are
\[
 \theta_n=\arctan(e^{-2\sigma_m})+\sum_{l=0}^{n-1}\arctan v_l^{(m)},
\]
which is $\theta_n$ of \eqref{eq:focal-ode} at $\xi=\sigma_m$ and $v=v^{(m)}$. For $h_m>0$ the initial ratio and the transfer matrices depend smoothly on $h_m$, so by Step 1 the true angles differ from these by at most $Ch_m$ on $0\le n\le L$. The denominator in \eqref{eq:lim-update} is at least $\cosh h_m-\sinh h_m=e^{-h_m}$, and expanding with $\cosh h=1+O(h^2)$ and $\sinh h=h+O(h^3)$ gives
\begin{equation}\label{eq:lim-consistency}
 v_n^{(m+1)}=v_n^{(m)}+h_mf_n\bigl(\sigma_m,v^{(m)}\bigr)+\varepsilon_n^{(m)},\qquad |\varepsilon_n^{(m)}|\le Ch_m^2,\qquad 0\le n\le L.
\end{equation}
Since $\sigma_{m+1}=\sigma_m+h_m$, {each Darboux step agrees with one Euler step of size $h_m$ for \eqref{eq:focal-ode}, taken from $\xi=\sigma_m$, up to the error $\varepsilon_n^{(m)}$ of order $h_m^2$. At finite $N$ the two steps differ. Step~3 shows that the accumulated errors vanish as $\bar h_N\to0$, that is, as the eigenvalues condense at the band edge, and in this limit \eqref{eq:focal-ode} is the flow along which each soliton advances the focal state by its rapidity.}

\emph{Step 3.} Let $e_m=\max_{0\le n\le L}|v_n^{(m)}-v_n(\sigma_m)|$. Taylor's theorem and Step 1 give $v_n(\sigma_{m+1})=v_n(\sigma_m)+h_mf_n\bigl(\sigma_m,v(\sigma_m)\bigr)+\varepsilon'$ with $|\varepsilon'|\le Ch_m^2$. Subtracting this from \eqref{eq:lim-consistency} and using the Lipschitz bound of Step 1,
\[
 e_{m+1}\le e_m+h_m\max_{n\le L}\bigl|f_n\bigl(\sigma_m,v^{(m)}\bigr)-f_n\bigl(\sigma_m,v(\sigma_m)\bigr)\bigr|+Ch_m^2\le(1+\ell h_m)e_m+Ch_m^2 .
\]
Since $e_0=0$, induction on $m$ and $1+x\le e^x$ give
\[
 e_N\le C\sum_{k=0}^{N-1}h_k^2\prod_{k<i<N}(1+\ell h_i)\le Ce^{\ell\sigma_N}\sum_{k=0}^{N-1}h_k^2 .
\]
Moreover $|v_n(\sigma_N)-v_n(\sigma)|\le\sup|v_n'|\,|\sigma_N-\sigma|\le C|\sigma_N-\sigma|$. Together these two bounds give \eqref{eq:focal-error} for $0\le n\le L$, and $\sum_j\alpha_{N,j}^2\le \bar h_N\sigma_N\to0$.

\emph{Step 4.} The vacuum is an even state. Suppose $v^{(m)}$ is even, and let $R_n=F_n/G_n$, so that \eqref{eq:lim-seed} reads $R_{n+1}=T_n(R_n)$ with $T_n(R)=(\lambda R+v_n^{(m)})/(-v_n^{(m)}R+\lambda^{-1})$. By Lemma~\ref{lem:fusion-induction}, $v_0^{(m)}=\sinh(2\sigma_m)$. With $x=e^{-2\sigma_m}$ this is $v_0^{(m)}=(x^{-1}-x)/2$, and $R_0=x/\lambda$ gives
\[
 R_1=\frac{x+v_0^{(m)}}{\lambda^{-1}\bigl(1-v_0^{(m)}x\bigr)}=\lambda\,\frac{(x+x^{-1})/2}{(1+x^2)/2}=\frac{\lambda}{x}=\frac1{R_0}.
\]
A direct computation gives $T_n\bigl(1/T_n(R)\bigr)=1/R$, and $T_{-n-1}=T_{n+1}$ because $v^{(m)}$ is even, so induction on $n$ gives $R_{-n}=1/R_{n+1}$ for all $n\ge0$. In terms of $R=F/G$, \eqref{eq:dressing} reads $v_n^{(m+1)}=D\bigl(v_n^{(m)},R_n\bigr)$ with
\[
 D(v,R)=\frac{v(\lambda^{-1}R^2+\lambda)+(\lambda^2-\lambda^{-2})R}{\lambda R^2+\lambda^{-1}},
\]
and substitution gives $D\bigl(v,1/T(R)\bigr)=D(v,R)$ when $T$ is built from the same $v$. Hence
\[
 v_{-n}^{(m+1)}=D\bigl(v_n^{(m)},1/R_{n+1}\bigr)=D\bigl(v_n^{(m)},1/T_n(R_n)\bigr)=D\bigl(v_n^{(m)},R_n\bigr)=v_n^{(m+1)},
\]
so $v^{(m+1)}$ is even. Thus every $v^{(N)}$ is even, and \eqref{eq:focal-error} holds on $|n|\le L$, which proves (i).

\emph{Step 5.} For $n=0$, $\theta_0=\arctan(e^{-2\xi})$ gives $\cos(2\theta_0)=\tanh(2\xi)$ and $\sin(2\theta_0)=\sech(2\xi)$, so
\[
 v_0'=2\bigl(v_0\tanh(2\xi)+\sech(2\xi)\bigr),\qquad v_0(0)=0,
\]
which $v_0=\sinh(2\xi)$ solves, since $2\bigl(\sinh(2\xi)\tanh(2\xi)+\sech(2\xi)\bigr)=2\cosh(2\xi)$. Then $\theta_1=\theta_0+\arctan\sinh(2\xi)=\pi/2-\theta_0$, so $\cos(2\theta_1)=-\tanh(2\xi)$, $\sin(2\theta_1)=\sech(2\xi)$ and
\[
 v_1'=-2\tanh(2\xi)\,v_1+2\sech(2\xi),\qquad \bigl(v_1\cosh(2\xi)\bigr)'=2 .
\]
With $v_1(0)=0$ this gives $v_1=2\xi/\cosh(2\xi)$, which proves (ii).

\emph{Step 6.} By Step 1, $|v_n^{(N)}|\le\sinh(2\sigma_N)$, and letting $N\to\infty$ in (i) gives $|v_n(\sigma)|\le\sinh(2\sigma)$. Since $|Q_n^{(N)}|=|v_n^{(N)}|$, Proposition~\ref{prop:trace} gives
\[
 \sum_{n\in\Z}\log\bigl(1+(v_n^{(N)})^2\bigr)=4\sigma_N .
\]
The terms are nonnegative, and by (i) they converge for each fixed $n$, so Fatou's lemma for the counting measure on $\Z$ gives
\[
 \sum_{n\in\Z}\log\bigl(1+v_n(\sigma)^2\bigr)=\sum_{n\in\Z}\liminf_{N\to\infty}\log\bigl(1+(v_n^{(N)})^2\bigr)\le\liminf_{N\to\infty}\sum_{n\in\Z}\log\bigl(1+(v_n^{(N)})^2\bigr)=\lim_{N\to\infty}4\sigma_N=4\sigma ,
\]
which is the mass bound in \eqref{eq:limit-mass}. Finally, $\log(1+y)\ge y/(1+y)\ge y/\cosh^2(2\sigma)$ for $0\le y\le\sinh^2(2\sigma)$, so
\[
 \sum_{n\in\Z}v_n(\sigma)^2\le\cosh^2(2\sigma)\sum_{n\in\Z}\log\bigl(1+v_n(\sigma)^2\bigr)\le4\sigma\cosh^2(2\sigma),
\]
which proves (iii).
\end{proof}

Theorem~\ref{thm:focal-limit} shows that the field at the focus converges site by site to $v(\sigma)$. The rapidities enter \eqref{eq:focal-ode} through their running sum $\xi$, so two arrays with the same total rapidity $\sigma$ have the same limit. For the synchronized ladder with $a=c/N$ we have $\sigma=2c/3$, and the phase convention in \eqref{eq:fusion} gives $iq_n^{\rm E}(\tf)\xrightarrow{N\to\infty}v_n(2c/3)$, with first two values $\sinh(4c/3)$ and $(4c/3)\sech(4c/3)$. Fatou's lemma gives the inequality $\sum_n\log(1+v_n(\sigma)^2)\le4\sigma$, and the theorem leaves open whether the limiting field has the full mass $4\sigma$ of the approximants. Section~\ref{sec:infinite-order} settles this question, as Lemma~\ref{lem:mass-balance} computes the difference and Theorem~\ref{thm:tight} shows that it is zero. Before that, the next corollary evolves the limiting profile $v(\sigma)$ under \eqref{eq:AL} and shows that the synchronized ensembles converge to this evolution on bounded time intervals around the focus.

\begin{corollary}[Evolution near the focus]\label{cor:focal-evolution}
Let $V(t;\sigma)$ solve \eqref{eq:AL} with $V_n(0;\sigma)=v_n(\sigma)$. It exists globally and obeys $|V_n(t;\sigma)|\le\sinh(2\sigma)$. For the ladder on $a=c/N$,
\begin{equation}\label{eq:focal-time-limit}
 iq_n^{\rm E}(\tf+t)\xrightarrow{N\to\infty} V_n(t;2c/3)
\end{equation}
uniformly for $|n|\le L$ and $|t|\le T$, for every fixed $L$ and $T$.
\end{corollary}
\begin{proof}
Write \eqref{eq:AL} as $\dot q_n=F_n(q)$ with $F_n(q)=i\bigl[(1+|q_n|^2)(q_{n+1}+q_{n-1})-2q_n\bigr]$, fix $\eta>0$, and measure sequences in the weighted norm $\|q\|_\eta=\sup_{n\in\Z}e^{-\eta|n|}|q_n|$, in which the space of sequences with finite norm is complete. Let $M=\sinh\bigl(2\sup_N\sigma_N\bigr)$.

\emph{Step 1.} Let $V^{(N)}(t)$ be the solution of \eqref{eq:AL} with $V^{(N)}(0)=v^{(N)}$. For every $t$ it is an $N$-fold dressing of the vacuum at the points $e^{\alpha_{N,j}}$, so Corollary~\ref{cor:peak} gives $|V_n^{(N)}(t)|\le\sinh(2\sigma_N)\le M$ for all $n$ and $t$. For the ladder, \eqref{eq:aligned-ratios} and the phase covariance in the proof of Theorem~\ref{thm:period} give $v^{(N)}=iq^{\rm E}(\tf)$, and since \eqref{eq:AL} is invariant under time translation and under $q\mapsto iq$, we have $V^{(N)}(t)=iq^{\rm E}(\tf+t)$.

\emph{Step 2.} Let {$q$ and $p$ be any two sequences with} $|q_n|\le M$ and $|p_n|\le M$ for all $n$, and set $\delta=q-p$. {Then
\[
 F_n(q)-F_n(p)=i\Bigl[(1+|q_n|^2)(\delta_{n+1}+\delta_{n-1})+\bigl(|q_n|^2-|p_n|^2\bigr)(p_{n+1}+p_{n-1})-2\delta_n\Bigr],
\]
and} {since $\bigl||q_n|^2-|p_n|^2\bigr|=(|q_n|+|p_n|)\bigl||q_n|-|p_n|\bigr|\le2M|\delta_n|$ and $|p_{n+1}+p_{n-1}|\le2M$,}

\[
 |F_n(q)-F_n(p)|\le(1+M^2)\bigl(|\delta_{n+1}|+|\delta_{n-1}|\bigr)+(4M^2+2)|\delta_n| .
\]
Since $|n\pm1|\le|n|+1$, we have $e^{-\eta|n|}|\delta_{n\pm1}|\le e^\eta\|\delta\|_\eta$, and therefore
\[
 \|F(q)-F(p)\|_\eta\le K\|q-p\|_\eta,\qquad K=2e^\eta(1+M^2)+4M^2+2 .
\]

\emph{Step 3.} By Theorem~\ref{thm:focal-limit}(iii), $|v_n(\sigma)|\le\sinh(2\sigma)\le M$. For every $L\ge0$,
\[
 \|v^{(N)}-v(\sigma)\|_\eta\le\max_{|n|\le L}\bigl|v_n^{(N)}-v_n(\sigma)\bigr|+2Me^{-\eta(L+1)} .
\]
Theorem~\ref{thm:focal-limit}(i) sends the first term to zero for each fixed $L$, so $\limsup_{N\to\infty}\|v^{(N)}-v(\sigma)\|_\eta\le2Me^{-\eta(L+1)}$ for every $L$, and hence $\lim_{N\to\infty}\|v^{(N)}-v(\sigma)\|_\eta=0$.

\emph{Step 4.} For two indices $N$ and $N'$, the difference $\delta(t)=V^{(N)}(t)-V^{(N')}(t)$ satisfies
\[
 \delta(t)=\delta(0)+\int_0^t\Bigl[F\bigl(V^{(N)}(s)\bigr)-F\bigl(V^{(N')}(s)\bigr)\Bigr]\dd s,
\]
so Step 2 gives $\|\delta(t)\|_\eta\le\|\delta(0)\|_\eta+K\bigl|\int_0^t\|\delta(s)\|_\eta\,\dd s\bigr|$, and Gronwall's inequality gives
\begin{equation}\label{eq:weighted-gronwall}
 \sup_{|t|\le T}\bigl\|V^{(N)}(t)-V^{(N')}(t)\bigr\|_\eta\le e^{KT}\bigl\|v^{(N)}-v^{(N')}\bigr\|_\eta .
\end{equation}
By Step 3 the right side tends to zero, so $V^{(N)}$ converges in $\|\cdot\|_\eta$, uniformly on $|t|\le T$, to a limit $V(t)$. Each component converges uniformly on $|t|\le T$, so $|V_n(t)|\le\lim_{N\to\infty}\sinh(2\sigma_N)=\sinh(2\sigma)$. The integrand in the integral equation for $V_n^{(N)}$ involves the three components with indices $n-1$, $n$ and $n+1$, so we may pass to the limit in it, and $V$ solves \eqref{eq:AL} with $V(0)=v(\sigma)$. Since $T$ is arbitrary, $V$ exists for all $t$. If two solutions are bounded by $M$ and have the same initial data, the estimate \eqref{eq:weighted-gronwall} with $\delta(0)=0$ shows that they coincide, so $V=V(\cdot\,;\sigma)$.

\emph{Step 5.} Letting $N'\to\infty$ in \eqref{eq:weighted-gronwall} gives $\sup_{|t|\le T}\|V^{(N)}(t)-V(t;\sigma)\|_\eta\le e^{KT}\|v^{(N)}-v(\sigma)\|_\eta$, and for $|n|\le L$
\[
 \bigl|V_n^{(N)}(t)-V_n(t;\sigma)\bigr|\le e^{\eta L}\bigl\|V^{(N)}(t)-V(t;\sigma)\bigr\|_\eta\le e^{\eta L+KT}\bigl\|v^{(N)}-v(\sigma)\bigr\|_\eta .
\]
By Step 3 the right side tends to zero, uniformly for $|n|\le L$ and $|t|\le T$. For the ladder, $\sigma=2c/3$, and Step 1 turns this into \eqref{eq:focal-time-limit}.
\end{proof}

\begin{figure}[t]
\centering
\includegraphics[width=\linewidth]{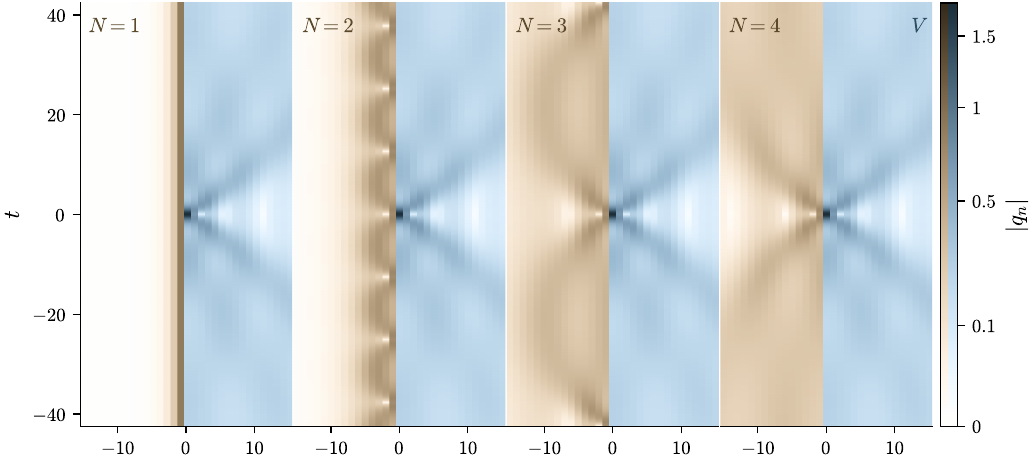}
\caption{The modulus $|q_n(t)|$ in the $(n,t)$ plane for the synchronized ensembles $q^{\rm E}$ of Definition~\ref{def:ladder} with $a=1/N$ and $N=1,2,3,4$ (warm colors, sites $n<0$), beside the infinite-order soliton $V(t;2/3)$ of Corollary~\ref{cor:focal-evolution} (cool colors, sites $n\ge0$), with time measured from the focus $\tf$ in \eqref{eq:tstar}. The field $V(t;\sigma)$ solves \eqref{eq:AL} with initial data $v(\sigma)$ given by \eqref{eq:focal-ode} at $\xi=\sigma$, and \eqref{eq:focal-time-limit} shows that $iq^{\rm E}(\tf+t)$ converges to $V(t;2c/3)$, here with $c=1$.}
\label{fig:focal-limit}
\end{figure}

Figure~\ref{fig:focal-limit} compares the exact synchronized ensembles for $N=1,2,3,4$ with the limiting field $V(t;2/3)$. The limit keeps the lattice sites fixed and does not rescale space. Computing the synchronized fields at larger $N$ requires multiprecision arithmetic, because the focal value becomes exponentially sensitive to the phases of the norming constants as $N$ grows.

Bilman, Ling and Miller~\cite{BLM2020} obtained the
infinite-order NLS rogue wave by letting the order $N$
of the fundamental rogue wave tend to infinity while
rescaling the amplitude and space-time coordinates
near the peak, whose amplitude on a unit background
grows as $2N+1$.
For the AL system, we instead keep the lattice spacing
fixed and prescribe a limiting total rapidity $\sigma>0$.
Under the conditions \eqref{eq:small-steps}, the discrete
eigenvalues condense at the band edges and the peak
amplitude converges to $\sinh(2\sigma)$ as $N\to\infty$.
Figure~\ref{fig:focal-limit} illustrates the convergence
for $\sigma=2/3$ by comparing the exact synchronized
ensembles for $N=1,2,3,4$ with the infinite-order
soliton $V(t;2/3)$.

\section{The Painlev\'e-III chain}\label{sec:painleve}

Sections~\ref{sec:guess}--\ref{sec:limits} built the synchronized ensembles, showed that their peak $\sinh(2\sum_j\alpha_j)$ is the largest possible for their mass, and sent the number of solitons to infinity with the total rapidity held fixed. Theorem~\ref{thm:focal-limit} identified the limiting field at the focus as the value at $\xi=\sigma$ of the triangular system \eqref{eq:focal-ode}, and Corollary~\ref{cor:focal-evolution} evolved it in time. At this point \eqref{eq:focal-ode} gives $v(\sigma)$ one site at a time by integration, and in this section we find its structure. We first rewrite \eqref{eq:focal-ode} as a semi-discrete sine-Gordon equation for the angles $\theta_n$ (Lemma~\ref{lem:sg}) and prove a similarity law that ties the sites together (Theorem~\ref{thm:law}). From these we deduce that each $e^{2i\theta_n}$ solves the third Painlev\'e equation $P_{\mathrm{III}}(D_6)$ with a parameter $2n-1$ that changes by two from one site to the next, so that the sites form a chain of B\"acklund transformations of $P_{\mathrm{III}}$ (Proposition~\ref{prop:PIII}). A rescaling of the site equation then describes the profile at large $n$ through a single similarity function $Y$ (Lemma~\ref{lem:scaling} and Proposition~\ref{prop:goursat}), which Proposition~\ref{prop:psi} identifies with the profile of the infinite-order NLS rogue wave. Section~\ref{sec:infinite-order} uses this chain to compute the scattering data, the mass balance and the tails of the limiting field.

\subsection{The rapidity flow}

Set
\begin{equation}\label{eq:delta-definition}
 \delta_n(\xi)=\theta_{n+1}(\xi)-\theta_n(\xi)=\arctan v_n(\xi).
\end{equation}

\begin{lemma}[Rapidity flow]\label{lem:sg}
For $n\ge0$ and $\xi\ge0$,
\begin{equation}\label{eq:sg}
 \frac{d\delta_n}{d\xi}=\sin(2\theta_{n+1})+\sin(2\theta_n),
 \qquad
 \frac{d\theta_0}{d\xi}=-\sin(2\theta_0),
\end{equation}
and $|\delta_n(\xi)|\le2\xi$.
\end{lemma}

\begin{proof}
Equation \eqref{eq:focal-ode} and $v_n=\tan\delta_n$ give
\begin{align*}
 \delta_n'
 &=2\cos^2\delta_n\bigl(v_n\cos(2\theta_n)+\sin(2\theta_n)\bigr)\\
 &=\sin(2\delta_n)\cos(2\theta_n)
   +\cos(2\delta_n)\sin(2\theta_n)+\sin(2\theta_n)\\
 &=\sin(2\theta_{n+1})+\sin(2\theta_n).
\end{align*}
Since $\tan\theta_0=e^{-2\xi}$, differentiation gives $\theta_0'=-\sech(2\xi)=-\sin(2\theta_0)$. The first equation and $\delta_n(0)=0$ imply $|\delta_n(\xi)|\le2\xi$.
\end{proof}

With $\Theta_n=2\theta_n$, equation \eqref{eq:sg} reads
\begin{equation}\label{eq:sg-theta}
 (\Theta_{n+1}-\Theta_n)'
 =4\sin\left(\frac{\Theta_{n+1}+\Theta_n}{2}\right)
   \cos\left(\frac{\Theta_{n+1}-\Theta_n}{2}\right),
\end{equation}
which is a semi-discrete sine-Gordon equation. The integrable discretizations of Orfanidis and of Boiti, Pempinelli, Prinari and Spire omit the final cosine factor in the corresponding normalization \cite{Orfanidis1978,BPPS2002}. Because of this factor we do not know whether \eqref{eq:sg-theta} is integrable for general data, but for the solution selected by the boundary data in \eqref{eq:focal-ode} the next two subsections show that the flow reduces at every site to a Painlev\'e equation.

\subsection{The similarity law}

Write
\begin{equation}\label{eq:sc}
 \mathsf s_n=\sin(2\theta_n),\qquad \mathsf c_n=\cos(2\theta_n).
\end{equation}
Since $\theta_{n+1}=\theta_n+\delta_n$ and $v_n=\tan\delta_n$,
\begin{equation}\label{eq:trig}
 v_n(\mathsf s_{n+1}+\mathsf s_n)=\mathsf c_n-\mathsf c_{n+1},\qquad \mathsf s_{n+1}-\mathsf s_n=v_n(\mathsf c_{n+1}+\mathsf c_n),
\end{equation}
so the flow \eqref{eq:focal-ode} has the two forms
\begin{equation}\label{eq:flow-two}
 v_n'=2(v_n\mathsf c_n+\mathsf s_n)=2(\mathsf s_{n+1}-v_n\mathsf c_{n+1}),
\end{equation}
and summing \eqref{eq:sg} over the sites below $n$ gives
\begin{equation}\label{eq:theta-prime}
 \theta_n'=\mathsf s_n+2\sum_{k=1}^{n-1}\mathsf s_k,\qquad n\ge1 .
\end{equation}

\begin{theorem}[Similarity law]\label{thm:law}
Let $v_n(\xi)$ and $\theta_n(\xi)$ solve \eqref{eq:focal-ode}. For every $n\ge0$ and $\xi\ge0$,
\begin{equation}\label{eq:law}
 n\,v_n(\xi)=2\xi\sum_{k=1}^{n}\sin\bigl(2\theta_k(\xi)\bigr).
\end{equation}
\end{theorem}

\begin{proof}
Put $\mathsf S_n=\sum_{k=1}^n\mathsf s_k$ and $\mathsf d_n=nv_n-2\xi\mathsf S_n$, so that $\mathsf d_0=0$ and $\mathsf d_n(0)=0$. By \eqref{eq:theta-prime}, $\theta_n'=\mathsf S_n+\mathsf S_{n-1}$. Differentiating $\mathsf d_n-\mathsf d_{n-1}=nv_n-(n-1)v_{n-1}-2\xi\mathsf s_n$ with the first form of \eqref{eq:flow-two} for $v_n$ and the second for $v_{n-1}$ gives
\begin{align*}
 (\mathsf d_n-\mathsf d_{n-1})'
 &=2n(v_n\mathsf c_n+\mathsf s_n)-2(n-1)(\mathsf s_n-v_{n-1}\mathsf c_n)-2\mathsf s_n-4\xi\mathsf c_n\theta_n'\\
 &=2\mathsf c_n\bigl(nv_n+(n-1)v_{n-1}-2\xi\theta_n'\bigr)
 =2\mathsf c_n(\mathsf d_n+\mathsf d_{n-1}).
\end{align*}
If $\mathsf d_{n-1}\equiv0$, then $\mathsf d_n'=2\mathsf c_n\mathsf d_n$ with $\mathsf d_n(0)=0$, so $\mathsf d_n\equiv0$, and the claim follows by induction on $n$.
\end{proof}

Differencing \eqref{eq:law}, and combining it with \eqref{eq:theta-prime}, gives the two relations
\begin{gather}
 n\tan(\theta_{n+1}-\theta_n)-(n-1)\tan(\theta_n-\theta_{n-1})=2\xi\sin(2\theta_n),\qquad n\ge1, \label{eq:dP}\\
 \xi\theta_n'=nv_n-\xi\mathsf s_n=(n-1)v_{n-1}+\xi\mathsf s_n . \label{eq:site}
\end{gather}
Equation \eqref{eq:dP} is a second-order nonautonomous recursion in the site index at fixed rapidity. Starting from $\theta_0=\arctan(e^{-2\sigma})$ and $\theta_1=\pi/2-\theta_0$, it generates $v_1,\ldots,v_M$ at a given $\sigma$ in $M$ algebraic steps, and we use it for every computation of $v_n(\sigma)$ below. Formally, with $z=n\xi$ and $\theta_n=\Theta(z)$, the recursion reduces as $\xi\to0$ at fixed $z$ to $(z\Theta')'=2\sin(2\Theta)$, the similarity equation of the continuum theory, and Section~\ref{sec:confluence} makes this limit rigorous.

\subsection{The site equation}

\begin{proposition}[Site equation]\label{prop:PIII}
Let $v_n(\xi)$ and $\theta_n(\xi)$ solve \eqref{eq:focal-ode}. For every $n\ge0$,
\begin{equation}\label{eq:theta-ode}
 \xi\theta_n''+\theta_n'=(2n-1)\sin(2\theta_n)+\xi\sin(4\theta_n),
\end{equation}
and $\mathsf u_n=e^{2i\theta_n}$ solves the third Painlev\'e equation
\begin{equation}\label{eq:PIII-site}
 \mathsf u''=\frac{(\mathsf u')^2}{\mathsf u}-\frac{\mathsf u'}{\xi}+\frac{(2n-1)\mathsf u^2+(1-2n)}{\xi}+\mathsf u^3-\frac1{\mathsf u}.
\end{equation}
\end{proposition}

\begin{proof}
By \eqref{eq:site}, $nv_n=\xi\theta_n'+\xi\mathsf s_n$. Differentiating and using \eqref{eq:flow-two},
\[
 \theta_n'+\xi\theta_n''+\mathsf s_n+2\xi\mathsf c_n\theta_n'=nv_n'=2\mathsf c_n(\xi\theta_n'+\xi\mathsf s_n)+2n\mathsf s_n ,
\]
which is \eqref{eq:theta-ode} for $n\ge1$. For $n=0$ it follows from $\theta_0'=-\mathsf s_0$. With $\mathsf u=e^{2i\theta}$,
\[
 \mathsf u''-\frac{(\mathsf u')^2}{\mathsf u}+\frac{\mathsf u'}{\xi}=2i\mathsf u\Bigl(\theta''+\frac{\theta'}{\xi}\Bigr),
\]
and $2i\sin(2\theta)=\mathsf u-\mathsf u^{-1}$, $2i\sin(4\theta)=\mathsf u^2-\mathsf u^{-2}$ turn \eqref{eq:theta-ode} into \eqref{eq:PIII-site}.
\end{proof}

Equation \eqref{eq:PIII-site} is the third Painlev\'e equation
\[
 \mathsf u''=\frac{(\mathsf u')^2}{\mathsf u}-\frac{\mathsf u'}{\xi}+\frac{\alpha\mathsf u^2+\beta}{\xi}+\gamma\mathsf u^3+\frac{\delta}{\mathsf u}
\]
with $(\alpha,\beta,\gamma,\delta)=(2n-1,1-2n,1,-1)$, and since $\gamma\delta\ne0$ it is the case called $D_6$ in the literature. It is well known that the general solution of a Painlev\'e equation is not elementary~\cite{Clarkson2003}, and for the third Painlev\'e equation this was proved by Umemura and Watanabe~\cite{UmemuraWatanabe1998}. The tool that relates its solutions to one another is the B\"acklund transformation~\cite[\S32.7]{DLMF}, an explicit formula that takes a solution for one set of parameters to a solution for a shifted set using the solution and its first derivative.
 For $n\ge1$, the formulas
\[
 v_n=\frac{\xi}{n}\bigl(\theta_n'+\sin(2\theta_n)\bigr),\qquad \theta_{n+1}=\theta_n+\arctan v_n
\]
from \eqref{eq:site} produce $\theta_{n+1}$ from $\theta_n$ and $\theta_n'$, and by Proposition~\ref{prop:PIII} they take the solution $\mathsf u_n$ with $(\alpha,\beta)=(2n-1,1-2n)$ to the solution $\mathsf u_{n+1}$ with $(\alpha,\beta)=(2n+1,-1-2n)$. Together with $\theta_1=\pi/2-\theta_0$, the site index $n$ therefore counts how many times a B\"acklund transformation has been applied to the seed $\mathsf u_0$. Since $\theta_0'=-\sin(2\theta_0)$, the seed solves the Riccati equation $\mathsf u_0'=1-\mathsf u_0^2$. The third Painlev\'e equation has solutions of this Riccati type on the parameter lines $\varepsilon_1\alpha+\varepsilon_2\beta=4k+2$ with $k\in\Z$ and $\varepsilon_1,\varepsilon_2\in\{1,-1\}$ \cite[\S32.10]{DLMF}, and our parameters lie on the line $\alpha-\beta=4(n-1)+2$. Every site is therefore built from elementary functions in finitely many explicit steps, and solutions of this kind and their asymptotics at fixed parameters are studied in \cite{PanProkhorov2025}. The first two sites give
\[
 1+v_0^2=\cosh^2(2\xi),\qquad 1+v_1^2=\frac{\cosh^2(2\xi)+4\xi^2}{\cosh^2(2\xi)} .
\]
Below we use the recursion \eqref{eq:dP}, which relates three consecutive sites of the chain, and the scaling of \eqref{eq:theta-ode} at large $n$.

\subsection{The similarity profile}

The site equation \eqref{eq:theta-ode} holds for each $n$ separately, and it does not yet show the shape of the focal field across many sites. In this subsection we rescale \eqref{eq:theta-ode} so that every site solves nearly the same equation, and this shows that $v_n(\sigma)\approx\sigma Y'(n\sigma)$ for a single function $Y$ when $n$ is large and $n\sigma$ is held fixed. This is the link between the lattice and the continuum, because Proposition~\ref{prop:psi} identifies $Y'$ with the profile of the infinite-order NLS rogue wave. Section~\ref{sec:confluence} then turns the approximation into an estimate, which gives the tail constant $\mathsf k$ of Theorem~\ref{thm:scaling} and the continuum limit of the evolution.

\begin{lemma}[Exact site scaling]\label{lem:scaling}
Let $v_n(\xi)$ and $\theta_n(\xi)$ solve \eqref{eq:focal-ode}. For $n\ge1$ put $\nu=n-\tfrac12$ and $Y_\nu(z)=\theta_n(z/\nu)-\pi/4$. Then
\begin{equation}\label{eq:Ynu}
 (zY_\nu')'=2\cos(2Y_\nu)-\frac{z}{\nu^2}\sin(4Y_\nu),\qquad Y_\nu(0)=0,
\end{equation}
and
\begin{equation}\label{eq:vfromY}
 \frac{v_n(\sigma)}{\sigma}=\frac{\nu\,Y_\nu'(\nu\sigma)+\cos\bigl(2Y_\nu(\nu\sigma)\bigr)}{\nu+\tfrac12}.
\end{equation}
\end{lemma}

\begin{proof}
With $z=\nu\xi$, the left side of \eqref{eq:theta-ode} is $\nu(zY_\nu')'$ and the right side is $2\nu\cos(2Y_\nu)-(z/\nu)\sin(4Y_\nu)$. Since $\theta_n(0)=\pi/4$, $Y_\nu(0)=0$. Formula \eqref{eq:vfromY} is the first relation in \eqref{eq:site}.
\end{proof}

Every site therefore solves one equation with a perturbation of relative size $z/\nu^2$, and at fixed $z$ the perturbation vanishes as $\nu\to\infty$. The limit equation is
\begin{equation}\label{eq:Y}
 (zY')'=2\cos(2Y),
 \qquad
 Y(0)=0.
\end{equation}
In the variable $z$ the function $e^{2iY}$ solves a third Painlev\'e equation with $\gamma=\delta=0$, which is the degenerate type $D_8$, so the passage $\nu\to\infty$ at fixed $z=\nu\xi$ is a $D_6\to D_8$ confluence. Barhoumi, Lisovyy, Miller and Prokhorov analyze this confluence for the rational solutions of $P_{\mathrm{III}}(D_6)$ by Riemann--Hilbert methods \cite{BLMP2024}. Our chain consists of solutions of Riccati type, and for these we prove a quantitative form of the confluence in Section~\ref{sec:confluence} with energy estimates for a radial sine-Gordon equation.

Equation \eqref{eq:Y} is also the similarity reduction of the sine-Gordon equation in light-cone coordinates. Under $x=n\sigma$, $\tau=\xi/\sigma$ and $W=\theta-\pi/4$, the rapidity flow \eqref{eq:sg} becomes formally the Goursat problem
\begin{equation}\label{eq:goursat}
 W_{x\tau}=2\cos(2W),
 \qquad
 W(x,0)=0,
 \qquad
 W(0,\tau)=0,
 \qquad x,\tau\ge0 .
\end{equation}

\begin{proposition}[Similarity solution]\label{prop:goursat}
Problem \eqref{eq:goursat} has a unique smooth solution, and it has the form
\begin{equation}\label{eq:goursat-similarity}
 W(x,\tau)=Y(x\tau),
\end{equation}
where $Y$ solves \eqref{eq:Y}. The function $Y$ is real analytic, $Y'(0)=2$, and
\begin{equation}\label{eq:Y-series}
 Y(z)=2z-\frac{16}{9}z^3+\frac{448}{225}z^5
      -\frac{266752}{99225}z^7+O(z^9).
\end{equation}
Its analytic continuation across the origin is odd.
\end{proposition}

\begin{proof}
\emph{Step 1.} Integrating $W_{x\tau}=2\cos(2W)$ over $[0,x]\times[0,\tau]$ and using the boundary data shows that a smooth solution of \eqref{eq:goursat} solves the integral equation
\begin{equation}\label{eq:goursat-integral}
 W(x,\tau)=2\int_0^x\int_0^\tau\cos(2W(r,\eta))\,\dd\eta\,\dd r ,
\end{equation}
and conversely a continuous solution of \eqref{eq:goursat-integral} satisfies $W_{x\tau}=2\cos(2W)$ and the boundary data. Fix a rectangle $R=[0,X]\times[0,T]$ and define the Picard iterates $W_0=0$ and $W_{k+1}=2\int_0^x\int_0^\tau\cos(2W_k)\,\dd\eta\,\dd r$. Since $|\cos(2a)-\cos(2b)|\le2|a-b|$ for real $a$ and $b$, the differences $D_k=W_{k+1}-W_k$ satisfy
\[
 |D_k(x,\tau)|\le4\int_0^x\int_0^\tau|D_{k-1}(r,\eta)|\,\dd\eta\,\dd r,\qquad D_0(x,\tau)=2x\tau ,
\]
and since $\int_0^xr^k\,\dd r\int_0^\tau\eta^k\,\dd\eta=(x\tau)^{k+1}/(k+1)^2$, induction on $k$ gives
\[
 |D_k(x,\tau)|\le\frac{2\cdot4^k(x\tau)^{k+1}}{\bigl((k+1)!\bigr)^2} .
\]
The series $\sum_k2\cdot4^k(XT)^{k+1}/((k+1)!)^2$ converges for every $X$ and $T$, so the iterates converge uniformly on $R$ to a continuous solution of \eqref{eq:goursat-integral}. If $W$ and $\widetilde W$ are two continuous solutions on $R$ and $A=\sup_R|W-\widetilde W|$, the argument above started from $A$ in place of $2x\tau$ gives $|W-\widetilde W|(x,\tau)\le A\,4^k(x\tau)^k/(k!)^2$ for every $k$, so $W=\widetilde W$. Since $R$ is arbitrary, \eqref{eq:goursat} has a unique solution on the quadrant $x,\tau\ge0$. Differentiating \eqref{eq:goursat-integral} gives $W_x=2\int_0^\tau\cos(2W(x,\eta))\,\dd\eta$, $W_\tau=2\int_0^x\cos(2W(r,\tau))\,\dd r$ and $W_{x\tau}=2\cos(2W)$, and induction on the order of differentiation shows that every derivative of $W$ is continuous.

\emph{Step 2.} For $\lambda>0$ put $W_\lambda(x,\tau)=W(\lambda x,\tau/\lambda)$. Evaluating \eqref{eq:goursat-integral} at $(\lambda x,\tau/\lambda)$ and changing variables by $r'=\lambda r$ and $\eta'=\eta/\lambda$, whose Jacobian is $1$, gives
\[
 W_\lambda(x,\tau)=2\int_0^x\int_0^\tau\cos\bigl(2W_\lambda(r,\eta)\bigr)\,\dd\eta\,\dd r ,
\]
so $W_\lambda$ solves \eqref{eq:goursat-integral} and uniqueness gives $W_\lambda=W$. For $\tau>0$, taking $\lambda=\tau$ gives $W(x,\tau)=W(x\tau,1)$, which is \eqref{eq:goursat-similarity} with $Y(z)=W(z,1)$. At $\tau=0$ both sides vanish because $Y(0)=W(0,1)=0$. Since $W_x(x,\tau)=\tau Y'(x\tau)$,
\[
 W_{x\tau}(x,\tau)=Y'(x\tau)+x\tau\,Y''(x\tau)=\bigl(zY'(z)\bigr)'\Big|_{z=x\tau},
\]
so $W_{x\tau}=2\cos(2W)$ becomes \eqref{eq:Y}, with $Y(0)=0$.

\emph{Step 3.} Integrating \eqref{eq:Y} from $0$ to $z$ and using $zY'(z)\to0$ as $z\to0$ gives
\begin{equation}\label{eq:Y-integral}
 Y'(z)=\frac{2}{z}\int_0^z\cos(2Y(\zeta))\,\dd\zeta,
\end{equation}
and letting $z\to0$ gives $Y'(0)=2\cos(2Y(0))=2$.

\emph{Step 4.} Choose $\rho>0$ with $2\rho^2\cosh2\le1$ and run the Picard iteration for complex $x$ and $\tau$ with $|x|\le\rho$ and $|\tau|\le\rho$, integrating along segments from the origin. If $|W_k|\le1$ then $|\cos(2W_k)|\le\cosh2$, so $|W_{k+1}|\le2\rho^2\cosh2\le1$, and all iterates stay in the disc $|w|\le1$. On that disc $|\cos(2a)-\cos(2b)|\le2\cosh2\,|a-b|$, and the estimate of Step~1 with $4$ replaced by $4\cosh2$ and $x\tau$ replaced by $\rho^2$ shows that the holomorphic iterates converge uniformly on the bidisc. The limit is holomorphic and agrees with $W$ for real $x,\tau\in[0,\rho]$, so $z\mapsto W(2z/\rho,\rho/2)$ is holomorphic for $|z|<\rho^2/2$ and equals $Y(z)$ for real $z$ in that range. Hence $Y$ is analytic near the origin. Away from $z=0$, \eqref{eq:Y} reads $Y''=\bigl(2\cos(2Y)-Y'\bigr)/z$ with a right side analytic in $(z,Y,Y')$, so the solution is real analytic on $(0,\infty)$ by Cauchy's theorem for analytic differential equations. Thus $Y$ is real analytic on $[0,\infty)$.

\emph{Step 5.} Write $Y(z)=\sum_{k\ge1}a_kz^k$ near the origin. Since $\bigl(zY'\bigr)'=\sum_{k\ge1}k^2a_kz^{k-1}$, equation \eqref{eq:Y} gives
\[
 k^2a_k=\bigl[z^{k-1}\bigr]\,2\cos\bigl(2Y(z)\bigr),
\]
and the right side is a polynomial in $a_1,\ldots,a_{k-1}$. The analytic solution of \eqref{eq:Y} with $Y(0)=0$ is therefore unique, and the recursion gives $a_1=2$, $a_3=-16/9$, $a_5=448/225$, $a_7=-266752/99225$ and $a_2=a_4=a_6=0$, which is \eqref{eq:Y-series}. The function $\widetilde Y(z)=-Y(-z)$ satisfies $\widetilde Y(0)=0$ and
\[
 \bigl(z\widetilde Y'\bigr)'=Y'(-z)-zY''(-z)=2\cos\bigl(2Y(-z)\bigr)=2\cos\bigl(2\widetilde Y(z)\bigr),
\]
so uniqueness gives $\widetilde Y=Y$. Thus $Y$ is odd, every even coefficient vanishes, and the analytic continuation of $Y$ across $z=0$ is odd.
\end{proof}

\subsection{Painlev\'e-III identification}

We identify $Y'$ with the rogue wave of infinite order $\Psi(X,T;\mathbf G)$ in the normalization of Bilman and Miller~\cite{BM2025}:
\begin{equation}\label{eq:BM-NLS}
 i\Psi_T+\frac12\Psi_{XX}+|\Psi|^2\Psi=0.
\end{equation}
Their Theorem~1.11 associates with the zero-time profile the function
\begin{equation}\label{eq:BM-u}
 u(x)=2\left[
 \frac{\dd}{\dd x}
 \log\left(x^2\Psi\left(-\frac{x^2}{8},0;\mathbf G(1,1)\right)\right)
 \right]^{-1},
\end{equation}
which solves the Painlev\'e-III equation
\begin{equation}\label{eq:D6}
 u''=\frac{(u')^2}{u}-\frac{u'}{x}+\frac4x+4u^3-\frac4u,
\end{equation}
and their Corollary~1.12 identifies it as the odd analytic solution with
\begin{equation}\label{eq:BM-u-data}
 u(0)=0,\qquad u'(0)=1,\qquad u''(0)=u'''(0)=0.
\end{equation}
For \eqref{eq:D6}, these four values select one analytic solution near the origin~\cite[Sec.~1.2.4]{BM2025}, and Bilman and Miller recover the profile from
\begin{equation}\label{eq:BM-inverse}
 \Psi\left(-\frac{x^2}{8},0;\mathbf G(1,1)\right)
 =4\exp\left(2\int_0^x\left[\frac1{u(y)}-\frac1y\right]\dd y\right).
\end{equation}
Their symmetry relations imply that $\Psi(\cdot,0;\mathbf G(1,1))$ is real and even.

\begin{proposition}[Painlev\'e-III profile]\label{prop:psi}
For every $X\in\R$,
\begin{equation}\label{eq:psi-identification}
 \Psi(X,0;\mathbf G(1,1))=2Y'(2X).
\end{equation}
\end{proposition}

\begin{proof}
The odd extension of $Y$ makes $Y'$ even. Set $z=x^2/4$ and define
\begin{equation}\label{eq:u-tilde}
 \widetilde u(x)=\frac{xY'(z)}{2\cos(2Y(z))}.
\end{equation}
Equation \eqref{eq:Y} gives $zY''+Y'=2\cos(2Y)$, and therefore
\begin{equation}\label{eq:u-log}
 \widetilde u(x)
 =2\left[
 \frac{\dd}{\dd x}\log\left(x^2Y'(x^2/4)\right)
 \right]^{-1}.
\end{equation}
Differentiating \eqref{eq:u-tilde}, substituting $zY''=2\cos(2Y)-Y'$, and using $\sin^2(2Y)+\cos^2(2Y)=1$ gives
\begin{equation}\label{eq:u-D6}
 \widetilde u''-\frac{(\widetilde u')^2}{\widetilde u}
 +\frac{\widetilde u'}x-\frac4x-4\widetilde u^3+\frac4{\widetilde u}=0.
\end{equation}
The series \eqref{eq:Y-series} gives
\begin{equation}\label{eq:u-tilde-series}
 \widetilde u(x)=x+\frac13x^5+\frac4{45}x^9+O(x^{13}).
\end{equation}
Thus $\widetilde u$ satisfies \eqref{eq:D6} with the data \eqref{eq:BM-u-data}. Both $\widetilde u$ and $u$ are analytic near $x=0$, and these data determine an analytic solution of \eqref{eq:D6}, as Bilman and Miller note in~\cite[Sec.~1.2.4]{BM2025}. To see this, substitute $u(x)=\sum_{k\ge1}b_kx^k$ with $b_1=1$ into \eqref{eq:D6} multiplied by $xu$. The coefficient of $x^m$ is then $(m-3)(m+1)b_m$ plus a polynomial in $b_1,\ldots,b_{m-1}$, so $b_2=0$, the coefficient $b_3=u'''(0)/6$ is free, and every $b_m$ with $m\ge4$ is determined by $b_3$. The data give $b_3=0$, so $\widetilde u$ and $u$ have the same Taylor series and coincide near the origin. Equations \eqref{eq:u-log} and \eqref{eq:BM-inverse}, together with $2Y'(0)=4$, then give
\begin{equation}\label{eq:psi-local}
 \Psi\left(-\frac{x^2}{8},0;\mathbf G(1,1)\right)
 =2Y'\left(\frac{x^2}{4}\right)
\end{equation}
for small real $x$. The even, real-analytic functions $Y'$ and $\Psi(\cdot,0;\mathbf G(1,1))$ extend the identity along the real axis and prove \eqref{eq:psi-identification}.
\end{proof}

For the ladder on $a=c/N$, Theorem~\ref{thm:focal-limit} gives $iq_n^{\rm E}(\tf)\to v_n(2c/3)$ as $N\to\infty$ at fixed $n$, and Lemma~\ref{lem:scaling} shows that $v_n(\sigma)/\sigma$ approaches $Y'(n\sigma)=\tfrac12\Psi(n\sigma/2,0;\mathbf G(1,1))$ as $\sigma\to0$ with $n\sigma$ fixed. Buckingham, Jenkins and Miller obtain the same $\Psi$ from the inner scaling of continuum soliton ensembles near the Talanov focus~\cite{BJM2025}. Here the Painlev\'e-III chain gives the profile without Riemann--Hilbert analysis, and Section~\ref{sec:confluence} makes the convergence quantitative and uniform along the lattice.

\section{Spectral and spatial characterization}\label{sec:infinite-order}

Section~\ref{sec:limits} produced the limiting field $v(\sigma)$ by sending every eigenvalue to the band edge $z=1$ with the total rapidity held fixed, and Section~\ref{sec:painleve} found the Painlev\'e-III chain that generates it site by site. In this section we determine the scattering data of $v(\sigma)$ and the decay of its tails. The synchronized approximants are reflectionless with known eigenvalues, so their Jost coefficients are explicit products, and we show that these products converge to the exponential of a rational function, which does not vanish and has essential singularities at $z=\pm1$ (Proposition~\ref{prop:Einf}). To conclude that $v(\sigma)$ itself has this Jost coefficient we need the approximants to converge in $\ell^2(\Z)$, which, given the pointwise convergence in Theorem~\ref{thm:focal-limit}, comes down to showing that the limiting field keeps the full mass $4\sigma$. We compute the difference between $4\sigma$ and the mass of $v(\sigma)$ (Lemma~\ref{lem:mass-balance}), express it through an energy $\mathsf H_n$ of the chain (Lemma~\ref{lem:energy}), and prove that this energy tends to zero along the lattice (Theorem~\ref{thm:tight}). This gives $\ell^2$ convergence and the scattering data of $v(\sigma)$ (Theorem~\ref{thm:transmission}). The rescaled energy $\sqrt n\,\mathsf H_n$ also has a limit, which gives the algebraic decay $\limsup_{n\to\infty}n^{3/4}|v_n(\sigma)|=\bigl(\mathsf k\,\sigma^{1/2}\bigr)^{1/2}$ of the tails (Theorems~\ref{thm:tail} and~\ref{thm:scaling}), with a constant $\mathsf k$ that Section~\ref{sec:confluence} computes.

\subsection{The Jost coefficient and its continuity on $\ell^2$}\label{sec:jost-coefficient}

Take the unimodular step \eqref{eq:U} and normalize the left Jost solution by $\phi_n^-(z)\sim z^ne_1$ as $n\to-\infty$. For a compactly supported field and $|z|>1$, to the right of the support,
\begin{equation}\label{eq:scattering-expansion}
 \phi_n^-(z)=\mathcal A(z)z^ne_1+\mathcal B(z)z^{-n}e_2 ,
\end{equation}
the zeros of $\mathcal A$ in $|z|>1$ are the discrete eigenvalues, and $1/\mathcal A$ is the transmission coefficient. For the reflectionless field generated by the eigenvalues $\lambda_j$, the limits $b_n\to0$ and $d_n\to-\lambda_j^{\pm2}$ of the Darboux matrices in Section~\ref{sec:darboux} give
\begin{equation}\label{eq:A-reflectionless}
 \mathcal A(z)=\prod_{j}\lambda_j^{-2}\prod_j\frac{z^2-\lambda_j^2}{z^2-\lambda_j^{-2}},
\end{equation}
where the prefactor is the total scalar change $e^{-I_1/2}$ from $T_n$ to $U_n$ and $I_1=4\sum_j\log\lambda_j$ on this class by Proposition~\ref{prop:trace}. For every field with finite logarithmic mass, the leading behavior of $U_n$ at large $z$ gives
\begin{equation}\label{eq:A-infinity}
 \mathcal A(\infty)=\prod_{n\in\Z}\bigl(1+|q_n|^2\bigr)^{-1/2}=e^{-I_1(q)/2}.
\end{equation}
The limiting field $v(\sigma)$ of Theorem~\ref{thm:focal-limit} lies in $\ell^2(\Z)$ but, as Theorem~\ref{thm:tail} shows, not in $\ell^1(\Z)$, so we need $\mathcal A$ on $\ell^2$. The next lemma constructs it there.

\begin{lemma}[Continuity of the Jost coefficient]\label{lem:jost-ell2}
Fix $|z|>1$ and put $C_z=(|z|^2-1)^{-1}$. For $q\in\ell^2(\Z)$ the left Jost solution exists, the limit
\begin{equation}\label{eq:A-limit}
 \mathcal A(z;q)=\lim_{n\to\infty}z^{-n}\bigl(\phi_n^-(z)\bigr)_1
\end{equation}
exists, and
\begin{equation}\label{eq:A-excursions}
 \mathcal A(z;q)=e^{-I_1(q)/2}\sum_{k\ge0}S_k(z;q),\qquad
 S_k(z;q)=\sum_{m_1<l_1<\cdots<m_k<l_k}\ \prod_{i=1}^k\Bigl(-\overline q_{m_i}q_{l_i}z^{-2(l_i-m_i)}\Bigr),
\end{equation}
with $|S_k(z;q)|\le (C_z\|q\|_{\ell^2}^2)^k/k!$. The map $q\mapsto\mathcal A(z;q)$ is Lipschitz on every bounded subset of $\ell^2(\Z)$, and the same holds for the right Jost solution and its coefficients.
\end{lemma}

\begin{proof}
\emph{Step 1.} Write $T_n=\Lambda+Q_n$ with $\Lambda=\diag(z,z^{-1})$ and
\[
 Q_n=\begin{pmatrix}0&q_n\\-\overline q_n&0\end{pmatrix},\qquad Q_ne_1=-\overline q_ne_2,\qquad Q_ne_2=q_ne_1 .
\]
For $m<n$, expanding the ordered product $T_{n-1}\cdots T_m$ gives a sum over the sets of sites $s_1<\cdots<s_p$ in $\{m,\ldots,n-1\}$ at which the factor $Q$ is taken. Applied to $e_1$, each such factor switches between $e_1$ and $e_2$, so the term ends on $e_1$ exactly when $p=2k$ is even.
We now pair the sites as $(m_i,l_i)=(s_{2i-1},s_{2i})$. Between $m_i$ and $l_i$ the vector is $e_2$ and each factor $\Lambda$ contributes $z^{-1}$, and elsewhere it is $e_1$ and each factor $\Lambda$ contributes $z$. Counting these factors,
\[
 \bigl(T_{n-1}\cdots T_mz^me_1\bigr)_1=z^n\sum_{k\ge0}\ \sum_{m\le m_1<l_1<\cdots<m_k<l_k\le n-1}\ \prod_{i=1}^k\Bigl(-\overline q_{m_i}q_{l_i}z^{-2(l_i-m_i)}\Bigr).
\]

\emph{Step 2.} Every ordered family $m_1<l_1<\cdots<m_k<l_k$ arises from exactly $k!$ of the $k$-tuples of pairs $m<l$, so
\[
 |S_k(z;q)|\le\frac1{k!}\Bigl(\sum_{m<l}|q_m||q_l||z|^{-2(l-m)}\Bigr)^k .
\]
Grouping the pairs by their lag $r=l-m$ and applying the Cauchy--Schwarz inequality $\sum_m|q_m||q_{m+r}|\le\|q\|_{\ell^2}^2$ for each $r$,
\begin{equation}\label{eq:pair-sum}
 \sum_{m<l}|q_m||q_l||z|^{-2(l-m)}=\sum_{r\ge1}|z|^{-2r}\sum_m|q_m||q_{m+r}|\le\|q\|_{\ell^2}^2\sum_{r\ge1}|z|^{-2r}=C_z\|q\|_{\ell^2}^2 ,
\end{equation}
which gives $|S_k(z;q)|\le(C_z\|q\|_{\ell^2}^2)^k/k!$.

\emph{Step 3.} By Step~2 the sum in Step~1 converges absolutely, uniformly in $m$ and $n$, so it has a limit as $m\to-\infty$ and $n\to\infty$, and that limit is $\sum_kS_k(z;q)$. The terms with an odd number of chosen sites make up the $e_2$ component. In such a term, with $2k+1$ chosen sites, the last chosen site $s$ switches the vector to $e_2$, and the factor $Q_s$ together with the factors $\Lambda$ at the sites $s+1,\ldots,n-1$ contributes $-\overline q_s\,z^{-(2(n-s)-1)}$ relative to $z^n$. The $k$ pairs before $s$ contribute as in Step~1, so Step~2 and the Cauchy--Schwarz inequality bound the sum of these terms, uniformly in $m$, by
\[
 |z|^ne^{C_z\|q\|_{\ell^2}^2}\sum_{s\le n-1}|q_s|\,|z|^{-(2(n-s)-1)}\le|z|^ne^{C_z\|q\|_{\ell^2}^2}\,\|q\|_{\ell^2}\Bigl(\sum_{r\ge1}|z|^{-2(2r-1)}\Bigr)^{1/2},
\]
and the same bound holds with $m=-\infty$. The series over all chosen sites $s_1<\cdots<s_{2k+1}\le n-1$ in $\Z$ therefore converges absolutely, and its partial sums over the sites $s_1\ge m$ converge as $m\to-\infty$. Hence the left Jost solution of the unnormalized problem $y_{n+1}=T_ny_n$ exists. Since $U_n=T_n/\sqrt{1+|q_n|^2}$, the left Jost solution of \eqref{eq:U} is this solution multiplied by $\prod_{j<n}(1+|q_j|^2)^{-1/2}$. This product converges because $\log(1+|q_j|^2)\le|q_j|^2$, and as $n\to\infty$ it tends to $e^{-I_1(q)/2}$. This proves \eqref{eq:A-limit} and \eqref{eq:A-excursions}.

\emph{Step 4.} Let $\|q\|_{\ell^2}\le M$ and $\|p\|_{\ell^2}\le M$. Since $|\overline q_mq_l-\overline p_mp_l|\le|q_m-p_m||q_l|+|p_m||q_l-p_l|$, grouping the pairs by $r=l-m$ as in \eqref{eq:pair-sum} and applying the Cauchy--Schwarz inequalities $\sum_m|q_m-p_m||q_{m+r}|\le\|q-p\|_{\ell^2}\|q\|_{\ell^2}$ and $\sum_m|p_m||q_{m+r}-p_{m+r}|\le\|p\|_{\ell^2}\|q-p\|_{\ell^2}$ for each $r$ gives
\[
 \Delta:=\sum_{m<l}\bigl|\overline q_mq_l-\overline p_mp_l\bigr||z|^{-2(l-m)}\le C_z\bigl(\|q\|_{\ell^2}+\|p\|_{\ell^2}\bigr)\|q-p\|_{\ell^2}\le2MC_z\|q-p\|_{\ell^2}.
\]
A difference of two products of $k$ factors is a sum of $k$ terms in which one factor is replaced by a difference of factors, and the other factors are bounded by the pair sums of $q$ or of $p$, which add up to at most $2C_zM^2$. With the counting of Step~2,
\[
 |S_k(z;q)-S_k(z;p)|\le\frac{k}{k!}\bigl(2C_zM^2\bigr)^{k-1}\Delta,\qquad \sum_{k\ge1}\frac{k}{k!}\bigl(2C_zM^2\bigr)^{k-1}=e^{2C_zM^2},
\]
so $q\mapsto\sum_kS_k(z;q)$ is Lipschitz on the ball of radius $M$. For the prefactor, $x\mapsto e^{-x/2}$ has Lipschitz constant $\tfrac12$ on $x\ge0$, and $|\log(1+a^2)-\log(1+b^2)|\le2\max(a,b)|a-b|$ for $a,b\ge0$, so the Cauchy--Schwarz inequality gives
\[
 \bigl|e^{-I_1(q)/2}-e^{-I_1(p)/2}\bigr|\le\tfrac12\sum_n2\max\bigl(|q_n|,|p_n|\bigr)|q_n-p_n|\le2M\|q-p\|_{\ell^2}.
\]
Both factors in \eqref{eq:A-excursions} are bounded and Lipschitz on the ball, so their product is Lipschitz there. Running the construction from $+\infty$ instead of $-\infty$ gives the right Jost solution, with identical bounds.
\end{proof}

\subsection{The limiting Jost coefficient}

\begin{proposition}[Limit of the Jost coefficients]\label{prop:Einf}
Let the rapidities $\alpha_{N,j}$ satisfy \eqref{eq:small-steps} and let $\mathcal A_N$ be the Jost coefficient \eqref{eq:A-reflectionless} of the $N$th synchronized approximant. Then, uniformly on $|z|\ge1+\delta$ for every $\delta>0$,
\begin{equation}\label{eq:Einf}
 \mathcal A_N(z)\xrightarrow{N\to\infty} E_\infty(z)=\exp\left(-2\sigma\,\frac{z^2+1}{z^2-1}\right).
\end{equation}
The limit has no zeros in $|z|>1$, satisfies $|E_\infty(z)|<1$ there, has $E_\infty(\infty)=e^{-2\sigma}$, and has essential singularities at $z=\pm1$.
\end{proposition}

\begin{proof}
With $\lambda_j=e^{\alpha_j}$ and $w=z^{-2}$, each factor of \eqref{eq:A-reflectionless} satisfies
\[
 \log\frac{z^2-\lambda_j^2}{z^2-\lambda_j^{-2}}-2\log\lambda_j
 =\log\frac{1-e^{2\alpha_j}w}{1-e^{-2\alpha_j}w}-2\alpha_j
 =-\frac{4\alpha_jw}{1-w}-2\alpha_j+O(\alpha_j^2),
\]
uniformly on $|w|\le(1+\delta)^{-2}$, because the left side is analytic in $(\alpha,w)$ on a neighborhood of $\{0\}\times\{|w|\le(1+\delta)^{-2}\}$ and vanishes at $\alpha=0$. Summing over $j$ and using $\sum_j\alpha_j^2\le \bar h_N\sigma_N\to0$ gives
\[
 \log\mathcal A_N(z)\xrightarrow{N\to\infty}-\sigma\left(\frac{4}{z^2-1}+2\right)=-2\sigma\frac{z^2+1}{z^2-1},
\]
which is \eqref{eq:Einf}, and since $E_\infty$ is the exponential of a function analytic in $|z|>1$, it does not vanish there. For $|z|>1$ the quantity $(z^2+1)/(z^2-1)$ has positive real part, so $|E_\infty|<1$, and $z=\pm1$ are poles of the exponent and therefore essential singularities of $E_\infty$. Evaluation at $w=0$ gives $E_\infty(\infty)=e^{-2\sigma}$.
\end{proof}

\begin{figure}[htbp]
\centering
\includegraphics[width=\linewidth]{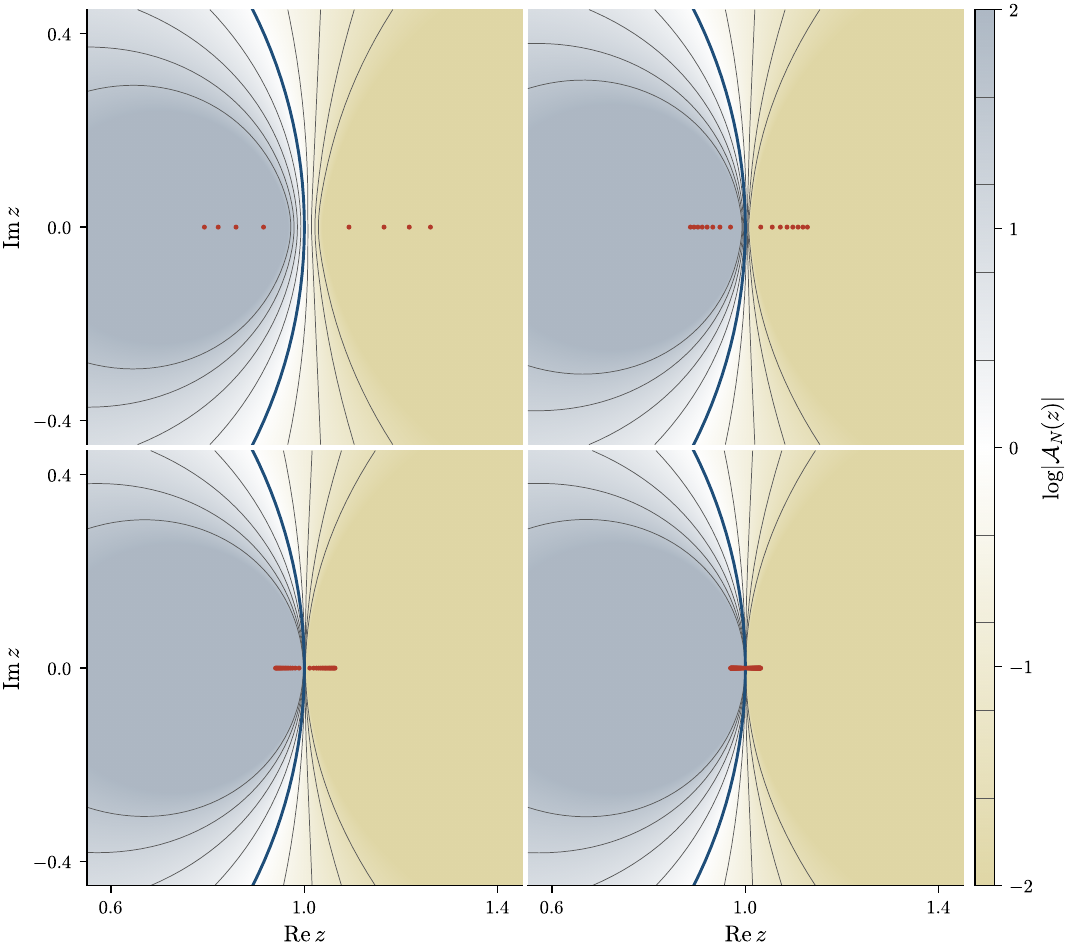}
\caption{Spectral portrait of the ladder on $a=1/N$ for $N=4,8,16,32$, read left to right and top to bottom. The arc is the continuous spectrum $|z|=1$, and the dots are the zeros $\lambda_j$ and the poles $\lambda_j^{-1}$ of the Jost coefficient \eqref{eq:A-reflectionless}. The color and the level curves, drawn at multiples of $0.4$, show $\log|\mathcal A_N(z)|$ from \eqref{eq:logA}, with the color scale clipped at $\pm2$. The zero--pole pairs condense at the band edge $z=1$ into the point dipole \eqref{eq:dipole}.}
\label{fig:condensation}
\end{figure}

\begin{remark}[The essential singularity]\label{rem:band-edge}
In the variable $z=e^u$ the exponent in \eqref{eq:Einf} is $-2\sigma\coth u$, and near the band edge $E_\infty=\exp(-2\sigma/u+O(u))$. At finite $N$ the zeros and poles of $\mathcal A_N$ lie on the real segment $1<z<e^{\bar h_N}$ and on its reciprocal, and as the segment shrinks to the band edge the zeros and poles pinch into an essential singularity of exponential type, as Figure~\ref{fig:condensation} shows. This is the lattice form of the structure that the Riemann--Hilbert problem of Bilman, Ling and Miller has at the origin of the spectral plane for the rogue wave of infinite order \cite{BLM2020}. The data consisting of $E_\infty$ and the alignment of the norming constants should determine $V(t;\sigma)$ through a pole-free lattice Riemann--Hilbert problem with a single jump on a small circle about $z=1$. We do not attempt that construction here.
\end{remark}

Figure~\ref{fig:condensation} displays the limit \eqref{eq:Einf} in the spectral plane for the ladder of Definition~\ref{def:ladder} on $a=1/N$, so that $c=1$ and $\sigma=2/3$ in \eqref{eq:peak-limit}. The arc is the continuous spectrum $|z|=1$ of the AL spectral problem \eqref{eq:lax}. The dots on the real axis are the zeros $\lambda_j=e^{\alpha_j}$ of the rational function \eqref{eq:A-reflectionless} and its poles $\lambda_j^{-1}$, where $\alpha_j=\arsinh s_j$ and the $s_j$ are the rungs \eqref{eq:intro-ZS-ladder}. The color shows the logarithm of the modulus of \eqref{eq:A-reflectionless}, continued as a rational function to the whole plane,
\begin{equation}\label{eq:logA}
 \log|\mathcal A_N(z)|=\sum_{j=0}^{N-1}\Bigl(\log\bigl|z^2-\lambda_j^2\bigr|-\log\bigl|z^2-\lambda_j^{-2}\bigr|-2\alpha_j\Bigr),
\end{equation}
and the thin curves are its level sets. The $j$th term of \eqref{eq:logA} is the planar electrostatic potential of unit positive charges at the zeros $\pm\lambda_j$ and unit negative charges at the poles $\pm\lambda_j^{-1}$. For $|z|=1$ one has $|z^2-\lambda_j^2|=\lambda_j^2|z^2-\lambda_j^{-2}|$, so every term vanishes on the unit circle, and the reflection $z\mapsto1/\overline z$ changes the sign of every term. The potential is therefore zero on the continuous spectrum, negative outside the unit circle and positive inside it.

The zero and the pole of the $j$th pair are separated by
\begin{equation}\label{eq:pair-separation}
 \lambda_j-\lambda_j^{-1}=2\sinh\alpha_j=2s_j ,
\end{equation}
so each pair is a dipole of moment $2s_j$ on the real axis, and the midpoint sum behind \eqref{eq:peak-limit} gives the total moment $2\sum_js_j\to2\sigma$. As $N$ grows, the pairs collapse onto the band edges $z=\pm1$ while their total moment stays finite, and Proposition~\ref{prop:Einf} gives the limit of \eqref{eq:logA} as
\begin{equation}\label{eq:dipole}
 \log|E_\infty(z)|=-2\sigma\operatorname{Re}\frac{z^2+1}{z^2-1}
 =-2\sigma-2\sigma\operatorname{Re}\frac1{z-1}+2\sigma\operatorname{Re}\frac1{z+1}.
\end{equation}
The constant is $\log E_\infty(\infty)=-I_1/2$ from \eqref{eq:A-infinity}, and the other two terms are the potentials of point dipoles of moment $2\sigma$ at the two band edges. The level curves of the dipole at $z=1$ are circles through $z=1$ centered on the real axis. In the first panel of Figure~\ref{fig:condensation} the level curves cross the real axis in the gap between the zeros and the poles, and by $N=32$ they pass through the single point $z=1$ in the pattern of \eqref{eq:dipole}. Along the real axis \eqref{eq:dipole} tends to $-\infty$ as $z\downarrow1$ and to $+\infty$ as $z\uparrow1$, while it vanishes on the unit circle, and this dependence on the direction of approach is the essential singularity of Remark~\ref{rem:band-edge}.

\subsection{Mass balance and the energy of the chain}\label{sec:mass-balance}

Whether the limiting field itself has the data $E_\infty$ depends on whether logarithmic mass escapes to infinity in the focal limit. Theorem~\ref{thm:focal-limit} gives the inequality $\le4\sigma$ in \eqref{eq:limit-mass} through Fatou's lemma. The rapidity flow gives the deficit exactly.

\begin{lemma}[Mass balance]\label{lem:mass-balance}
Let $v_n(\xi)$, $n\ge0$, solve \eqref{eq:focal-ode} and extend it evenly by $v_{-n}=v_n$. For every $M\ge1$ and $\sigma>0$,
\begin{equation}\label{eq:mass-balance}
 \sum_{|n|<M}\log\bigl(1+v_n(\sigma)^2\bigr)
 =4\sigma-4\int_0^\sigma\bigl(1+\cos2\theta_M(\xi)\bigr)\dd\xi .
\end{equation}
\end{lemma}

\begin{proof}
With $v_n=\tan\delta_n$ and $\theta_{n+1}=\theta_n+\delta_n$ as in \eqref{eq:delta-definition}, equation \eqref{eq:focal-ode} gives
\[
 \frac{d}{d\xi}\log(1+v_n^2)=\frac{2v_nv_n'}{1+v_n^2}=4\sin\delta_n\bigl(\sin\delta_n\cos2\theta_n+\cos\delta_n\sin2\theta_n\bigr)=4\sin\delta_n\sin(2\theta_n+\delta_n),
\]
and the product-to-sum formula turns the right side into $2\bigl(\cos2\theta_n-\cos(2\theta_n+2\delta_n)\bigr)=2\bigl(\cos2\theta_n-\cos2\theta_{n+1}\bigr)$. The sum over $0\le n<M$ telescopes to $2(\cos2\theta_0-\cos2\theta_M)$. Since $\cos2\theta_0=\tanh2\xi$, $2\int_0^\sigma\tanh2\xi\,\dd\xi=\log\cosh2\sigma$ and $v_n(0)=0$, integrating from $0$ to $\sigma$ gives
\[
 \sum_{n=0}^{M-1}\log\bigl(1+v_n(\sigma)^2\bigr)=\log\cosh2\sigma-2\int_0^\sigma\cos2\theta_M\,\dd\xi .
\]
By \eqref{eq:first-limit-sites}, $\log(1+v_0(\sigma)^2)=2\log\cosh2\sigma$. Doubling the one-sided sum and removing the $n=0$ term once,
\[
 \sum_{|n|<M}\log\bigl(1+v_n(\sigma)^2\bigr)=-4\int_0^\sigma\cos2\theta_M\,\dd\xi=4\sigma-4\int_0^\sigma\bigl(1+\cos2\theta_M\bigr)\dd\xi ,
\]
which is \eqref{eq:mass-balance}.
\end{proof}

The second display in the proof, written at a general $\xi$, is the mass of the first $M$ sites,
\begin{equation}\label{eq:one-sided}
 \sum_{n=0}^{M-1}\log\bigl(1+v_n(\xi)^2\bigr)=\log\cosh(2\xi)-2\int_0^\xi\cos\bigl(2\theta_M(\eta)\bigr)\dd\eta ,
\end{equation}
and we use it in the proof of Theorem~\ref{thm:tight}. Since $1+\cos2\theta_M\ge0$, letting $M\to\infty$ in \eqref{eq:mass-balance} shows that $v(\sigma)$ has the full mass $4\sigma$ if and only if $\int_0^\sigma(1+\cos2\theta_M)\,\dd\xi\to0$, that is, if and only if $\cos2\theta_M\to-1$ in $L^1(0,\sigma)$ as $M\to\infty$. To prove this we use an energy of the chain, built from the similarity law of Theorem~\ref{thm:law}, whose second term is $2\xi(1+\cos2\theta_M)$.

\begin{lemma}[Energy law]\label{lem:energy}
Let $v_n(\xi)$ and $\theta_n(\xi)$ solve \eqref{eq:focal-ode} and define, for $n\ge1$,
\begin{equation}\label{eq:H}
 \mathsf H_n=n\,v_{n-1}v_n+2\xi\bigl(1+\cos(2\theta_n)\bigr).
\end{equation}
Then $\mathsf H_1=2\xi$ and $\mathsf H_{n+1}-\mathsf H_n=-v_{n-1}v_n$ for every $n\ge1$.
\end{lemma}

\begin{proof}
Since $\tan(\theta_{n+1}-\theta_n)=v_n$, equation \eqref{eq:dP} reads $nv_n-(n-1)v_{n-1}=2\xi\mathsf s_n$. Adding this at $n$ and at $n+1$ gives
\[
 (n+1)v_{n+1}-(n-1)v_{n-1}=2\xi(\mathsf s_n+\mathsf s_{n+1}),
\]
and multiplying by $v_n$ and using the first identity in \eqref{eq:trig}, $v_n(\mathsf s_n+\mathsf s_{n+1})=\mathsf c_n-\mathsf c_{n+1}$, we obtain
\[
 2\xi(\mathsf c_n-\mathsf c_{n+1})=(n+1)v_nv_{n+1}-nv_{n-1}v_n+v_{n-1}v_n .
\]
Therefore
\[
 \mathsf H_{n+1}-\mathsf H_n=(n+1)v_nv_{n+1}-nv_{n-1}v_n-2\xi(\mathsf c_n-\mathsf c_{n+1})=-v_{n-1}v_n .
\]
For $n=1$, \eqref{eq:first-limit-sites} gives $v_0v_1=\sinh(2\xi)\cdot2\xi/\cosh(2\xi)=2\xi\tanh(2\xi)$, and $\theta_1=\pi/2-\theta_0$ gives $\mathsf c_1=-\mathsf c_0=-\tanh(2\xi)$, so
\[
 \mathsf H_1=2\xi\tanh(2\xi)+2\xi\bigl(1-\tanh(2\xi)\bigr)=2\xi .
\]
\end{proof}

The energy $\mathsf H_n$ is the lattice form of an energy for the similarity equation \eqref{eq:Y}. With $z=n\xi$ and $\theta_n=Y(z)+\pi/4$ {to leading order}, so that $\mathsf c_n=-\sin(2Y)${, and with $v_n=\xi Y'(z)+O(\xi^3)$ for small $\xi$, uniformly in $n$, by Corollary~\ref{cor:profile},}
the quantity $\mathsf H_n/\xi$ approaches{, as $\xi\to0$ with $z$ fixed,}
\[
 E(z)=zY'(z)^2+2\bigl(1-\sin(2Y(z))\bigr),\qquad \frac{dE}{dz}=2Y'\bigl(zY''+Y'-2\cos(2Y)\bigr)-Y'^2=-Y'^2 ,
\]
where the last step uses \eqref{eq:Y}. This is the energy of a damped pendulum in the angle $2Y$, and $Y'^2$ is the rate at which friction dissipates it. On the lattice the corresponding decrement $v_{n-1}v_n$ changes sign wherever consecutive sites have opposite signs, so $\mathsf H_n$ can increase from one site to the next, and the proof of Theorem~\ref{thm:tight} uses that the decrements are summable, $\sum_n|v_{n-1}v_n|\le\sum_nv_n^2<\infty$, which follows from the Cauchy--Schwarz inequality and $v(\xi)\in\ell^2(\Z)$ in Theorem~\ref{thm:focal-limit}.

\subsection{Tightness}

\begin{theorem}[Tightness]\label{thm:tight}
Let $v_n(\xi)$ and $\theta_n(\xi)$ solve \eqref{eq:focal-ode}, and let $\mathsf H_n$ be the energy \eqref{eq:H}. For every $\xi>0$,
\begin{equation}\label{eq:tight}
 \mathsf H_M(\xi)\to0,\qquad \cos\bigl(2\theta_M(\xi)\bigr)\to-1,\qquad Mv_{M-1}(\xi)v_M(\xi)\to0\qquad\text{as }M\to\infty,
\end{equation}
and the convergence is uniform on compact subsets of $\xi>0$.
\end{theorem}

\begin{proof}
Fix $0<\xi_-<\xi_+$. All uniform statements below refer to $\xi\in[0,\xi_+]$ in Steps~1 and~2 and to $\xi\in[\xi_-,\xi_+]$ afterwards.

\emph{Step 1.} Put $I^{(M)}(\xi)=\sum_{n=0}^{M-1}\log\bigl(1+v_n(\xi)^2\bigr)$. By \eqref{eq:one-sided},
\[
 \partial_\xi I^{(M)}(\xi)=2\tanh(2\xi)-2\cos\bigl(2\theta_M(\xi)\bigr),\qquad 0\le I^{(M)}(\xi)\le\log\cosh(2\xi)+2\xi ,
\]
so each $I^{(M)}$ is continuously differentiable with $|\partial_\xi I^{(M)}|\le4$, and the sequence $I^{(M)}(\xi)$ increases in $M$ and is bounded. Its pointwise limit $I^{(\infty)}$ {therefore satisfies $|I^{(\infty)}(\xi)-I^{(\infty)}(\eta)|\le4|\xi-\eta|$, so it is Lipschitz continuous with constant $4$. Dini's theorem states that a monotone sequence of continuous functions on a compact interval that converges pointwise to a continuous limit converges uniformly, and it gives}
$I^{(M)}\to I^{(\infty)}$ uniformly on $[0,\xi_+]$. By \eqref{eq:law}, $n|v_n|\le2\xi\sum_{k=1}^n|\mathsf s_k|\le2\xi n$, so $|v_n|\le2\xi_+$ for $n\ge1$. Since $\log(1+x^2)\ge x^2/(1+K^2)$ for $|x|\le K$, with $K=2\xi_+$,
\[
 \sum_{n\ge M}v_n^2\le(1+K^2)\bigl(I^{(\infty)}-I^{(M)}\bigr)\xrightarrow{M\to\infty}0\qquad\text{uniformly on }[0,\xi_+].
\]

\emph{Step 2.} Lemma~\ref{lem:energy} gives $\mathsf H_M=2\xi-\sum_{n=1}^{M-1}v_{n-1}v_n$. Since $|v_{n-1}v_n|\le\tfrac12(v_{n-1}^2+v_n^2)$, Step~1 shows that $\sum_{n\ge M}|v_{n-1}v_n|\to0$ uniformly, so
\[
 \mathsf H_M\xrightarrow{M\to\infty}\mathsf H_\infty=2\xi-\sum_{n\ge1}v_{n-1}v_n\qquad\text{uniformly on }[0,\xi_+],
\]
and $\mathsf H_\infty$ is continuous as a uniform limit of continuous functions.

\emph{Step 3.} Multiply \eqref{eq:dP}, in the form $nv_n-(n-1)v_{n-1}=2\xi\mathsf s_n$, by $\mathsf s_n/n$, which gives $2\xi\mathsf s_n^2/n=\mathsf s_nv_n-\mathsf s_nv_{n-1}+\mathsf s_nv_{n-1}/n$. Summing over $1\le n\le M$, shifting the index in $\sum_n\mathsf s_nv_{n-1}$, and using the second identity in \eqref{eq:trig}, $\mathsf s_{n+1}-\mathsf s_n=v_n(\mathsf c_{n+1}+\mathsf c_n)$,
\[
 \sum_{n=1}^M\frac{2\xi\,\mathsf s_n^2}{n}=\mathsf s_Mv_M-\mathsf s_1v_0-\sum_{n=1}^{M-1}v_n^2(\mathsf c_{n+1}+\mathsf c_n)+\sum_{n=1}^M\frac{\mathsf s_nv_{n-1}}{n} .
\]
On the right, $|\mathsf s_Mv_M|\le2\xi$, $|\mathsf s_1v_0|\le\sinh(2\xi)$, the third sum is at most $2\sum_nv_n^2$, and the Cauchy--Schwarz inequality bounds the last sum by $\bigl(\sum_n n^{-2}\bigr)^{1/2}\bigl(\sum_nv_n^2\bigr)^{1/2}$. All of these are bounded in $M$ by Step~1, so for $\xi>0$
\begin{equation}\label{eq:virial}
 \sum_{n\ge1}\frac{\mathsf s_n^2}{n}<\infty .
\end{equation}

\emph{Step 4.} Suppose $v_{n-1}v_n<0$ for some $n\ge2$. Then $nv_n$ and $-(n-1)v_{n-1}$ have the same sign, so \eqref{eq:dP} gives $n|v_n|+(n-1)|v_{n-1}|=2\xi|\mathsf s_n|$, and the inequality between the arithmetic and geometric means gives $2\sqrt{n(n-1)|v_{n-1}v_n|}\le2\xi|\mathsf s_n|$. Hence
\[
 |v_{n-1}v_n|\le\frac{\xi^2\mathsf s_n^2}{n(n-1)}\le\frac{\xi^2}{n(n-1)}\qquad\text{whenever }v_{n-1}v_n<0 .
\]
When $v_{n-1}v_n\ge0$ the product is nonnegative, so in both cases
\begin{equation}\label{eq:neg}
 nv_{n-1}v_n\ge-\frac{\xi^2}{n-1},\qquad n\ge2 .
\end{equation}

\emph{Step 5.} Since $\sum_n|v_{n-1}v_n|<\infty$, the terms $n|v_{n-1}v_n|$ cannot stay above a positive constant, because the harmonic series diverges. Along a subsequence $n|v_{n-1}v_n|\to0$, and along it $\mathsf H_n-2\xi(1+\mathsf c_n)=nv_{n-1}v_n\to0$. Since $0\le2\xi(1+\mathsf c_n)\le4\xi$, this gives $0\le\mathsf H_\infty\le4\xi$. Suppose $0<\mathsf H_\infty<4\xi$ at some $\xi>0$, and choose $\varepsilon>0$ with $\varepsilon<\mathsf H_\infty<4\xi-\varepsilon$. Take $n_0$ with $|\mathsf H_n-\mathsf H_\infty|<\varepsilon/2$ for $n\ge n_0$, and let $\mathcal S$ be the set of $n\ge n_0$ with $n|v_{n-1}v_n|\ge\varepsilon/2$. Then
\[
 \sum_{n\in\mathcal S}\frac1n\le\frac2\varepsilon\sum_n|v_{n-1}v_n|<\infty .
\]
For $n\ge n_0$ outside $\mathcal S$, $|2\xi(1+\mathsf c_n)-\mathsf H_\infty|\le|nv_{n-1}v_n|+|\mathsf H_n-\mathsf H_\infty|<\varepsilon$, so $1+\mathsf c_n$ and $1-\mathsf c_n$ are both bounded below by a positive constant $\eta_1$, and $\mathsf s_n^2=(1+\mathsf c_n)(1-\mathsf c_n)\ge\eta_1^2$. By \eqref{eq:virial},
\[
 \sum_{n\ge n_0,\,n\notin\mathcal S}\frac1n\le\frac1{\eta_1^2}\sum_n\frac{\mathsf s_n^2}{n}<\infty .
\]
Together the two sums would make the harmonic series converge, a contradiction. Hence $\mathsf H_\infty(\xi)$ equals $0$ or $4\xi$ for every $\xi>0$.

\emph{Step 6.} Lemma~\ref{lem:energy} and \eqref{eq:first-limit-sites} give $\mathsf H_2=\mathsf H_1-v_0v_1=2\xi\bigl(1-\tanh(2\xi)\bigr)$. By \eqref{eq:neg}, $-v_{n-1}v_n\le\xi^2/(n(n-1))$ for every $n\ge2$, and $\sum_{n\ge2}1/(n(n-1))=1$, so
\[
 \mathsf H_\infty=\mathsf H_2-\sum_{n\ge2}v_{n-1}v_n\le2\xi\bigl(1-\tanh(2\xi)\bigr)+\xi^2<2\xi+\xi^2<4\xi\qquad\text{for }0<\xi<2 .
\]
By Step~5, $\mathsf H_\infty=0$ on $0<\xi<2$.

\emph{Step 7.} By Steps~2 and~5, $\mathsf H_\infty$ is continuous on $\xi>0$ and takes the values $0$ and $4\xi$. The sets $\{\xi>0:\mathsf H_\infty(\xi)=0\}$ and $\{\xi>0:\mathsf H_\infty(\xi)=4\xi\}$ are closed in $(0,\infty)$, disjoint and cover it. Since $(0,\infty)$ is connected and the first set contains $(0,2)$ by Step~6, the second set is empty and $\mathsf H_\infty=0$ for every $\xi>0$.

\emph{Step 8.} By the definition \eqref{eq:H} and \eqref{eq:neg},
\[
 0\le2\xi\bigl(1+\mathsf c_M\bigr)=\mathsf H_M-Mv_{M-1}v_M\le\mathsf H_M+\frac{\xi^2}{M-1},\qquad Mv_{M-1}v_M=\mathsf H_M-2\xi\bigl(1+\mathsf c_M\bigr).
\]
On $[\xi_-,\xi_+]$, Step~2 and Step~7 give $\mathsf H_M\to0$ uniformly, so the first bound gives $1+\mathsf c_M\le\bigl(\mathsf H_M+\xi_+^2/(M-1)\bigr)/(2\xi_-)\to0$ uniformly, and the second identity then gives $Mv_{M-1}v_M\to0$ uniformly. This proves \eqref{eq:tight}.
\end{proof}

\begin{corollary}[Sum rules]\label{cor:sumrules}
Let $\sigma>0$ and let $v_n(\sigma)$ be the even sequence whose entries for $n\ge0$ solve \eqref{eq:focal-ode} at $\xi=\sigma$. Then
\begin{gather}
 \sum_{n\in\Z}\log\bigl(1+v_n^2\bigr)=4\sigma=\sum_{n\in\Z}v_nv_{n+1}, \label{eq:mass-identity}\\
 \sum_{n\in\Z}(v_{n+1}-v_n)^2=2\sum_{n\in\Z}\bigl(v_n^2-\log(1+v_n^2)\bigr), \label{eq:H1-identity}
\end{gather}
and for every $M\ge1$,
\begin{equation}\label{eq:tail-sums}
 \sum_{n\ge M}\log\bigl(1+v_n^2\bigr)=\int_0^\sigma2\bigl(1+\cos(2\theta_M(\xi))\bigr)\dd\xi,\qquad
 \sum_{n\ge M}v_{n-1}v_n=\mathsf H_M(\sigma).
\end{equation}
\end{corollary}

\begin{proof}
Theorem~\ref{thm:tight} and bounded convergence in \eqref{eq:one-sided} give the one-sided mass $\log\cosh(2\sigma)+2\sigma$ and the first formula in \eqref{eq:tail-sums}. The second is $\mathsf H_M-\mathsf H_\infty$ by Lemma~\ref{lem:energy}. The two-sided sums in \eqref{eq:mass-identity} follow by evenness and $\log(1+v_0^2)=2\log\cosh(2\sigma)$, and \eqref{eq:H1-identity} is $2\sum v_n^2-2\sum v_nv_{n+1}$.
\end{proof}

\begin{theorem}[Transmission of the focal limit]\label{thm:transmission}
Assume \eqref{eq:small-steps}, let $v^{(N)}$ and $v(\sigma)$ be the fields defined in Section~\ref{sec:focal-limit}, and let $V(t;\sigma)$ be the bounded solution of \eqref{eq:AL} with $V(0;\sigma)=v(\sigma)$.
\begin{enumerate}
\item[(i)] $\|v^{(N)}-v(\sigma)\|_{\ell^2}\xrightarrow{N\to\infty}0$.
\item[(ii)] $V(t;\sigma)\in\ell^2(\Z)$ for every $t\in\R$, and
\begin{equation}\label{eq:transmission-identity}
 \mathcal A\bigl(z;V(t;\sigma)\bigr)=\exp\left(-2\sigma\,\frac{z^2+1}{z^2-1}\right)\qquad\text{for all }t\in\R\text{ and }|z|>1 .
\end{equation}
\item[(iii)] For every $t\in\R$ and $|z|>1$, the only solution of $y_{n+1}=U_n(z)y_n$ with $q=V(t;\sigma)$ that lies in $\ell^2(\Z)$ is $y=0$.
\end{enumerate}
\end{theorem}

\begin{proof}
\emph{Step 1.} Put $f_N(n)=\log\bigl(1+(v_n^{(N)})^2\bigr)$ and $f(n)=\log\bigl(1+v_n(\sigma)^2\bigr)$. These are nonnegative, $f_N\to f$ pointwise by Theorem~\ref{thm:focal-limit}(i), and
\[
 \sum_nf_N(n)=4\sigma_N\xrightarrow{N\to\infty}4\sigma=\sum_nf(n)
\]
by Proposition~\ref{prop:trace} and \eqref{eq:mass-identity}. Scheff\'e's lemma~\cite{Scheffe1947} then gives $\sum_n|f_N(n)-f(n)|\to0$. Explicitly, $|f_N-f|=f_N+f-2\min(f_N,f)$ and $0\le\min(f_N,f)\le f$, so dominated convergence gives $\sum_n\min(f_N,f)\to\sum_nf=4\sigma$, and therefore
\[
 \sum_n|f_N(n)-f(n)|\xrightarrow{N\to\infty}4\sigma+4\sigma-2\cdot4\sigma=0 .
\] By Corollary~\ref{cor:peak}, $|v_n^{(N)}|\le\sinh(2\sigma_N)\le M_0$ for a constant $M_0$, and $x^2\le(1+M_0^2)\log(1+x^2)$ for $|x|\le M_0$, so for every $L$
\[
 \sum_{|n|>L}\bigl(v_n^{(N)}\bigr)^2\le(1+M_0^2)\Bigl(\sum_{|n|>L}f(n)+\sum_n|f_N(n)-f(n)|\Bigr).
\]
Given $\varepsilon>0$, choose $L$ with $(1+M_0^2)\sum_{|n|>L}f(n)<\varepsilon$ and $\sum_{|n|>L}v_n(\sigma)^2<\varepsilon$. Then
\[
 \|v^{(N)}-v(\sigma)\|_{\ell^2}^2\le\sum_{|n|\le L}\bigl|v_n^{(N)}-v_n(\sigma)\bigr|^2+2\sum_{|n|>L}\Bigl(\bigl(v_n^{(N)}\bigr)^2+v_n(\sigma)^2\Bigr),
\]
and as $N\to\infty$ the first sum tends to zero by Theorem~\ref{thm:focal-limit}(i) and the second is eventually below $6\varepsilon$. This proves (i).

\emph{Step 2.} The coefficient $\mathcal A(z;q)$ in \eqref{eq:A-excursions} is unchanged by $q\mapsto e^{i\phi}q$, because it involves $q$ through $|q_n|$ and the products $\overline q_mq_l$, so $\mathcal A(z;v^{(N)})$ is the reflectionless product \eqref{eq:A-reflectionless} for the points $e^{\alpha_{N,j}}$. Proposition~\ref{prop:Einf} sends it to $E_\infty(z)$, and Lemma~\ref{lem:jost-ell2} together with (i) sends it to $\mathcal A(z;v(\sigma))$, so $\mathcal A(z;v(\sigma))=E_\infty(z)$ for $|z|>1$.

\emph{Step 3.} For a solution of \eqref{eq:AL},
\[
 \frac{d}{dt}\log\bigl(1+|q_n|^2\bigr)=\frac{2\operatorname{Re}(\overline q_n\dot q_n)}{1+|q_n|^2}=-2\operatorname{Im}\bigl(\overline q_nq_{n+1}\bigr)+2\operatorname{Im}\bigl(\overline q_{n-1}q_n\bigr),
\]
which telescopes in $n$, so $I_1$ is conserved along solutions in $\ell^2(\Z)$, as Ablowitz and Ladik observed~\cite{AL1976}. Since $\log(1+|q_n|^2)\le I_1(q)$ for each $n$,
\[
 \sup_n|q_n|^2\le e^{I_1(q)}-1,\qquad \|q\|_{\ell^2}^2\le\Bigl(1+\sup_n|q_n|^2\Bigr)I_1(q)\le e^{I_1(q)}I_1(q).
\]
The shifts are isometries of $\ell^2(\Z)$, and the pointwise bound in Step~2 of the proof of Corollary~\ref{cor:focal-evolution} shows that the vector field $F$ of \eqref{eq:AL} is Lipschitz on $\ell^2$ among sequences with $\sup_n|q_n|\le M$. With the a priori bounds above, the Picard theorem and Gronwall's inequality give, for every $q(0)\in\ell^2(\Z)$, a unique global solution $q\in C(\R;\ell^2)$, and for two solutions with $I_1\le K$,
\[
 \|q(t)-p(t)\|_{\ell^2}\le e^{L_K|t|}\|q(0)-p(0)\|_{\ell^2},
\]
where $L_K$ depends only on $K$. Bounded solutions are unique by Step~4 of the proof of Corollary~\ref{cor:focal-evolution}, so the solution from $v(\sigma)\in\ell^2$ is $V(t;\sigma)$, and $V(t;\sigma)\in\ell^2(\Z)$ for every $t$.

\emph{Step 4.} For data in $\ell^1(\Z)$, which the flow preserves because the shifts are also isometries of $\ell^1(\Z)$ and the Lipschitz bound of Step~3 holds in the $\ell^1$ norm, the temporal equation $\dot y_n=\mathcal V_n(z)y_n$ in \eqref{eq:lax}, the limits $\mathcal V_n(z)\to i\diag(z^2-1,1-z^{-2})$ as $|n|\to\infty$, and the conservation of $I_1$ show that $\mathcal A(z;q(t))$ is independent of $t$. This is the standard time evolution of the AL scattering data~\cite[Ch.~3]{APT2004}. Let $p^{(k)}\in\ell^1(\Z)$ converge to $v(\sigma)$ in $\ell^2$, for example by truncation, and let $p^{(k)}(t)$ be the solutions from them. By Step~3, $p^{(k)}(t)\to V(t;\sigma)$ in $\ell^2$ for every $t$, and Lemma~\ref{lem:jost-ell2} gives
\[
 \mathcal A\bigl(z;V(t;\sigma)\bigr)=\lim_{k\to\infty}\mathcal A\bigl(z;p^{(k)}(t)\bigr)=\lim_{k\to\infty}\mathcal A\bigl(z;p^{(k)}\bigr)=\mathcal A\bigl(z;v(\sigma)\bigr)=E_\infty(z),
\]
the last equality by Step~2. This proves (ii).

\emph{Step 5.} Fix $t$ and $|z|>1$, let $y\in\ell^2(\Z)$ solve $y_{n+1}=U_n(z)y_n$ with $q=V(t;\sigma)$, and let $\phi^-$ be the left Jost solution of Lemma~\ref{lem:jost-ell2}, normalized by $z^{-n}\phi_n^-\to e_1$ as $n\to-\infty$. Since $\det U_n(z)=1$, the determinant $\det\bigl(y_n,\phi_n^-\bigr)$ is independent of $n$. As $n\to-\infty$, $y_n\to0$ and $\phi_n^-\to0$ because $|z|>1$, so the determinant vanishes, $y_n$ is parallel to $\phi_n^-$ for every $n$, and linearity of the recursion gives $y=c\,\phi^-$ for a constant $c$. By \eqref{eq:A-limit}, $|(y_n)_1|=|c|\,|z|^n\,\bigl|z^{-n}(\phi_n^-)_1\bigr|$ behaves like $|c|\,|z|^n|E_\infty(z)|$ as $n\to\infty$. Since $E_\infty(z)\ne0$ and $y_n\to0$, we get $c=0$, which proves (iii).
\end{proof}

\begin{definition}[Infinite-order Ablowitz--Ladik soliton]\label{def:infinite-order}
For $\sigma>0$, the solution $V(t;\sigma)$ of \eqref{eq:AL} with $V(0;\sigma)=v(\sigma)$ is the infinite-order soliton of the Ablowitz--Ladik lattice.
\end{definition}

Each synchronized approximant is a reflectionless $N$-soliton, and its Jost coefficient \eqref{eq:A-reflectionless} vanishes at the eigenvalues $\pm\lambda_j$ and has poles at $\pm\lambda_j^{-1}$. As $N\to\infty$ these zeros and poles move to the band edge $z=\pm1$ and merge into the essential singularities of $E_\infty$, which does not vanish anywhere in $|z|>1$. The name refers to this condensation of infinitely many solitons at the band edge, by analogy with the rogue wave of infinite order of Bilman, Ling and Miller~\cite{BLM2020}. Two lattice sums follow from \eqref{eq:transmission-identity}. At $z=\infty$, \eqref{eq:A-infinity} gives $e^{-I_1(V)/2}=E_\infty(\infty)=e^{-2\sigma}$, so $I_1(V(t;\sigma))=4\sigma$ for every $t$, which is the first identity in \eqref{eq:mass-identity} and shows that the infinite-order soliton has the full logarithmic mass of the finite ensembles. The coefficient of $z^{-2}$ in $\log\mathcal A$ is $-\sum_n\overline q_nq_{n+1}$ by \eqref{eq:A-excursions}, and in $\log E_\infty$ it is $-4\sigma$, which gives the second identity $\sum_nv_nv_{n+1}=4\sigma$.

\subsection{The tail law}\label{sec:tail}

Theorem~\ref{thm:tight} shows that the tails of $v(\xi)$ have vanishing mass, and we now find how fast they decay. Each finite ensemble decays exponentially, at a rate set by its eigenvalue closest to the band edge, and the limiting field does not have such an eigenvalue. Theorem~\ref{thm:tail} below shows that its tails decay algebraically instead, with $\limsup_{n\to\infty}n^{3/4}|v_n(\xi)|$ finite and positive. So $v(\xi)$ lies in $\ell^2(\Z)$ and not in $\ell^1(\Z)$, which is why Lemma~\ref{lem:jost-ell2} works on $\ell^2$, and Section~\ref{sec:confluence} computes the constant from the similarity profile $Y$. The proof treats \eqref{eq:dP} in the tail as a kicked pendulum with a slowly changing energy.

Fix a compact interval $\xi_-\le\xi\le\xi_+$ of positive rapidities. By Theorem~\ref{thm:tight} there are an integer $k$ and an index $n_0$ such that
\begin{equation}\label{eq:omega-n}
 \omega_n=2\theta_n-\pi-2\pi k
\end{equation}
satisfies $|\omega_n|\le1$ for $n\ge n_0$ on this interval. Put $p_n=nv_n$. Then \eqref{eq:dP} reads
\begin{equation}\label{eq:map}
 p_n-p_{n-1}=-2\xi\sin\omega_n,\qquad \omega_{n+1}-\omega_n=2\arctan(p_n/n).
\end{equation}
{This map has the form of the kicked rotor, or Chirikov standard map, with angle $\omega_n$ and momentum $p_n$, except that the angle advances by $2\arctan(p_n/n)$ in place of a fixed multiple of $p_n$. For small $p_n/n$ it is a discretization of a pendulum along the lattice, with effective kick strength $4\xi/n$ that tends to zero along the orbit.}
Let
\begin{equation}\label{eq:E-plus}
 \mathsf E_n=nv_n^2+2\xi(1-\cos\omega_n).
\end{equation}
Since \eqref{eq:dP} gives $nv_{n-1}=nv_n+v_{n-1}+2\xi\sin\omega_n$,
\begin{equation}\label{eq:HE}
 \mathsf H_n=\mathsf E_n+v_{n-1}v_n+2\xi v_n\sin\omega_n .
\end{equation}
Below, $C$ denotes constants that depend only on $\xi_\pm$. The last two terms in \eqref{eq:HE} are at most $C\mathsf E_n/\sqrt n$, so there is $n_1$ such that for $n\ge n_1$,
\begin{equation}\label{eq:comp}
 \tfrac12\mathsf E_n\le\mathsf H_n\le2\mathsf E_n,\qquad nv_n^2\le2\mathsf H_n,\qquad \xi\omega_n^2\le3\mathsf H_n,\qquad |v_{n-1}v_n|\le C\mathsf H_n/n .
\end{equation}
Also $\mathsf E_n>0$, since $\mathsf E_n=0$ forces $v_n=0$ and $\sin\omega_n=0$, and running \eqref{eq:map} backwards would give $v_1=0$. The bounds \eqref{eq:comp} show that the energy $\mathsf H_n$ controls both the size of $v_n$ and the distance of $2\theta_n$ from $\pi$. The next theorem shows that $\mathsf H_n$ decays like $n^{-1/2}$, and through $nv_n^2\le2\mathsf H_n$ and $\xi\omega_n^2\le3\mathsf H_n$ this gives the decay rates $n^{-3/4}$ for $v_n$ and $n^{-1/4}$ for $\omega_n$.

\begin{theorem}[Tail law]\label{thm:tail}
Let $v_n(\xi)$ and $\theta_n(\xi)$ solve \eqref{eq:focal-ode}, and let $\mathsf H_n=nv_{n-1}v_n+2\xi(1+\cos(2\theta_n))$. For every $\xi>0$ the limit
\begin{equation}\label{eq:J}
 J(\xi)=\lim_{n\to\infty}\sqrt n\,\mathsf H_n(\xi)
\end{equation}
exists and is positive, $|\sqrt n\,\mathsf H_n-J|\le Cn^{-1/2}$ uniformly on compact subsets of $\xi>0$, and
\begin{equation}\label{eq:env}
 \limsup_{n\to\infty}n^{3/4}|v_n(\xi)|=J(\xi)^{1/2},\qquad
 \limsup_{n\to\infty}n^{1/4}\operatorname{dist}\bigl(2\theta_n(\xi)-\pi,\,2\pi\Z\bigr)=\bigl(J(\xi)/\xi\bigr)^{1/2}.
\end{equation}
\end{theorem}

\begin{proof}
By \eqref{eq:map},
\begin{equation}\label{eq:nvirial}
 \omega_{n+1}p_n-\omega_np_{n-1}=2nv_n\arctan v_n-2\xi\omega_n\sin\omega_n .
\end{equation}
Put $\Xi_n=\omega_np_{n-1}$ and $\varsigma(\omega)=2-2\cos\omega-\omega\sin\omega$, so that $0\le\varsigma(\omega)\le\omega^4/12$ and
\[
 2\xi(1-\cos\omega_n)-nv_n^2=\xi\varsigma(\omega_n)-\tfrac12(\Xi_{n+1}-\Xi_n)-nv_n(v_n-\arctan v_n).
\]

Let $J_n=\sqrt n\,\mathsf H_n$ and $\ell_n=\sqrt{n+1}-\sqrt n$. By Lemma~\ref{lem:energy}, $J_{n+1}-J_n=\ell_n\mathsf H_{n+1}-\sqrt n\,v_{n-1}v_n$. Writing $1/\sqrt n=2\ell_n+r_n$ with $0\le r_n\le n^{-3/2}$ and using \eqref{eq:HE},
\[
 J_{n+1}-J_n=\ell_n\bigl(2\xi(1-\cos\omega_n)-nv_n^2-v_{n-1}v_n-2\xi v_n\sin\omega_n\bigr)-\bigl(\ell_n/n+r_n\bigr)nv_{n-1}v_n .
\]
Define $\widetilde J_n=J_n+\tfrac12\ell_{n-1}\Xi_n$. Then
\begin{multline*}
 \widetilde J_{n+1}-\widetilde J_n=\ell_n\bigl(\xi\varsigma(\omega_n)-nv_n(v_n-\arctan v_n)-v_{n-1}v_n-2\xi v_n\sin\omega_n\bigr)\\
 -\bigl(\ell_n/n+r_n\bigr)nv_{n-1}v_n-\tfrac12(\ell_{n-1}-\ell_n)\Xi_n .
\end{multline*}
By \eqref{eq:comp}, $\xi\varsigma(\omega_n)\le C\mathsf H_n^2$, $nv_n^4\le C\mathsf H_n^2/n$, $|v_{n-1}v_n|+2\xi|v_n\sin\omega_n|\le C\mathsf H_n/\sqrt n$, $n|v_{n-1}v_n|\le C\mathsf H_n$ and $|\Xi_n|\le C\sqrt n\,\mathsf H_n$, so
\begin{equation}\label{eq:incr}
 |\widetilde J_{n+1}-\widetilde J_n|\le C\,\frac{J_n+J_n^2}{n^{3/2}},\qquad |\widetilde J_n-J_n|\le C\,\frac{J_n}{\sqrt n}.
\end{equation}

By the second bound in \eqref{eq:incr}, $\tfrac12J_n\le\widetilde J_n\le2J_n$ for large $n$. Since $J_n^2=n\mathsf H_n^2$, we have $J_n^2/n^{3/2}=J_n\mathsf H_n/n$, and since $\mathsf H_n\to0$ uniformly by Theorem~\ref{thm:tight}, for every $\epsilon_0>0$ there is $n_2$ with $\mathsf H_n\le\epsilon_0$ for $n\ge n_2$. The first bound in \eqref{eq:incr} then gives
\[
 \widetilde J_{n+1}\le\widetilde J_n\Bigl(1+\frac{C\epsilon_0}{n}+\frac C{n^{3/2}}\Bigr),\qquad\text{hence}\qquad \widetilde J_n\le Cn^{C\epsilon_0}.
\]
Choosing $\epsilon_0$ with $C\epsilon_0=1/8$ gives $J_n\le Cn^{1/8}$, so the increments in \eqref{eq:incr} are at most $Cn^{1/4}/n^{3/2}=Cn^{-5/4}$. These are summable, so $\widetilde J_n$ converges and in particular is bounded. Then $J_n$ is bounded, the increments are at most $Cn^{-3/2}$, and with $J=\lim\widetilde J_n$,
\[
 |\widetilde J_n-J|\le\sum_{m\ge n}\frac C{m^{3/2}}\le\frac C{\sqrt n},\qquad |J_n-J|\le|J_n-\widetilde J_n|+|\widetilde J_n-J|\le\frac C{\sqrt n}.
\]
For the sign, the bounded $J_n$ give $\widetilde J_{n+1}\ge\widetilde J_n(1-Cn^{-3/2})$ for large $n$, and $\widetilde J_n>0$ because $\mathsf H_n\ge\tfrac12\mathsf E_n>0$. Since $\prod_m(1-Cm^{-3/2})$ converges to a positive number, $J>0$.

By \eqref{eq:HE} and \eqref{eq:comp}, $\sqrt n\,\mathsf E_n=J_n\bigl(1+O(n^{-1/2})\bigr)\to J$, and since $\mathsf E_n=nv_n^2+2\xi(1-\cos\omega_n)$,
\[
 \limsup_{n\to\infty}n^{3/2}v_n^2\le J,\qquad \limsup_{n\to\infty}\sqrt n\,2\xi(1-\cos\omega_n)\le J .
\]
To get equality we find infinitely many $n$ at which the first term accounts for almost all of $\mathsf E_n$, and infinitely many at which the second does.

The angle $\omega_n$ changes sign infinitely often. Suppose $\omega_n>0$ for all $n\ge n_3$, the case $\omega_n<0$ being symmetric. Since $0<\omega_n\le1$, \eqref{eq:map} gives $p_n-p_{n-1}=-2\xi\sin\omega_n<0$, so $p_n$ decreases. If $p_n\ge0$ for all $n\ge n_3$, then $\omega_{n+1}-\omega_n=2\arctan(p_n/n)\ge0$, so $\omega_n$ is nondecreasing and positive, which contradicts $\omega_n\to0$ from Theorem~\ref{thm:tight}. Otherwise $p_n\le-c<0$ for $n$ large, so $\omega_{n+1}-\omega_n\le-2\arctan(c/n)$, and the divergence of $\sum_n1/n$ gives $\omega_n\to-\infty$, which contradicts $\omega_n>0$.

At each $n$ with $\omega_n\omega_{n+1}\le0$, \eqref{eq:map} gives $|\omega_n|\le|\omega_{n+1}-\omega_n|=2|\arctan v_n|\le2|v_n|$, so $2\xi(1-\cos\omega_n)\le\xi\omega_n^2\le4\xi v_n^2$ and
\[
 \mathsf E_n\le(n+4\xi)v_n^2,\qquad n^{3/2}v_n^2\ge\frac{n}{n+4\xi}\sqrt n\,\mathsf E_n .
\]
Along these $n$ the right side tends to $J$, so $\limsup n^{3/2}v_n^2=J$, which is the first limit in \eqref{eq:env}.

Since $\omega_n\to0$ and changes sign infinitely often, its increments $\omega_{n+1}-\omega_n=2\arctan v_n$ take both signs infinitely often, so $v_{n-1}v_n\le0$ for infinitely many $n$. At such $n$, $p_n=nv_n$ and $p_{n-1}=(n-1)v_{n-1}$ have opposite signs, and \eqref{eq:map} gives $|p_n|\le|p_n-p_{n-1}|=2\xi|\sin\omega_n|\le2\xi|\omega_n|$. With $\omega_n^2\le3(1-\cos\omega_n)$ for $|\omega_n|\le1$,
\[
 nv_n^2=\frac{p_n^2}{n}\le\frac{4\xi^2\omega_n^2}{n}\le\frac Cn\,2\xi(1-\cos\omega_n),\qquad \mathsf E_n\le\Bigl(1+\frac Cn\Bigr)2\xi(1-\cos\omega_n).
\]
Taking $n\to\infty$ along this subsequence gives
$\sqrt n\,2\xi(1-\cos\omega_n)\to J$, and hence
$\limsup_{n\to\infty}\sqrt n\,2\xi(1-\cos\omega_n)=J$. Since $2\xi(1-\cos\omega_n)=\xi\omega_n^2\bigl(1+O(\omega_n^2)\bigr)$ and $\operatorname{dist}(2\theta_n-\pi,2\pi\Z)=|\omega_n|$ for $|\omega_n|\le1$, this is the second limit in \eqref{eq:env}.
\end{proof}

The tail constant $J(\xi)$ in \eqref{eq:J}, which sets the envelopes in \eqref{eq:env}, is defined separately at each rapidity. The flow \eqref{eq:focal-ode} in $\xi$ ties these constants together, and the next theorem shows that $J(\xi)$ is a fixed multiple of $\xi^{1/2}$.

\begin{theorem}[Scaling of the tail constant]\label{thm:scaling}
Let $v_n(\xi)$ and $\theta_n(\xi)$ solve \eqref{eq:focal-ode}, let $\mathsf H_n=nv_{n-1}v_n+2\xi(1+\cos(2\theta_n))$, and let $J(\xi)=\lim_{n\to\infty}\sqrt n\,\mathsf H_n(\xi)$. There is a constant $\mathsf k>0$, independent of $\xi$, such that
\begin{equation}\label{eq:kappa}
 J(\xi)=\mathsf k\,\xi^{1/2}\qquad\text{for every }\xi>0 .
\end{equation}
\end{theorem}

\begin{proof}
Fix $0<\xi_-<\xi_+$, let $M_L=\sum_{n\ge L}\log(1+v_n^2)$ be the tail mass, and let $C$ denote constants that depend on $\xi_\pm$. We compare $M_L$ with $\mathsf H_L$ and follow both as functions of $\xi$. By \eqref{eq:tail-sums} and \eqref{eq:dP},
\[
 M_L-\mathsf H_L=-\sum_{n\ge L}\Bigl(\frac{v_n(v_{n-1}+2\xi\sin\omega_n)}{n}+v_n^2-\log(1+v_n^2)\Bigr),
\]
and each term is $O(n^{-2})$ by \eqref{eq:comp} and Theorem~\ref{thm:tail}, so $M_L=\mathsf H_L+O(L^{-1})$ uniformly on $[\xi_-,\xi_+]$. By \eqref{eq:tail-sums}, the tail mass changes with $\xi$ through the potential energy at site $L$,
\[
 \xi\,\partial_\xi M_L=2\xi\bigl(1+\cos(2\theta_L)\bigr)=2\xi(1-\cos\omega_L).
\]
To express this potential energy through $\mathsf H_L$, we use \eqref{eq:site} and \eqref{eq:flow-two}, which give $\xi\omega_n'=2p_n+2\xi\sin\omega_n$ and $p_n'=-2p_n\cos\omega_n-2n\sin\omega_n$, and hence
\begin{equation}\label{eq:xivirial}
 \frac{\xi}{2n}\,\partial_\xi(\omega_np_n)=nv_n^2-\xi\omega_n\sin\omega_n+\xi v_n(\sin\omega_n-\omega_n\cos\omega_n).
\end{equation}
Together with \eqref{eq:HE} this gives
\begin{multline*}
 2\xi(1-\cos\omega_L)=\tfrac12\mathsf H_L-\frac{\xi}{4L}\,\partial_\xi(\omega_Lp_L)+\tfrac12\xi\varsigma(\omega_L)\\
 +\tfrac12\xi v_L(\sin\omega_L-\omega_L\cos\omega_L)-\tfrac12\bigl(v_{L-1}v_L+2\xi v_L\sin\omega_L\bigr).
\end{multline*}
We divide by $\xi$ and integrate over $[\xi_-,\xi_+]$. Since $|\omega_Lp_L|\le C$ and the last three terms are $O(L^{-1})$,
\[
 M_L(\xi_+)-M_L(\xi_-)=\frac12\int_{\xi_-}^{\xi_+}\mathsf H_L\,\frac{\dd\xi}{\xi}+O(L^{-1}),
\]
and multiplying by $\sqrt L$ and using $M_L=\mathsf H_L+O(L^{-1})$ gives $J_L(\xi_+)-J_L(\xi_-)=\tfrac12\int_{\xi_-}^{\xi_+}J_L\,\dd\xi/\xi+O(L^{-1/2})$. Letting $L\to\infty$ with Theorem~\ref{thm:tail},
\[
 J(\xi_+)-J(\xi_-)=\frac12\int_{\xi_-}^{\xi_+}J(\xi)\,\frac{\dd\xi}{\xi}\qquad\text{for all }0<\xi_-<\xi_+ ,
\]
so $J'=J/(2\xi)$ on $\xi>0$, and the positive solutions of this equation are $J(\xi)=\mathsf k\,\xi^{1/2}$ with $\mathsf k=J(1)>0$.
\end{proof}

Theorems~\ref{thm:tail} and~\ref{thm:scaling} give
\begin{equation}\label{eq:tail}
 \limsup_{n\to\infty}n^{3/4}|v_n(\sigma)|=\mathsf k^{1/2}\sigma^{1/4}\qquad\text{for every }\sigma>0,
\end{equation}
and the comparison $M_L=\mathsf H_L+O(L^{-1})$ in the proof of Theorem~\ref{thm:scaling} gives the tail mass
\[
 \sum_{|n|\ge L}\log(1+v_n^2)=2\mathsf k\,\sigma^{1/2}L^{-1/2}+O(L^{-1}).
\]
Together these give $\sum_{n\ge L}|v_n|\ge\sum_{n\ge L}v_n^2\big/\sup_{n\ge L}|v_n|\ge cL^{1/4}$, so $v(\sigma)\in\ell^2(\Z)$ and $v(\sigma)\notin\ell^1(\Z)$. The lattice argument determines the exponents, and in Section~\ref{sec:confluence} we determine the constant $\mathsf k$ by matching the tail of $v(\sigma)$ to the far field of the similarity profile $Y$, where the linearization of \eqref{eq:Y} about $Y=\pi/4$ is a Bessel equation in $r=4\sqrt{n\sigma}$.

\section{The continuum rogue-wave limit}\label{sec:confluence}

Synchronized AL solitons focus to the largest peak their mass allows, and as their number grows they condense into the infinite-order soliton. In this section we let $\sigma\to0$. Corollary~\ref{cor:psi} shows that $v_n(\sigma)/\sigma$ converges to $\frac12\Psi(n\sigma/2,0;\mathbf G(1,1))$, the zero-time profile of the rogue wave of infinite order of the focusing NLS equation~\cite{BLM2020}, uniformly along the lattice. Theorem~\ref{thm:spacetime} shows that, under the scaling $T=2\eps^2t$ with $\eps=\sigma/2$, the rescaled AL evolution $\eps^{-1}V_n(t;\sigma)$ converges to the NLS evolution of that profile. This NLS evolution coincides with the rogue wave of infinite order at every time if the rogue wave lies in $C(\R;H^1(\R))$, as Remark~\ref{rem:rwio} explains. Along the way we compute the tail constant $\mathsf k$ in \eqref{eq:kappa} and \eqref{eq:tail} (Theorem~\ref{thm:kappa}).

\subsection{The radial sine-Gordon equation}

To compare every site of the chain with the similarity profile, put $r=4\sqrt z$ and
\begin{equation}\label{eq:omega-def}
 \omega(r)=2Y(z)-\frac\pi2,\qquad \omega_\nu(r)=2Y_\nu(z)-\frac\pi2 .
\end{equation}
Then \eqref{eq:Y} becomes the {ordinary differential equation \eqref{eq:rSG}. After the shift $u=\omega+\pi$ it reads $u''+r^{-1}u'=\sin u$, which is the equation for stationary radially symmetric solutions of the sine-Gordon equation $u_{tt}-\Delta u+\sin u=0$ in two space dimensions, and for this reason we call \eqref{eq:rSG} the radial sine-Gordon equation.}
{The}  site equation \eqref{eq:Ynu} becomes the perturbed radial sine-Gordon equation \eqref{eq:pert},
\begin{align}
 \omega''+\frac1r\,\omega'+\sin\omega&=0, &\omega(0)&=-\frac\pi2, &\omega'(0)&=0, \label{eq:rSG}\\
 \omega_\nu''+\frac1r\,\omega_\nu'+\sin\omega_\nu&=\frac{r^2}{32\nu^2}\sin(2\omega_\nu), &\omega_\nu(0)&=-\frac\pi2, &\omega_\nu'(0)&=0. \label{eq:pert}
\end{align}
The perturbation is the right side of \eqref{eq:pert}. At fixed $\nu$ it grows without bound as $r\to\infty$, but it is small on the range of $r$ that the lattice uses. The lattice angle \eqref{eq:omega-n} at rapidity $\sigma$ is $\omega_n(\sigma)=\omega_\nu(r_\nu)$ with $r_\nu=4\sqrt{\nu\sigma}$, so the lattice uses \eqref{eq:pert} on $0\le r\le r_\nu$, where
\begin{equation}\label{eq:small}
 \frac{r^2}{32\nu^2}\le\frac{r_\nu^2}{32\nu^2}=\frac{\sigma}{2\nu},\qquad \frac{r^4}{\nu^2}\le\frac{r_\nu^4}{\nu^2}=256\,\sigma^2 .
\end{equation}
The second bound in \eqref{eq:small} holds out to the moving endpoint $z=\nu\sigma$, and it makes the estimates below uniform along the lattice.

The far field of the regular solution of \eqref{eq:rSG} is known. Wong and Zhang~\cite{WongZhang2009} consider the solutions of $\omega''+r^{-1}\omega'+\sin\omega=0$ that are regular at the origin, with $\omega'(0)=0$ and $|\omega(0)|<\pi$, a class that contains the solution of \eqref{eq:rSG}, for which $\omega(0)=-\pi/2$. They prove that there is a real constant $\mathfrak b$ such that, as $r\to\infty$,
\begin{equation}\label{eq:WZ}
 \omega(r)=\mathfrak a\,r^{-1/2}\cos\Bigl(r-\frac{\mathfrak a^2}{16}\log r+\mathfrak b\Bigr)+o(r^{-1/2}),\qquad
 \mathfrak a^2=-\frac{16}{\pi}\log\cos\frac{\omega(0)}{2}.
\end{equation}
Since $\omega(0)=-\pi/2$, we have $\mathfrak a^2=8\log2/\pi$, and since $1-\cos\omega=\tfrac12\omega^2+O(\omega^4)$, \eqref{eq:WZ} gives $\limsup_{r\to\infty}r(1-\cos\omega)=\mathfrak a^2/2$. For the derivatives, let $\mathsf e=\tfrac12\omega'^2+1-\cos\omega$. By \eqref{eq:rSG}, $\mathsf e'=-\omega'^2/r$, so
\[
 (r^2\mathsf e)'=2r\mathsf e-r\omega'^2=2r(1-\cos\omega)\le r\omega^2\le C
\]
by \eqref{eq:WZ}. Hence $r^2\mathsf e\le Cr$ and $|\omega'|\le Cr^{-1/2}$. Differentiating \eqref{eq:rSG} bounds the higher derivatives, and $Y'(z)=4\omega'(r)/r$ transfers the bounds to $Y$,
\begin{equation}\label{eq:udecay}
 |\omega^{(j)}(r)|\le C_j(1+r)^{-1/2},\qquad |Y^{(j+1)}(z)|\le C_j(1+z)^{-3/4-j/2},\qquad j\ge0 .
\end{equation}
Near the origin, $\omega(r)=-\pi/2+O(r^2)$, so $\sin(2\omega)=O(r^2)$.

\begin{lemma}[Linear energy estimate]\label{lem:linear}
Let $\omega$ solve \eqref{eq:rSG}, let $\mathfrak a^2=8\log2/\pi$, let $Lg=g''+r^{-1}g'+\cos(\omega)\,g$, and fix $\mu$ with $\mathfrak a^2/4<\mu<3$. There is a constant $C$ such that for every $g\in C^2[1,R]$ and $1\le r\le R$,
\begin{equation}\label{eq:linear}
 r^{1/2}\bigl(|g(r)|+|g'(r)|\bigr)\le Cr^\mu\bigl(|g(1)|+|g'(1)|\bigr)+C\int_1^r\Bigl(\frac rt\Bigr)^{\mu}t^{1/2}\,|Lg(t)|\dd t .
\end{equation}
\end{lemma}

\begin{proof}
Let $\mathsf Q=\tfrac12r(g'^2+g^2)+\tfrac12gg'$, so that $\tfrac12(r-\tfrac12)(g'^2+g^2)\le\mathsf Q\le\tfrac12(r+\tfrac12)(g'^2+g^2)$. A direct computation gives
\[
 \mathsf Q'=\tfrac12(1-\cos\omega)g^2+r(1-\cos\omega)gg'-\frac{gg'}{2r}+\bigl(rg'+\tfrac12g\bigr)Lg .
\]
With $m(r)=r(1-\cos\omega)$ this gives
\[
 |\mathsf Q'|\le\Bigl(\frac{m}{r}+\frac{C}{r^2}\Bigr)\mathsf Q+Cr^{1/2}\mathsf Q^{1/2}|Lg| .
\]
Fix $\mu'$ with $\mathfrak a^2/4<\mu'<\mu$. Since $\limsup m=\mathfrak a^2/2$, there is $r_0$ with $m\le2\mu'$ for $r\ge r_0$, and $\mathsf Q^{1/2}$ satisfies
\[
 \bigl(\mathsf Q^{1/2}\bigr)'\le\Bigl(\frac{\mu'}{r}+\frac{C}{r^2}\Bigr)\mathsf Q^{1/2}+Cr^{1/2}|Lg|,\qquad r\ge r_0 ,
\]
and the same inequality with a larger constant in place of $\mu'$ on $1\le r\le r_0$. Integrating gives \eqref{eq:linear}.
\end{proof}

The weight $(r/t)^\mu$ in \eqref{eq:linear} does not spoil the estimate for the perturbation in \eqref{eq:pert}, because $\mu<3$. By \eqref{eq:udecay}, $|\sin(2\omega(t))|\le C(1+t)^{-1/2}$, so the leading part of the perturbation satisfies $t^2|\sin(2\omega(t))|/(32\nu^2)\le Ct^{3/2}/\nu^2$. For $g$ with $|Lg(t)|\le Ct^{3/2}/\nu^2$ on $1\le t\le r$,
\[
 \int_1^r\Bigl(\frac rt\Bigr)^{\mu}t^{1/2}\,\frac{t^{3/2}}{\nu^2}\dd t=\frac{r^\mu}{\nu^2}\int_1^rt^{2-\mu}\dd t\le\frac{r^3}{(3-\mu)\,\nu^2},
\]
and if also $|g(1)|+|g'(1)|\le C/\nu^2$, then $r^\mu\le r^3$ and \eqref{eq:linear} give $|g|+|g'|\le Cr^{5/2}/\nu^2$. This is the growth rate that the proof of the next theorem propagates.

\begin{theorem}[Confluence]\label{thm:confluence}
Let $\omega$ solve \eqref{eq:rSG}, and for $n\ge1$ and $\nu=n-\tfrac12$ let $\omega_\nu$ solve \eqref{eq:pert}. There are constants $\sigma_*>0$ and $C$ such that for $0<\sigma\le\sigma_*$, every $\nu$ and $0\le r\le4\sqrt{\nu\sigma}$,
\begin{equation}\label{eq:confl}
 |\omega_\nu-\omega|\le\frac{C}{\nu^2}\,r^6(1+r)^{-7/2},\qquad |\omega_\nu'-\omega'|\le\frac{C}{\nu^2}\,r^5(1+r)^{-5/2}.
\end{equation}
\end{theorem}

\begin{proof}
Let $\varrho=\omega_\nu-\omega$. Subtracting \eqref{eq:rSG} from \eqref{eq:pert},
\begin{equation}\label{eq:rho-eq}
 L\varrho=\frac{r^2}{32\nu^2}\sin(2\omega)+\frac{r^2}{32\nu^2}\bigl(\sin(2\omega+2\varrho)-\sin(2\omega)\bigr)-\bigl(\sin(\omega+\varrho)-\sin\omega-\varrho\cos\omega\bigr).
\end{equation}

On the interval $r\le1$, write the equation as $(r\varrho')'=r\bigl((r^2/32\nu^2)\sin(2\omega+2\varrho)-\sin(\omega+\varrho)+\sin\omega\bigr)$. With $|\sin(2\omega)|\le Cr^2$, $\nu\ge\tfrac12$ and $\bar\varrho(r)=\sup_{t\le r}|\varrho(t)|$,
\[
 |\varrho'(r)|\le\frac1r\int_0^rt\Bigl(\frac{t^2}{32\nu^2}\bigl(Ct^2+2\bar\varrho\bigr)+\bar\varrho\Bigr)\dd t\le\frac{C}{\nu^2}r^5+r\bar\varrho(r),
\]
and Gronwall's inequality gives $|\varrho|\le Cr^6/\nu^2$ and $|\varrho'|\le Cr^5/\nu^2$.

On the interval $1\le r\le4\sqrt{\nu\sigma}$, let $K$ be a constant and suppose $|\varrho|+|\varrho'|\le Kr^{5/2}/\nu^2$ on $1\le r\le R$. By \eqref{eq:udecay}, the right side $f$ of \eqref{eq:rho-eq} satisfies
\[
 |f|\le\frac{C_0}{\nu^2}r^{3/2}+\frac{K}{16\nu^4}r^{9/2}+\frac{K^2}{2\nu^4}r^5 .
\]
Lemma~\ref{lem:linear} with $|\varrho(1)|+|\varrho'(1)|\le C/\nu^2$ and $\mu<3$ gives, on the same interval,
\begin{align*}
 |\varrho|+|\varrho'|&\le\frac{r^{5/2}}{\nu^2}\Bigl(C_2+C_3K\frac{r^3}{\nu^2}+C_3K^2\frac{r^{7/2}}{\nu^2}\Bigr)\\
 &\le\frac{r^{5/2}}{\nu^2}\bigl(C_2+256\,C_3(K+K^2)\sigma^2\bigr),
\end{align*}
by \eqref{eq:small}. Take $K=2C_2$ and $\sigma_*$ with $256\,C_3(K+K^2)\sigma_*^2\le C_2/2$. The assumption then holds with $\tfrac34K$ in place of $K$, so by continuity it holds up to $r=4\sqrt{\nu\sigma}$.
\end{proof}

\subsection{The focal profile}

In the variable $z$, with $\eta=Y_\nu-Y=\tfrac12(\omega_\nu-\omega)$ and $\eta'=4(\omega_\nu'-\omega')/r$, and at the site value $z=\nu\sigma$ where $\nu^{-2}=\sigma^2/z^2$, the bounds \eqref{eq:confl} read
\begin{equation}\label{eq:eta}
 |\eta|\le C\sigma^2z(1+z)^{-7/4},\qquad |\eta'|\le C\sigma^2(1+z)^{-5/4}.
\end{equation}
Let $Y_1$ be the first variation of \eqref{eq:Ynu} in $\nu^{-2}$, the solution of
\begin{equation}\label{eq:Y1}
 (zY_1')'+4\sin(2Y)\,Y_1=-z\sin(4Y),\qquad Y_1(0)=Y_1'(0)=0,
\end{equation}
which begins $Y_1=-\tfrac89z^3+O(z^5)$, and put
\begin{equation}\label{eq:F}
 \mathcal F(z)=\frac{Y_1'(z)}{z^2}-\frac{Y''(z)}{4z}-\frac{Y'''(z)}8,\qquad \mathcal F(0)=\frac43 .
\end{equation}

\begin{corollary}[The focal profile]\label{cor:profile}
Let $v_n(\sigma)$ solve \eqref{eq:focal-ode} at $\xi=\sigma$, let $Y$ be the regular solution of \eqref{eq:Y}, and let $e_n=v_n(\sigma)-\sigma Y'(n\sigma)$ for $n\ge0$, extended evenly to $n\in\Z$. There are constants $\sigma_*>0$ and $C$ such that for $0<\sigma\le\sigma_*$ and $n\ge0$,
\begin{equation}\label{eq:profile}
 |e_n|\le C\sigma^3(1+n\sigma)^{-5/4},\qquad |e_{n+1}-e_n|\le C\sigma^4(1+n\sigma)^{-7/4},
\end{equation}
so that
\begin{equation}\label{eq:profile-norms}
 \|e\|_{\ell^2(\Z)}\le C\sigma^{5/2},\qquad \|\nabla e\|_{\ell^2(\Z)}\le C\sigma^{7/2},\qquad(\nabla e)_n=e_{n+1}-e_n .
\end{equation}
Moreover, uniformly on $n\sigma\le2$,
\begin{equation}\label{eq:Fexp}
 \frac{v_n(\sigma)}{\sigma}=Y'(n\sigma)+\sigma^2\mathcal F(n\sigma)+O(\sigma^3).
\end{equation}
\end{corollary}

\begin{proof}
Let $n\ge1$, $\nu=n-\tfrac12$, $z=\nu\sigma$ and $\eps=\sigma/2$, so that $n\sigma=z+\eps$.

\emph{Step 1.} By \eqref{eq:vfromY} and $zY''+Y'=2\cos(2Y)$,
\begin{gather*}
 \frac{v_n(\sigma)}{\sigma}-Y'(z+\eps)=\mathsf A+\mathsf B,\\
 \mathsf A=-\frac{\eps^2Y''(z)}{z+\eps}-\int_0^\eps(\eps-t)Y'''(z+t)\dd t,\qquad
 \mathsf B=\frac{\nu\,\eta'(z)+\cos(2Y+2\eta)-\cos(2Y)}{\nu+\tfrac12}.
\end{gather*}

\emph{Step 2.} By \eqref{eq:udecay} and $Y''(0)=0$, $|\mathsf A|\le C\sigma^2(1+z)^{-7/4}$. By \eqref{eq:eta}, $|\mathsf B|\le C\sigma^2(1+z)^{-5/4}$. With $e_0=\sinh(2\sigma)-2\sigma$, this is the first bound in \eqref{eq:profile}.

\emph{Step 3.} Let $\varpi_n=ne_n=nv_n-z_nY'(z_n)$ with $z_n=n\sigma$. By \eqref{eq:dP} and $(zY')'=2\cos(2Y)$, with $z_n+\eps=(\nu+1)\sigma$,
\begin{multline*}
 \varpi_{n+1}-\varpi_n=2\sigma\bigl(\cos(2Y_{\nu+1}(z_n+\eps))-\cos(2Y(z_n+\eps))\bigr)\\
 +2\Bigl(\sigma\cos(2Y(z_n+\eps))-\int_{z_n}^{z_{n+1}}\cos(2Y)\dd z\Bigr).
\end{multline*}
The first term is at most $4\sigma|\eta|\le C\sigma^3(1+z_n)^{-3/4}$ by \eqref{eq:eta}, and the second is a midpoint-rule error, at most $C\sigma^3(1+z_n)^{-5/4}$ by \eqref{eq:udecay}. Since $(n+1)(e_{n+1}-e_n)=\varpi_{n+1}-\varpi_n-e_n$,
\[
 |e_{n+1}-e_n|\le\frac{C\sigma^3(1+z_n)^{-3/4}}{n+1}\le C\sigma^4(1+z_n)^{-7/4}.
\]

\emph{Step 4.} Let $\eta_2=\eta-Y_1/\nu^2$. Then $(z\eta_2')'+4\sin(2Y)\eta_2=h$ with $|h|\le4\eta^2+4z\nu^{-2}|\eta|\le Cz^4/\nu^4$ on $0\le z\le2$, so $|\eta_2'|\le Cz^4/\nu^4=C\sigma^4$ at $z=\nu\sigma$. The series of $Y_1$ and $Y''=-\tfrac{32}3z+O(z^3)$ show that $Y_1'(z)/z-Y''(z)/4$ is $O(z^3)$, so replacing $z+\eps$ by $z$ in its denominator costs $O(\sigma^3)$, and
\[
 \mathsf A+\mathsf B=\sigma^2\Bigl(\frac{Y_1'(z)}{z^2}-\frac{Y''(z)}{4z}-\frac{Y'''(z)}{8}\Bigr)+O(\sigma^3)=\sigma^2\mathcal F(z)+O(\sigma^3).
\]
The function $\mathcal F$ is even and analytic at the origin, so $\mathcal F(z)=\mathcal F(n\sigma)+O(\sigma)$, which is \eqref{eq:Fexp}. Hence $e_{n+1}-e_n=\sigma^3\bigl(\mathcal F(z_{n+1})-\mathcal F(z_n)\bigr)+O(\sigma^4)$, which is $O(\sigma^4)$. The value $\mathcal F(0)=-Y'''(0)/8=4/3$ agrees with $e_0=\tfrac43\sigma^3+O(\sigma^5)$. Summing the squares of \eqref{eq:profile} over the mesh $z_n=n\sigma$ gives \eqref{eq:profile-norms}.
\end{proof}

With Proposition~\ref{prop:psi}, the first bound in \eqref{eq:profile} is the global form of the Painlev\'e-III double scaling.

\begin{corollary}[Painlev\'e-III double scaling]\label{cor:psi}
Let $v_n(\sigma)$ solve \eqref{eq:focal-ode} at $\xi=\sigma$. There are constants $\sigma_*>0$ and $C$ such that for $0<\sigma\le\sigma_*$,
\begin{equation}\label{eq:psi-limit}
 \sup_{n\ge0}\,(1+n\sigma)^{5/4}
 \left|
 v_n(\sigma)-\frac{\sigma}{2}
 \Psi\left(\frac{n\sigma}{2},0;\mathbf G(1,1)\right)
 \right|
 \le C\sigma^3.
\end{equation}
\end{corollary}

\subsection{The tail constant}

\begin{theorem}[Tail constant]\label{thm:kappa}
Let $v_n(\sigma)$ and $\theta_n(\sigma)$ solve \eqref{eq:focal-ode} at $\xi=\sigma$, and let $\mathsf H_n=nv_{n-1}v_n+2\sigma(1+\cos(2\theta_n))$. For every $\sigma>0$,
\begin{equation}\label{eq:value}
 \lim_{n\to\infty}\sqrt n\,\mathsf H_n(\sigma)=\frac{2\log2}{\pi}\,\sigma^{1/2},\qquad
 \limsup_{n\to\infty}n^{3/4}|v_n(\sigma)|=\Bigl(\frac{2\log2}{\pi}\Bigr)^{1/2}\sigma^{1/4}.
\end{equation}
\end{theorem}

\begin{proof}
Let $\sigma_*$ and $C$ be the constants of Theorem~\ref{thm:confluence}, fix $0<\sigma\le\sigma_*$, and for $n\ge1$ put $\nu=n-\tfrac12$ and $r_\nu=4\sqrt{\nu\sigma}$. We compute the second limit in \eqref{eq:env} at this $\sigma$ and read off $\mathsf k$.

By Lemma~\ref{lem:scaling} and \eqref{eq:omega-def}, $\omega_\nu(r)=2\theta_n\bigl(r^2/(16\nu)\bigr)-\pi$, and $r_\nu^2/(16\nu)=\sigma$, so $\omega_\nu(r_\nu)=2\theta_n(\sigma)-\pi$. For $r\ge1$ we have $r^6(1+r)^{-7/2}\le r^{5/2}$, so once $r_\nu\ge1$, Theorem~\ref{thm:confluence} at $r=r_\nu$ gives
\begin{equation}\label{eq:sample-error}
 \bigl|2\theta_n(\sigma)-\pi-\omega(r_\nu)\bigr|\le\frac{C}{\nu^2}\,r_\nu^{5/2}=32C\sigma^{5/4}\nu^{-3/4}.
\end{equation}
By \eqref{eq:WZ}, $\omega(r_\nu)\to0$, so $2\theta_n(\sigma)-\pi\to0$ and $\operatorname{dist}(2\theta_n(\sigma)-\pi,2\pi\Z)=|2\theta_n(\sigma)-\pi|$ for large $n$. Multiplying \eqref{eq:sample-error} by $n^{1/4}$, the right side becomes $32C\sigma^{5/4}n^{1/4}\nu^{-3/4}$, which tends to zero. Since $\nu^{1/4}=r_\nu^{1/2}/(2\sigma^{1/4})$ and $n^{1/4}/\nu^{1/4}\to1$,
\[
 \limsup_{n\to\infty}n^{1/4}\operatorname{dist}\bigl(2\theta_n(\sigma)-\pi,2\pi\Z\bigr)=\frac{1}{2\sigma^{1/4}}\,\limsup_{\nu\to\infty}r_\nu^{1/2}\,|\omega(r_\nu)| .
\]

Put $\varphi(r)=r-(\mathfrak a^2/16)\log r+\mathfrak b$, so that \eqref{eq:WZ} reads $r^{1/2}\omega(r)=\mathfrak a\cos\varphi(r)+o(1)$. This gives $\limsup_\nu r_\nu^{1/2}|\omega(r_\nu)|\le\mathfrak a$. For the reverse inequality, note that $\varphi'(r)=1-\mathfrak a^2/(16r)$ lies between $0$ and $1$ for $r>\mathfrak a^2/16$ and that $\varphi(r)\to\infty$. For each large integer $m$ there is therefore a point $\rho_m$ with $\varphi(\rho_m)=m\pi$, and $\rho_m\to\infty$. The samples are spaced by
\[
 r_{\nu+1}-r_\nu=4\sqrt\sigma\bigl(\sqrt{\nu+1}-\sqrt\nu\bigr)\le\frac{2\sqrt\sigma}{\sqrt\nu},
\]
so there is a sample $r_{\nu_m}$ with $|r_{\nu_m}-\rho_m|\le2\sqrt\sigma\,\nu_m^{-1/2}$, and $\nu_m\to\infty$. Since $0<\varphi'\le1$, $x_m=\varphi(r_{\nu_m})-m\pi$ satisfies $|x_m|\le2\sqrt\sigma\,\nu_m^{-1/2}$, and
\[
 |\cos\varphi(r_{\nu_m})|=|\cos x_m|\ge1-\tfrac12x_m^2\ge1-\frac{2\sigma}{\nu_m}.
\]
Hence $r_{\nu_m}^{1/2}|\omega(r_{\nu_m})|\to\mathfrak a$, and
\[
 \limsup_{n\to\infty}n^{1/4}\operatorname{dist}\bigl(2\theta_n(\sigma)-\pi,2\pi\Z\bigr)=\frac{\mathfrak a}{2\sigma^{1/4}} .
\]

The second limit in \eqref{eq:env} equals $(J(\sigma)/\sigma)^{1/2}$, so $J(\sigma)/\sigma=\mathfrak a^2/(4\sigma^{1/2})$ and $J(\sigma)=(\mathfrak a^2/4)\,\sigma^{1/2}$. Comparing with \eqref{eq:kappa} at $\xi=\sigma$ gives $\mathsf k=\mathfrak a^2/4=2\log2/\pi$. Theorem~\ref{thm:scaling} now gives $J(\sigma)=(2\log2/\pi)\,\sigma^{1/2}$ for every $\sigma>0$, which is the first limit in \eqref{eq:value}, and the first limit in \eqref{eq:env} gives $\limsup_n n^{3/4}|v_n(\sigma)|=J(\sigma)^{1/2}$, which is the second.
\end{proof}

\begin{remark}[The constant is nonlinear at every rapidity]\label{rem:PII}
The linearization of \eqref{eq:map} is $n\omega_{n+1}-(2n-1-4\xi)\omega_n+(n-1)\omega_{n-1}=0$, which the Laguerre polynomials solve, $\omega_n=\omega_1L_{n-1}(4\xi)$ with $\omega_1=-2\arctan(e^{-2\xi})$. Fej\'er's formula \cite[Theorem~8.22.1]{Szego1975} then predicts $\mathsf k=(2/\pi)\bigl(e^{2\xi}\arctan(e^{-2\xi})\bigr)^2$, which tends to $2/\pi$ at large rapidity. The true value is smaller by the factor $\log2$ even at $\sigma=40$, where $\max_n|\omega_n|=0.21$. Near the turning point $n\approx\xi$ of the recursion the Airy scaling $\omega\sim\xi^{-1/3}$ balances the cubic term, so the transition is governed formally by the second Painlev\'e equation with data proportional to the Airy function. For the solutions of $p''=xp-2p^3$ that behave like $k\,\mathrm{Ai}(x)$ as $x\to+\infty$, which form the purely imaginary Ablowitz--Segur family of $q''=xq+2q^3$, the connection formula gives the squared amplitude $\pi^{-1}\log(1+k^2)$ as $x\to-\infty$, against the linear value $k^2/\pi$~\cite[Eq.~(61)]{BBDI2009}, and at $k=1$ it reproduces the factor $\log2$. At the level of these formal arguments, the Painlev\'e-III connection formula behind Theorem~\ref{thm:kappa} at small rapidity and the Painlev\'e-II connection formula at large rapidity give the same constant $2\log2/\pi$, which Theorem~\ref{thm:scaling} shows is independent of the rapidity. We do not pursue a rigorous study of the large-rapidity transition here.
\end{remark}

\subsection{The {continuum} space-time limit}\label{sec:spacetime}

Corollary~\ref{cor:psi} identifies the focal slice $v(\sigma)$ with the zero-time profile of the rogue wave of infinite order. This subsection shows that the AL evolution of $v(\sigma)$ follows the NLS evolution of that profile. Put $\eps=\sigma/2$. Inserting $q_n(t)=\eps\Psi(\eps n,2\eps^2t)$ into \eqref{eq:AL} and expanding the shifts gives
\begin{equation}\label{eq:AL-residual}
 i\dot q_n+(1+|q_n|^2)(q_{n+1}+q_{n-1})-2q_n=\eps^5\Bigl(\tfrac1{12}\Psi_{XXXX}+|\Psi|^2\Psi_{XX}\Bigr)+O(\eps^7)
\end{equation}
whenever $\Psi$ solves \eqref{eq:BM-NLS}, so the scaled rogue wave solves the lattice equation up to a residual two orders smaller than the hopping term. {The second term of the residual comes from the factor $1+|q_n|^2$ that multiplies the hopping in \eqref{eq:AL}, which is the intensity-dependent dispersion of the AL system.} The time intervals of interest have length of order $\eps^{-2}$ in lattice units, and the hopping term in \eqref{eq:AL} has Lipschitz constant of order one in every translation-invariant norm, so the Gronwall argument of Corollary~\ref{cor:focal-evolution} does not reach them. The linear part of \eqref{eq:AL} generates a unitary group on $\ell^2(\Z)$, however, and the cubic part has Lipschitz constant of order $\eps^2$ on fields of amplitude $\eps$, so an energy estimate over a time of order $\eps^{-2}$ costs a bounded factor and preserves the order of the initial error. Corollary~\ref{cor:profile} gives that error in $\ell^2$ together with its first difference, which is what the estimate needs.

By \eqref{eq:udecay}, the function $2Y'(2X)$ lies in $H^k(\R)$ for every $k$. The focusing cubic equation \eqref{eq:BM-NLS} is globally well posed in $H^1(\R)$ with persistence of higher regularity \cite{Cazenave2003}, so it has a unique solution in $C(\R;H^5(\R))$ with this initial value.

\begin{theorem}[Space-time double scaling]\label{thm:spacetime}
Let $Y$ be the regular solution of \eqref{eq:Y}, let $\Psi\in C(\R;H^5(\R))$ solve \eqref{eq:BM-NLS} with $\Psi(X,0)=2Y'(2X)$, let $v_n(\sigma)$ solve \eqref{eq:focal-ode} at $\xi=\sigma$ and be extended evenly, and let $V(t;\sigma)$ solve \eqref{eq:AL} with $V_n(0;\sigma)=v_n(\sigma)$. For every $T_0>0$ there are constants $C$ and $\sigma_{**}>0$ such that for $0<\sigma\le\sigma_{**}$ and $\eps=\sigma/2$,
\begin{equation}\label{eq:spacetime}
 \sup_{n\in\Z,\ |T|\le T_0}\Bigl|\eps^{-1}V_n\bigl(T/(2\eps^2);\sigma\bigr)-\Psi(n\eps,T)\Bigr|\le C\sigma^2 .
\end{equation}
\end{theorem}

\begin{proof}
Fix $T_0>0$ and let $M=\max_{|T|\le T_0}\|\Psi(\cdot,T)\|_{H^5(\R)}$, which is finite because $\Psi\in C(\R;H^5(\R))$. In this proof $\|\cdot\|$ is the norm of $\ell^2(\Z)$, $(\nabla w)_n=w_{n+1}-w_n$, and $C$ denotes constants determined by $T_0$ and $M$. Put $t_0=T_0/(2\eps^2)$ and
\[
 \Psi^\eps_n(t)=\eps\Psi(n\eps,2\eps^2t),\qquad w(t)=V(t;\sigma)-\Psi^\eps(t),\qquad |t|\le t_0 .
\]
At $t=T/(2\eps^2)$ we have $\eps^{-1}w_n(t)=\eps^{-1}V_n\bigl(T/(2\eps^2);\sigma\bigr)-\Psi(n\eps,T)$, so \eqref{eq:spacetime} is the bound $\|w(t)\|_{\ell^\infty}\le C\eps^3$ for $|t|\le t_0$. We prove it for $0\le t\le t_0$, and the same argument runs backward in time.

Since $\Psi(X,0)=2Y'(2X)$, we have $\Psi^\eps_n(0)=2\eps Y'(2n\eps)=\sigma Y'(n\sigma)$, so $w(0)$ is the sequence $e$ of Corollary~\ref{cor:profile}, and \eqref{eq:profile-norms} gives
\begin{equation}\label{eq:w0}
 \|w(0)\|\le C\eps^{5/2},\qquad \|\nabla w(0)\|\le C\eps^{7/2}.
\end{equation}

For a smooth function $f$ and $h>0$, Taylor's formula with integral remainder gives
\begin{equation}\label{eq:taylor-shift}
 \begin{aligned}
 f(X+h)+f(X-h)-2f(X)&=h^2\int_{-1}^1(1-|s|)\,f''(X+sh)\dd s\\
 &=h^2f''(X)+\frac{h^4}{6}\int_{-1}^1(1-|s|)^3f''''(X+sh)\dd s .
 \end{aligned}
\end{equation}
Let $R_n=i\dot\Psi^\eps_n+(1+|\Psi^\eps_n|^2)(\Psi^\eps_{n+1}+\Psi^\eps_{n-1})-2\Psi^\eps_n$ be the residual of $\Psi^\eps$ in \eqref{eq:AL}. We apply \eqref{eq:taylor-shift} with $h=\eps$ at $X=n\eps$ and $T=2\eps^2t$, using the second form for the hopping term and the first form inside the cubic term. The terms of order $\eps^3$ add up to $2\eps^3$ times the left side of \eqref{eq:BM-NLS}, which vanishes, and what remains is
\[
 R_n=\frac{\eps^5}{6}\int_{-1}^1(1-|s|)^3\,\Psi_{XXXX}(n\eps+s\eps,T)\dd s+\eps^5|\Psi(n\eps,T)|^2\int_{-1}^1(1-|s|)\,\Psi_{XX}(n\eps+s\eps,T)\dd s .
\]
For $f\in L^2(\R)$ and a bounded weight $k$ on $[-1,1]$, the Cauchy--Schwarz inequality gives
\[
 \Bigl|\int_{-1}^1k(s)f(n\eps+s\eps)\dd s\Bigr|^2\le\frac{\|k\|_{L^2}^2}{\eps}\int_{(n-1)\eps}^{(n+1)\eps}|f(X)|^2\dd X,
\]
and every $X$ lies in two of the intervals $[(n-1)\eps,(n+1)\eps]$, so summing over $n$ gives at most $2\eps^{-1}\|k\|_{L^2}^2\|f\|_{L^2}^2$. With $\|\Psi\|_{L^\infty}\le C\|\Psi\|_{H^1}$ this gives $\|R\|\le C\eps^{9/2}$. In $R_{n+1}-R_n$ each integrand is differenced in $X$ by $f(X+\eps)-f(X)=\eps\int_0^1f'(X+\tau\eps)\dd\tau$, which costs one factor $\eps$ and one derivative of $\Psi$, and the same argument gives $\|\nabla R\|\le C\eps^{11/2}$. This is where $\Psi\in H^5$ enters.

Subtracting the equation for $\Psi^\eps$ from \eqref{eq:AL} for $V$,
\[
 i\dot w_n+w_{n+1}+w_{n-1}-2w_n+\mathcal C_n=-R_n,\qquad
 \mathcal C_n=|V_n|^2(V_{n+1}+V_{n-1})-|\Psi^\eps_n|^2(\Psi^\eps_{n+1}+\Psi^\eps_{n-1}).
\]
Since $H^5(\R)\subset C^1(\R)$, $\|\Psi^\eps\|_{\ell^\infty}\le C\eps$ and $\|\nabla\Psi^\eps\|_{\ell^\infty}\le\eps^2\|\Psi_X\|_{L^\infty}\le C\eps^2$. Suppose that $\|w(s)\|_{\ell^\infty}\le\eps$ for $0\le s\le t$, so that $\|V\|_{\ell^\infty}\le C\eps$ there. Writing $V=\Psi^\eps+w$, every term of $\mathcal C_n$ has a factor $w_m$ with $|m-n|\le1$ and two more factors bounded by $C\eps$, so $\|\mathcal C\|\le C\eps^2\|w\|$. The product rule $\nabla(fg)_n=(\nabla f)_ng_{n+1}+f_n(\nabla g)_n$ puts the difference on one factor of each term. On the factor of $w$ it gives a term bounded by $C\eps^2|(\nabla w)_m|$. On a factor of $V$ or $\Psi^\eps$ it gives a term bounded by $C\eps\bigl(C\eps^2+|(\nabla w)_m|\bigr)|w_{m'}|$, and $|w_{m'}|\le\eps$ bounds the part with $\nabla w$ by $C\eps^2|(\nabla w)_m|$. Summing over the terms,
\[
 \|\mathcal C\|\le C\eps^2\|w\|,\qquad \|\nabla\mathcal C\|\le C\eps^2\|\nabla w\|+C\eps^3\|w\| .
\]

The operator $(\Delta w)_n=w_{n+1}+w_{n-1}-2w_n$ is self-adjoint on $\ell^2(\Z)$ and commutes with $\nabla$, so $\operatorname{Re}\langle w,i\Delta w\rangle=0$ and $\operatorname{Re}\langle\nabla w,i\Delta\nabla w\rangle=0$. Since $\dot w=i(\Delta w+\mathcal C+R)$,
\[
 \frac{d}{dt}\|w\|\le\|\mathcal C\|+\|R\|,\qquad \frac{d}{dt}\|\nabla w\|\le\|\nabla\mathcal C\|+\|\nabla R\| .
\]
The bounds on $R$ and $\mathcal C$ then give, for $\mathcal N=\eps\|w\|+\|\nabla w\|$,
\[
 \frac{d\mathcal N}{dt}\le\eps\bigl(C\eps^2\|w\|+C\eps^{9/2}\bigr)+C\eps^2\|\nabla w\|+C\eps^3\|w\|+C\eps^{11/2}\le C\eps^2\mathcal N+C\eps^{11/2}.
\]
By \eqref{eq:w0}, $\mathcal N(0)\le C\eps^{7/2}$, and Gronwall's inequality on $0\le t\le t_0=T_0/(2\eps^2)$ gives
\[
 \mathcal N(t)\le e^{C\eps^2t}\bigl(\mathcal N(0)+C\eps^{11/2}t\bigr)\le e^{CT_0}\bigl(\mathcal N(0)+CT_0\eps^{7/2}\bigr)\le C_1\eps^{7/2},
\]
so $\|w\|\le C_1\eps^{5/2}$ and $\|\nabla w\|\le C_1\eps^{7/2}$.

Since $w\in\ell^2(\Z)$, for every $n$
\[
 |w_n|^2=-\sum_{m\ge n}\bigl(|w_{m+1}|^2-|w_m|^2\bigr)\le\sum_{m\ge n}|w_{m+1}-w_m|\bigl(|w_{m+1}|+|w_m|\bigr)\le2\|\nabla w\|\,\|w\| ,
\]
which gives the discrete Agmon inequality
(see~\cite{ILZ2015} for the sharp constant).
Hence $\|w\|_{\ell^\infty}\le
(2C_1^2\eps^6)^{1/2}=C_2\eps^3$.

Choose $\sigma_{**}\le\sigma_*$ so small that $C_2\eps^3\le\eps/2$ for $\eps\le\sigma_{**}/2$. By \eqref{eq:w0} and the Agmon inequality, $\|w(0)\|_{\ell^\infty}\le C_2\eps^3\le\eps/2$. Let $t_1$ be the largest time in $[0,t_0]$ with $\|w(s)\|_{\ell^\infty}\le\eps$ for $0\le s\le t_1$. It is positive because $w$ is continuous in $t$ with values in $\ell^2(\Z)\subset\ell^\infty(\Z)$. On $[0,t_1]$ the estimates above hold and give $\|w\|_{\ell^\infty}\le\eps/2$, so continuity forces $t_1=t_0$. Therefore $\|w(t)\|_{\ell^\infty}\le C_2\eps^3$ for $0\le t\le t_0$, and at $t=T/(2\eps^2)$,
\[
 \Bigl|\eps^{-1}V_n\bigl(T/(2\eps^2);\sigma\bigr)-\Psi(n\eps,T)\Bigr|=\eps^{-1}|w_n(t)|\le C_2\eps^2=\tfrac14C_2\sigma^2,
\]
which is \eqref{eq:spacetime}.
\end{proof}

\begin{figure}[!b]
\centering
\includegraphics[width=\linewidth]{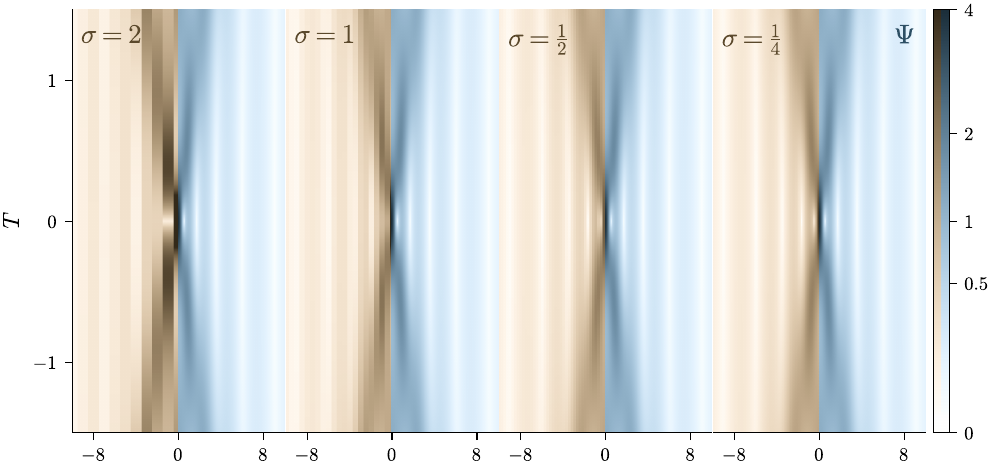}
\caption{Moduli in the $(X,T)$ plane for $\sigma=2,1,\frac12,\frac14$, with $\eps=\sigma/2$. On $X<0$ (warm) is $\eps^{-1}|V_n(T/2\eps^2;\sigma)|$ at $X=n\eps$, where $V$ solves the AL system \eqref{eq:AL} with initial data $v_n(\sigma)$ given by the Painlev\'e-III B\"acklund recurrence \eqref{eq:dP}. On $X\ge0$ (cool) is $|\Psi(X,T)|$, where $\Psi$ solves the focusing NLS equation \eqref{eq:BM-NLS} with initial data $2Y'(2X)$ given by the Painlev\'e-III similarity equation \eqref{eq:Y}. Theorem~\ref{thm:spacetime} states that the two agree as $\sigma\to0$. The color scale ends at $\Psi(0,0)=4$.}
\label{fig:spacetime}
\end{figure}

\begin{remark}[The rogue wave of infinite order]\label{rem:rwio}
By Proposition~\ref{prop:psi}, the function $\Psi$ of Theorem~\ref{thm:spacetime} has the initial value $\Psi(X,0;\mathbf G(1,1))$. It equals the rogue wave of infinite order $\Psi(X,T;\mathbf G(1,1))$ at every $T$ as soon as that solution lies in a class in which the Cauchy problem for \eqref{eq:BM-NLS} is unique, for example $C(\R;H^1(\R))$. Bilman and Miller prove that the general rogue waves of infinite order lie in $L^2(\R)$ at each time \cite{BM2025}.
\end{remark}

Figure~\ref{fig:spacetime} compares the two sides of \eqref{eq:spacetime} for $\sigma=2,1,\tfrac12,\tfrac14$. In each panel the lattice field fills $X<0$ and $|\Psi|$ fills $X\ge0$, and by Theorem~\ref{thm:spacetime} the two halves differ by $O(\sigma^2)$ on $|T|\le T_0$.

\section{Discussion}\label{sec:discussion}

The synchronized finite ensemble and its {infinite-order limit, in which the eigenvalues condense at the band edge,}
describe two levels of the same focusing mechanism. At finite order, an arithmetic progression of scattering frequencies aligns every phase, and the ensemble focuses at $\tf$ with height $\sinh(2\sum_j\alpha_j)$, the largest height that a reflectionless field of the same mass can reach. At infinite order, the poles condense at $z=\pm1$, and the many-weak-soliton limit produces the field $v(\sigma)$, a point on a Painlev\'e-III B\"acklund orbit with Jost coefficient $E_\infty$, mass $4\sigma$ and an $n^{-3/4}$ tail with the explicit constant $(2\log2/\pi)^{1/2}\sigma^{1/4}$. Its AL evolution is the solution $V(t;\sigma)$ of Definition~\ref{def:infinite-order}. The $D_6\to D_8$ confluence of the orbit then gives the focal profile of the rogue wave of infinite order of the focusing NLS equation, with a rate that is uniform along the lattice. Under the scaling of Theorem~\ref{thm:spacetime}, the AL evolution of $v(\sigma)$ converges to the NLS evolution of that profile at the same rate.

Our construction of $V(t;\sigma)$ passes through finite ensembles and the Darboux recursion. In the limit the eigenvalues disappear, and what remains of them is the pair of essential singularities of $E_\infty$ at the band edges together with the alignment of the norming constants (Remark~\ref{rem:band-edge}). This suggests characterizing $V(t;\sigma)$ directly by a Riemann--Hilbert problem with jumps on small circles about $z=\pm1$, in the spirit of the problem of Bilman, Ling and Miller for the rogue wave of infinite order~\cite{BLM2020} and of the Riemann--Hilbert problems of Liu, Shen and Geng for AL eigenvalues of high multiplicity~\cite{LSG2024}. Such a problem would let the norming constants vary, and the synchronized choice would become one member of a family of solutions with the same $E_\infty$, as in the family of rogue waves of infinite order of Bilman and Miller~\cite{BM2025}. It would also pose a question of direct scattering. The field $v(\sigma)$ lies in $\ell^2(\Z)\setminus\ell^1(\Z)$, outside the classical theory of~\cite{APT2004}, and it is natural to ask whether every reflectionless field in $\ell^2(\Z)$ with Jost coefficient $E_\infty$ belongs to that family. {A second route to the same object would start on a nonzero background. Gaillard constructed the higher-order Peregrine breathers of NLS explicitly~\cite{Gaillard2015}, Bilman, Ling and Miller obtained the rogue wave of infinite order as their large-order limit near the peak~\cite{BLM2020}, and Ohta and Yang constructed AL rogue waves of every order on a background~\cite{OY2014}. Whether the large-order limit of the AL rogue waves of Ohta and Yang, rescaled near their peak, gives $V(t;\sigma)$ is an open question.}

A Riemann--Hilbert formulation would also open the regimes of large rapidity and large time to the nonlinear steepest descent method of Deift and Zhou~\cite{DZ1993}. Remark~\ref{rem:PII} describes the focal profile at large $\sigma$ formally. Below the turning point $n\approx\sigma$ the linearization predicts Laguerre polynomials, near it the second Painlev\'e equation with Airy data should govern the transition through the Riemann--Hilbert problem of Flaschka and Newell~\cite{FN1980}, and beyond it the profile should oscillate inside the envelope of Theorem~\ref{thm:tail}. The connection formula for the purely imaginary Ablowitz--Segur solutions of the second Painlev\'e equation~\cite{BBDI2009} suggests that this analysis would recover the constant $2\log2/\pi$ of Theorem~\ref{thm:kappa} from the side of large rapidity. At large times the group velocity of \eqref{eq:AL} is at most $2$, so the regions $|n|<2t$ and $|n|>2t$ call for separate analyses, and for small $\sigma$ we expect the core of $V(t;\sigma)$ to follow the rogue wave of infinite order into its own long-time regime. Theorem~\ref{thm:spacetime} identifies its limit with that rogue wave at every time once the rogue wave is known to lie in $C(\R;H^1(\R))$ (Remark~\ref{rem:rwio}), and this regularity is also open.

A different limit keeps the amplitude $a$ fixed as $N$ grows. The spectrum then fills a nontrivial interval, and the focal height grows exponentially with $N$. This regime is close to the dense AL soliton gas of Chen, Fan, Wang, Yang and Zhang~\cite{ChenGas2026} and to the maximal-amplitude NLS soliton ensembles with random amplitudes~\cite{GGJMMY2025} or random eigenvalues~\cite{GMM2026}, and Corollary~\ref{cor:peak} bounds the peak of every finite ensemble with real eigenvalues $\lambda_j=e^{\alpha_j}>1$ by $\sinh(2\sum_j\alpha_j)$, for every choice of norming constants.

Two more problems concern physical initial data. The first is inverse design, which asks for slowly varying lattice profiles whose exact spectrum is the synchronized ladder. Appendix~\ref{app:modulation} identifies such a profile at leading semiclassical order, and an error theory for the direct scattering of its samples is still needed. The second is a modulation theory that reaches the focus. Proposition~\ref{prop:no-homothety} excludes collapse with a fixed shape in the genus-zero AL system, and a collapse with changing shape may still exist. A natural setting for it is a continuum model of the lattice that keeps the full AL dispersion relation, in the spirit of Sprenger, Hoefer and Ilan~\cite{SHI2024}.

Finally, the Salerno model~\cite{Salerno1992} interpolates between the AL system and the discrete NLS equation, and its parameter breaks the integrability of \eqref{eq:AL}. Under this deformation the AL spectrum of the evolving ensemble changes in time, and its discrete eigenvalues drift and can collide. Following these collisions, and the limit of the deformed ensembles as $N\to\infty$, would show which parts of the focusing mechanism of this paper persist away from integrability, and whether a
nonintegrable lattice analog of the rogue wave of infinite order persists with them.
Such studies in a diverse array of models stemming from the AL are currently in progress
and will be reported in future publications.

\section*{Acknowledgements}
JA acknowledges several discussions with Peter Miller that helped us understand Talanov focusing, including why the Ablowitz--Ladik modulation equations do not admit a collapse of Talanov type.
The U.S. National Science Foundation supported this work under award PHY-2316622 (JA). JA and PGK acknowledge the Society for Industrial and Applied Mathematics postdoctoral support program established by Martin Golubitsky and Barbara Keyfitz.
This material is partially based upon work supported by the U.S. National Science Foundation under the award PHY-2408988 (PGK). This research was partly conducted while P.G.K. was
visiting the Okinawa Institute of Science and
Technology (OIST) through the Theoretical Sciences Visiting Program (TSVP)
and the Sydney Mathematical Research Institute (SMRI) under an SMRI Visiting
Fellowship.
This work was also supported by the Simons Foundation
[SFI-MPS-SFM-00011048, P.G.K.].

\appendix

\section{The modulation obstruction}\label{app:modulation}

Talanov obtained the focusing time in the continuum by solving the dispersionless NLS equations for a parabolic initial density. To carry out the analogous calculation on the lattice, we first need an initial amplitude whose lattice Bohr--Sommerfeld levels agree with the synchronized ladder in Definition~\ref{def:ladder}. We construct such a profile and use the AL modulation equations to determine whether it admits a collapse of Talanov type.

\subsection*{The genus-zero system}

Hays, Levermore and Miller~\cite[Eq.~(15) and erratum]{HLM1994} derived the modulation equations for slowly varying plane waves of lattice systems of the form $i\dot q_n+f(|q_n|^2)(q_{n+1}+q_{n-1})+F(|q_n|^2)q_n=0$. Their formulation applies to the focusing AL system with $f(\rho)=1+\rho$ and $F(\rho)=-2$. Miller, Ercolani, Krichever and Levermore~\cite{MillerErcolaniKricheverLevermore1995} subsequently developed the finite-genus theory; see also~\cite{MEL1996,Vereshchagin2010}.

Let $A$ and $S$ denote the slow amplitude and phase functions, respectively, and write
\begin{equation}\label{eq:geo-optics}
 q_n(t)=A(X,T)e^{iS(X,T)/\hbar},
 \qquad
 X=\hbar n,
 \qquad
 T=\hbar t,
 \qquad
 \kappa=S_X,
 \qquad
 \rho=A^2 .
\end{equation}
The density $\rho$ and local wavenumber $\kappa$ then satisfy the genus-zero AL equations
\begin{align}\label{eq:modulation}
 \kappa_T-\partial_X\bigl(2(1+\rho)\cos\kappa\bigr)&=0,\\
 \rho_T+2(1+\rho)\sin\kappa\,\rho_X
 +2(1+\rho)\rho\cos\kappa\,\kappa_X&=0,\notag
\end{align}
with characteristic speeds
\begin{equation}\label{eq:speeds}
 c_\pm=2(1+\rho)\sin\kappa
 \pm2i\sqrt{\rho(1+\rho)}\cos\kappa .
\end{equation}
The characteristic speeds are nonreal for $\rho>0$ and $\cos\kappa\ne0$, so the system is elliptic in this region. To write the equations in Hamiltonian form, introduce the logarithmic density $w=\log(1+\rho)$ and divide the second equation of \eqref{eq:modulation} by $1+\rho$. With the Hamiltonian density
\begin{equation}\label{eq:mod-hamiltonian}
 \mathcal U(w,\kappa)=-2(e^w-1)\cos\kappa
\end{equation}
the system takes the Hamiltonian form
\begin{equation}\label{eq:hamiltonian-modulation}
 w_T+\partial_X\mathcal U_\kappa=0,
 \qquad
 \kappa_T+\partial_X\mathcal U_w=0 .
\end{equation}

\subsection*{The profile that generates the ladder}

We seek initial data $q_n=A(\hbar n)$ that give equally spaced Bohr--Sommerfeld levels in $s^2$. Let $A$ be real, nonnegative, even and compactly supported, with $a=A(0)$. Assume that $A$ is smooth in the interior of its support and strictly decreasing on the positive half of its support. At a fixed $x=\hbar n$, the normalized transfer matrix \eqref{eq:U} at $\lambda=e^\alpha$, with $s=\sinh\alpha$, satisfies
\begin{equation}\label{eq:wkb-trace}
 \tr U=\frac{\lambda+\lambda^{-1}}{\sqrt{1+A(x)^2}}=2\sqrt{\frac{1+s^2}{1+A(x)^2}},\qquad \det U=1 .
\end{equation}
On the interval where $A(x)>s$, the multipliers of $U$ are $e^{\pm i\theta}$, where
\begin{equation}\label{eq:phase-limits}
 \theta(x;s)=\arctan\sqrt{\frac{A(x)^2-s^2}{1+s^2}},\qquad \theta(x;0)=\arctan A(x).
\end{equation}
Outside the turning points $x_-(s)$ and $x_+(s)$, where $A(x)<s$, the multipliers are real and reciprocal. Integrating the local phase between the turning points gives the lattice action
\begin{equation}\label{eq:action}
 \Phi(s)=\int_{x_-(s)}^{x_+(s)}\arccos\sqrt{\frac{1+s^2}{1+A(x)^2}}\dd x,\qquad A(x_\pm(s))=s,
\end{equation}
and formal Airy matching at the two simple turning points gives the leading-order quantization rule
\begin{equation}\label{eq:BS}
 \Phi(s_j^{\rm BS})=\pi\hbar\left(j+\frac12\right).
\end{equation}
Here $s_j^{\rm BS}$ denotes the WKB approximation to the spectral parameter $s$ of a discrete eigenvalue. We use \eqref{eq:BS} only to select the initial profile, since we have no uniform error estimate for the eigenvalues of the sampled field. For small $A$ and $s$, the leading term of the local phase \eqref{eq:phase-limits} is $\sqrt{A^2-s^2}$, and \eqref{eq:action} recovers the Zakharov--Shabat phase integral in \eqref{eq:BS-ZS} at leading order.

To recover the synchronized ladder, we prescribe the action
\begin{equation}\label{eq:affine-action}
 \Phi(s)=C(a^2-s^2),\qquad C>0,
\end{equation}
which gives levels equally spaced in $s^2$. Choosing
\begin{equation}\label{eq:quant-parameters}
 N=\frac{Ca^2}{\pi\hbar}\in\mathbb N
\end{equation}
recovers the ladder \eqref{eq:intro-ZS-ladder}, including its midpoint placement.

We can recover $A(x)$ from the prescribed action by solving an Abel integral equation. Set $p=1+A^2$, $\zeta=1+s^2$ and $P=1+a^2$. On the positive half of the support, $x$ decreases as $p$ increases. Define
\begin{equation}\label{eq:layer}
 \mthick(p)=2\left|\frac{dx}{dp}\right|,\qquad 1<p<P,
\end{equation}
so that $\mthick(p)\dd p$ gives, to first order, the total length of the intervals on which $1+A^2$ lies between $p$ and $p+\dd p$. In these variables the action reads
\begin{equation}\label{eq:layer-action}
 \Phi(\zeta)=\int_\zeta^P\arccos\sqrt{\frac{\zeta}{p}}\,\mthick(p)\dd p.
\end{equation}
Differentiating with respect to $\zeta$ and imposing $\Phi(\zeta)=C(P-\zeta)$ gives
\begin{equation}\label{eq:abel}
 \int_\zeta^P\frac{\mthick(p)}{\sqrt{p-\zeta}}\dd p=2C\sqrt\zeta .
\end{equation}
The lower-limit term in the differentiation vanishes because $\arccos\sqrt{\zeta/p}=0$ at $p=\zeta$.

\begin{lemma}\label{lem:abel-density}
The unique integrable solution of \eqref{eq:abel} is
\begin{equation}\label{eq:m-density}
 \mthick(p)=\frac{2C}{\pi}\left[\frac{\sqrt P}{\sqrt{P-p}}-\arcosh\sqrt{\frac Pp}\right],\qquad 1\le p<P .
\end{equation}
\end{lemma}
\begin{proof}
Apply the Abel transform once more. Fubini's theorem and
\[
 \int_p^v\frac{\dd\zeta}{\sqrt{v-\zeta}\sqrt{\zeta-p}}=\pi
\]
give
\begin{equation}\label{eq:abel-inverse}
 \mthick(p)=-\frac1\pi\frac{d}{dp}\int_p^P\frac{2C\sqrt\zeta}{\sqrt{\zeta-p}}\dd\zeta .
\end{equation}
With $\zeta=p\cosh^2 v$, the integral equals
\begin{equation}\label{eq:abel-integral}
 2C\left[p\arcosh\sqrt{\frac Pp}+\sqrt{P(P-p)}\right].
\end{equation}
Its derivative with respect to $p$ is $2C[\arcosh\sqrt{P/p}-\sqrt{P/(P-p)}]$. Substitution into \eqref{eq:abel-inverse} gives \eqref{eq:m-density}. The double-transform identity also implies uniqueness.
\end{proof}

\begin{proposition}[Generating profile]\label{prop:profile}
Let $C>0$, and let $a^\dagger\approx1.509$ denote the unique positive solution of $\sqrt{1+a^2}=a\arsinh a$. For $0<a\le a^\dagger$, the unique even unimodal compactly supported profile with integrable density \eqref{eq:layer} and action \eqref{eq:affine-action} has the positive inverse branch
\begin{equation}\label{eq:inverse-profile}
 x(A)=\frac C\pi\left[\sqrt{(1+a^2)(a^2-A^2)}+(1+A^2)\arcosh\sqrt{\frac{1+a^2}{1+A^2}}\right],\quad 0\le A\le a,
\end{equation}
and half-width
\begin{equation}\label{eq:width}
 W=\frac C\pi\left[a\sqrt{1+a^2}+\arsinh a\right].
\end{equation}
For $a>a^\dagger$, a profile in this class with the specified action does not exist.
\end{proposition}
\begin{proof}
Differentiating \eqref{eq:m-density} gives
\begin{equation}\label{eq:Mprime}
 \mthick'(p)=\frac{C\sqrt P}{\pi}\left[\frac1{(P-p)^{3/2}}+\frac1{p\sqrt{P-p}}\right]>0,
\end{equation}
so the density is nonnegative on $[1,P)$ exactly when
\[
 \mthick(1)=\frac{2C}{\pi}\left[\frac{\sqrt{1+a^2}}a-\arsinh a\right]\ge0 .
\]
The expression in brackets has derivative $-\sqrt{1+a^2}/a^2<0$ and tends to $+\infty$ as $a\to0$ and to $-\infty$ as $a\to\infty$. Hence it has exactly one positive zero $a^\dagger$, and $\mthick$ is nonnegative exactly for $0<a\le a^\dagger$. On the positive half of the support, $x(P)=0$ and
\[
 x(p)=\frac12\int_p^P \mthick(v)\dd v.
\]
Equations \eqref{eq:abel-inverse} and \eqref{eq:abel-integral} give
\[
 x(p)=\frac C\pi\left[\sqrt{P(P-p)}+p\arcosh\sqrt{P/p}\right].
\]
Substituting $p=1+A^2$ gives \eqref{eq:inverse-profile}, and evaluating at $A=0$ gives \eqref{eq:width}. For $a\le a^\dagger$, $\mthick(p)>0$ on $1<p<P$, so we can invert $x(A)$ to obtain $A(x)$ on $0<x<W$. Extend $A$ evenly and set $A(x)=0$ for $|x|>W$. The resulting action satisfies $\dd\Phi/\dd\zeta=-C$ by \eqref{eq:abel} and vanishes at $s=a$, as required by \eqref{eq:affine-action}. Lemma~\ref{lem:abel-density} gives uniqueness. For $a>a^\dagger$, the density is negative near $p=1$, which is incompatible with \eqref{eq:layer}.
\end{proof}

As $a\to0$, expanding \eqref{eq:inverse-profile} gives
\begin{equation}\label{eq:semicircle}
 x(A)\sim\frac{2C}{\pi}\sqrt{a^2-A^2},\qquad A(x)\sim a\sqrt{1-(x/W_0)^2},\qquad W_0=\frac{2Ca}{\pi}.
\end{equation}
The leading-order amplitude is therefore Talanov's semicircle, with half-width $W_0$. The restriction $a\le a^\dagger$ concerns the inverse problem for the slowly varying profile; the exact ensemble of Definition~\ref{def:ladder} exists for every $a>0$.

\subsection*{The small-amplitude collapse time}

For $|q|=O(\delta)$ and $\kappa=O(\delta)$, so that $\rho=O(\delta^2)$, put $u=2\kappa$ and retain the leading terms in \eqref{eq:modulation}:
\begin{equation}\label{eq:dNLS}
 \rho_T+(\rho u)_X=0,
 \qquad
 u_T+uu_X=4\rho_X .
\end{equation}
These are the dispersionless focusing NLS equations. For a parabolic density of initial peak $\rho_0$ and half-width $W_0$, Talanov's ansatz on the positive-density interval is
\begin{equation}\label{eq:Talanov}
 \rho(X,T)=\frac{\rho_0}{\ell(T)}
 \left(1-\frac{X^2}{W_0^2\ell(T)^2}\right),
 \qquad
 u(X,T)=\frac{\dot\ell(T)}{\ell(T)}X.
\end{equation}
Substitution into \eqref{eq:dNLS} gives
\begin{equation}\label{eq:ell}
 \ddot\ell=-\frac{8\rho_0}{W_0^2\ell^2},
 \qquad
 \ell(0)=1,
 \qquad
 \dot\ell(0)=0.
\end{equation}
The solution of \eqref{eq:ell} reaches $\ell=0$ at
\begin{equation}\label{eq:Tc}
 T_c=\frac{\pi W_0}{8\sqrt{\rho_0}}.
\end{equation}
For the small-amplitude generating profile \eqref{eq:semicircle}, $\sqrt{\rho_0}=a$ and $W_0=2Ca/\pi$. Using \eqref{eq:quant-parameters} and \eqref{eq:tstar}, we obtain
\begin{equation}\label{eq:time-correspondence}
 T_c=\frac C4=\hbar\tf .
\end{equation}
Thus the leading-order collapse time in the slow variable $T=\hbar t$ agrees with the exact ensemble's focusing time $\tf$ after conversion to lattice time.

\subsection*{No fixed-shape collapse at finite amplitude}\label{sec:homothety}

At finite amplitude the conserved density of the modulation equations is $w$ rather than $\rho$. We therefore ask whether the Hamiltonian system \eqref{eq:hamiltonian-modulation} admits a solution in which $w$ retains its initial shape and contracts as the scale factor $\ell(T)$ decreases, with $\int w\,\dd X$ fixed:
\begin{equation}\label{eq:log-homothety}
 w(X,T)=\ell(T)^{-1}H(X/\ell(T)),
 \qquad
 H(X)=\log(1+A(X)^2),
 \qquad
 \ell(0)=1,
 \qquad
 \kappa(X,0)=0 .
\end{equation}

\begin{proposition}\label{prop:no-homothety}
Let $0<a\le a^\dagger$ and let $A$ denote the generating profile \eqref{eq:inverse-profile}. No solution of \eqref{eq:hamiltonian-modulation}, smooth near $(X,T)=(0,0)$, can satisfy \eqref{eq:log-homothety} with a twice differentiable scale factor $\ell$.
\end{proposition}

\begin{proof}
At $T=0$, the first equation in \eqref{eq:hamiltonian-modulation} gives $w_T=0$ because $\kappa(X,0)=0$. Differentiating \eqref{eq:log-homothety} in $T$ and evaluating at $X=0$ then gives $\dot\ell(0)=0$. The second equation of \eqref{eq:hamiltonian-modulation} gives $\kappa_T=2e^HH'$ at $T=0$. Differentiating the first equation in $T$ and the ansatz twice in $T$ gives
\begin{equation}\label{eq:wtt}
 w_{TT}(X,0)=-4\partial_X\bigl(e^H(e^H-1)H'\bigr)
 =-b(H+XH'),
 \qquad b=\ddot\ell(0).
\end{equation}
Integrate from $0$ to $X$ and use $H'(0)=0$ to obtain
\begin{equation}\label{eq:required-acceleration}
 b=\frac{4e^H(e^H-1)H'}{XH}
 =-\frac{8A^2}{X\mthick(1+A^2)\log(1+A^2)} .
\end{equation}
The second equality follows from $\dd X/\dd A=-A\,\mthick(1+A^2)$ in \eqref{eq:layer}. Since $b=\ddot\ell(0)$ is independent of $X$, the right side of \eqref{eq:required-acceleration} must be constant near the origin.

Put $P=1+a^2$, $h=a^2-A^2$ and $K=2C\sqrt P/\pi$. Equations \eqref{eq:m-density} and \eqref{eq:inverse-profile} give, as $h\downarrow0$,
\begin{equation}\label{eq:edge-expansions-mod}
 \mthick(P-h)=Kh^{-1/2}\left(1-\frac hP+O(h^2)\right),
 \qquad
 X=K\sqrt h\left(1-\frac h{3P}+O(h^2)\right),
\end{equation}
and substitution into \eqref{eq:required-acceleration} gives
\begin{equation}\label{eq:acceleration-expansion}
 b=-\frac{2\pi^2a^2}{C^2P\log P}
 \left[
 1+\frac hP\left(\frac13+\frac1{\log P}-\frac1{a^2}\right)+O(h^2)
 \right].
\end{equation}
Since $\log(1+a^2)<a^2$, the coefficient of $h$ inside the brackets is strictly positive. As $h=a^2-A(X)^2$ varies near $X=0$, the right side of \eqref{eq:required-acceleration} cannot be constant.
\end{proof}

Proposition~\ref{prop:no-homothety} rules out a collapse of Talanov type for the generating profile at finite amplitude. Whether the modulation equations \eqref{eq:modulation} admit a collapse from these initial data with a changing density profile remains open (Section~\ref{sec:discussion}).

\section{Proof of Proposition~\ref{prop:darboux}}\label{app:darboux}

Geng~\cite{Geng1989Darboux} and Ablowitz, Prinari and
Trubatch~\cite{APT2004} give Darboux transformations for the
Ablowitz--Ladik system. Since our construction of the synchronized
ensemble relies on the explicit Darboux coefficients, we derive
them here for the Lax pair \eqref{eq:T}--\eqref{eq:V} and verify
the spatial and temporal covariance relations.

\begin{proof}[Proof of Proposition~\ref{prop:darboux}]
We seek a Darboux matrix of the form
\[
 D_n(z)=
 \begin{pmatrix}
 z+d_nz^{-1}&b_n\\
 c_n&z^{-1}+d_n'z
 \end{pmatrix}
\]
subject to the kernel conditions
\[
 D_n(\lambda)\begin{pmatrix}f_n\\g_n\end{pmatrix}=0,
 \qquad
 D_n(\lambda^{-1})
 \begin{pmatrix}-\overline g_n\\\overline f_n\end{pmatrix}=0.
\]

The first rows of the two kernel conditions give a linear
system for $d_n$ and $b_n$,
\[
 \begin{pmatrix}
 \lambda^{-1}f_n&g_n\\
 -\lambda\overline g_n&\overline f_n
 \end{pmatrix}
 \begin{pmatrix}d_n\\b_n\end{pmatrix}
 =
 \begin{pmatrix}
 -\lambda f_n\\
 \lambda^{-1}\overline g_n
 \end{pmatrix},
\]
while the second rows give a linear system for $c_n$ and $d_n'$,
\[
 \begin{pmatrix}
 f_n&\lambda g_n\\
 -\overline g_n&\lambda^{-1}\overline f_n
 \end{pmatrix}
 \begin{pmatrix}c_n\\d_n'\end{pmatrix}
 =
 \begin{pmatrix}
 -\lambda^{-1}g_n\\
 -\lambda\overline f_n
 \end{pmatrix}.
\]
Both coefficient matrices have determinant $A_n>0$, with $A_n$
as in \eqref{eq:AB}. Solving the two systems gives
$d_n'=d_n=-B_n/A_n$ and the expressions for $b_n$ and $c_n$
in \eqref{eq:D-coeffs}.

To establish spatial covariance, we compare the coefficients
of $z$ and $z^{-1}$ in the off-diagonal entries of the first
relation in \eqref{eq:D-cov}. The resulting identities are
\begin{align}\label{eq:spatial-identities}
 q_n&=b_n+\qhat_n d_n,
 &\qhat_n&=d_{n+1}q_n+b_{n+1},\\
 \overline{\qhat}_n d_n&=c_n+\overline q_n,
 &\overline{\qhat}_n&=d_{n+1}\overline q_n-c_{n+1}.\notag
\end{align}
The first and third follow from \eqref{eq:dressing}, and the
second and fourth follow upon substituting the spatial Lax
equations
\[
 f_{n+1}=\lambda f_n+q_ng_n,\qquad
 g_{n+1}=-\overline q_nf_n+\lambda^{-1}g_n
\]
into \eqref{eq:AB}--\eqref{eq:D-coeffs}.

Equating the coefficients of $z^0$ in the diagonal entries
of the first relation in \eqref{eq:D-cov} gives
\[
 d_{n+1}-d_n=b_{n+1}\overline q_n+\qhat_n c_n
 =-c_{n+1}q_n-\overline{\qhat}_n b_n.
\]
The spatial Lax equations also give these identities.
Since all other Laurent coefficients agree identically, this
proves the spatial covariance relation.

For the temporal covariance, we fix a lattice site $n$ and use
the notation
\[
 q=q_n,\qquad r=q_{n-1},\qquad
 Q=\qhat_n,\qquad R=\qhat_{n-1},\qquad
 d=d_n,\qquad b=b_n,\qquad c=c_n.
\]

The first and third identities in \eqref{eq:spatial-identities}
at site $n$, and the second and fourth at site $n-1$, give
\begin{equation}\label{eq:temporal-identities}
 q-b-Qd=0,\quad R-dr-b=0,\quad
 \overline R+c-d\overline r=0,\quad
 \overline Qd-c-\overline q=0.
\end{equation}
Let
\[
 \mathcal R(z)=\dot D_n(z)+D_n(z)\mathcal V_n(z;q)
 -\mathcal V_n(z;\qhat)D_n(z),
\]
and denote the coefficient of $z^j$ in a Laurent polynomial
by $[z^j]$. The coefficients of $z^{\pm3}$ in $\mathcal R(z)$
cancel identically, while the coefficients of $z^{\pm2}$
in the off-diagonal entries are
\begin{align*}
 [z^2]\mathcal R_{12}/i&=q-b-Qd,
 &[z^{-2}]\mathcal R_{12}/i&=R-dr-b,\\
 [z^2]\mathcal R_{21}/i&=\overline R+c-d\overline r,
 &[z^{-2}]\mathcal R_{21}/i&=-\overline Qd+c+\overline q.
\end{align*}
All four vanish by \eqref{eq:temporal-identities}.
For the diagonal entries, we have
\[
 [z]\mathcal R_{11}/i
 =q\overline r-Q\overline R-Qc-b\overline r,\qquad
 [z^{-1}]\mathcal R_{22}/i
 =\overline Q R-\overline Qb-cr-\overline q r.
\]
The first expression equals
$(q-b)\overline r-Q(\overline R+c)=0$, and the second equals
$\overline Q(R-b)-(c+\overline q)r=0$. Consequently,
$\mathcal R(z)$ has the form
\begin{equation}\label{eq:R-form}
 \mathcal R(z)=
 \begin{pmatrix}
 k_{11}/z&k_{12}\\
 k_{21}&k_{22}z
 \end{pmatrix}.
\end{equation}

Differentiating $D_n(\lambda)y_n=0$ with respect to time
and using $\dot y_n=\mathcal V_n(\lambda)y_n$ gives
$\mathcal R(\lambda)y_n=0$. The symmetry of the temporal
Lax matrix \eqref{eq:V} implies that the vector
$\widetilde y_n=(-\overline g_n,\overline f_n)^T$
solves the temporal Lax equation at $\lambda^{-1}$.
Differentiating $D_n(\lambda^{-1})\widetilde y_n=0$
therefore gives
$\mathcal R(\lambda^{-1})\widetilde y_n=0$.
The first rows of the two equations for $\mathcal R$ give
\[
 \begin{pmatrix}
 \lambda^{-1}f_n&g_n\\
 -\lambda\overline g_n&\overline f_n
 \end{pmatrix}
 \begin{pmatrix}k_{11}\\k_{12}\end{pmatrix}=0,
\]
and the second rows give
\[
 \begin{pmatrix}
 f_n&\lambda g_n\\
 -\overline g_n&\lambda^{-1}\overline f_n
 \end{pmatrix}
 \begin{pmatrix}k_{21}\\k_{22}\end{pmatrix}=0.
\]
Both coefficient matrices have determinant $A_n>0$,
so $k_{11}=k_{12}=k_{21}=k_{22}=0$. Hence
$\mathcal R(z)=0$, which proves the temporal covariance
relation in \eqref{eq:D-cov}.

Finally, differentiating the spatial covariance relation
in time and using the temporal covariance relation together
with
\[
 \dot T_n(q)=\mathcal V_{n+1}(q)T_n(q)-T_n(q)\mathcal V_n(q)
\]
gives
\[
 \bigl(\dot T_n(\qhat)-\mathcal V_{n+1}(\qhat)T_n(\qhat)
 +T_n(\qhat)\mathcal V_n(\qhat)\bigr)D_n=0.
\]
Since
\[
 z^2\det D_n(z)
 =d_nz^4+(1+d_n^2+|b_n|^2)z^2+d_n
\]
and $d_n=-B_n/A_n<0$, the matrix $D_n(z)$ is invertible
for all but finitely many $z\ne0$. The matrix Laurent
polynomial in parentheses therefore vanishes identically,
so $\qhat$ satisfies the Lax compatibility condition and
solves \eqref{eq:AL}.
\end{proof}

\begingroup
\small
\setlength{\bibsep}{3pt}
\bibliographystyle{plainnat}
\bibliography{references}
\endgroup
\end{document}